\documentclass[
  journal=pasa,
  manuscript=research-paper, 
  year=2020,
  volume=37,
]{cup-journal}

\usepackage{microtype,siunitx,booktabs}
\def\arcsec{\hbox{$^{\prime\prime}$}}
\def\arcmin{\hbox{$^{\prime}$}}
\newcommand\farcs{\hbox{$.\!\!^{\prime\prime}$}}

\newcommand{\gudel}{G\"udel}

\DeclareSIUnit\percent{per~cent}
\newcommand{\stab}{\texttt{stars} table}
\newcommand{\rtab}{\texttt{radio} table}

\newcommand{\srsctotstars}{2\,099}
\newcommand{\srscunistars}{2\,040}

\newcommand{\srscradobsuni}{69\,679}
\newcommand{\srscIdet}{11\,122}

\newcommand{\srscvasterobs}{1\,963}

\newcommand{\srscVdet}{3\,006}
\newcommand{\srscVdetuni}{794}

\newcommand{\oneASKAP}{708}
\newcommand{\multiASKAP}{1\,063}

\newcommand{\oneRadio}{850}
\newcommand{\multiRadio}{1\,189}

\newcommand{\hassimbad}{2\,061}
\newcommand{\hasgaia}{2\,047}

\newcommand{\ashort}{ASKAP$_{\leq1000\mathrm{s}}$}
\newcommand{\along}{ASKAP$_{>1000\mathrm{s}}$}

\usepackage{hyperref}
\hypersetup{colorlinks,citecolor=blue,linkcolor=blue,urlcolor=blue}

\usepackage{array}
\newcolumntype{P}[1]{>{\raggedright\arraybackslash}p{#1}}
\newcolumntype{A}[1]{>{\raggedleft\arraybackslash}p{#1}}

\usepackage{amssymb}

\usepackage{caption}
\usepackage{subcaption}
\DeclareCaptionFormat{cont}{#1 (cont.)#2#3\par}
\usepackage{multirow}
\usepackage{pdflscape}
\usepackage{longtable}

\title{The Sydney Radio Star Catalogue version 2.0: light curves and circular polarisation for 2000+ radio stars}

\author{Laura~N. Driessen}
\affiliation{Sydney Institute for Astronomy, School of Physics, The University of Sydney, New South Wales 2006, Australia}
\email[L.~N. Driessen]{Laura.Driessen@sydney.edu.au}

\author{Tara Murphy}
\affiliation{Sydney Institute for Astronomy, School of Physics, The University of Sydney, New South Wales 2006, Australia}
\alsoaffiliation{ARC Centre of Excellence for Gravitational Wave Discovery (OzGrav), Australia}

\author{David~L.~Kaplan}
\affiliation{Center for Gravitation, Cosmology, and Astrophysics, Department of Physics \& Astronomy, University of Wisconsin-Milwaukee, P.O. Box 413, Milwaukee, WI 53201, USA}

\author{Emil Lenc}
\affiliation{Australian Telescope National Facility, CSIRO Astronomy and Space Science, PO Box 76, Epping, NSW 1710, Australia}

\author{Liroy Lourenço}
\affiliation{Australian Telescope National Facility, CSIRO Astronomy and Space Science, PO Box 76, Epping, NSW 1710, Australia}

\author{Joshua Pritchard}
\affiliation{Australian Telescope National Facility, CSIRO Astronomy and Space Science, PO Box 76, Epping, NSW 1710, Australia}

\author{Kovi Rose}
\affiliation{Sydney Institute for Astronomy, School of Physics, The University of Sydney, New South Wales 2006, Australia}
\alsoaffiliation{ARC Centre of Excellence for Gravitational Wave Discovery (OzGrav), Australia}
\alsoaffiliation{Australian Telescope National Facility, CSIRO Astronomy and Space Science, PO Box 76, Epping, NSW 1710, Australia}

\author{Mary Rose Williams}
\affiliation{Sydney Institute for Astronomy, School of Physics, The University of Sydney, New South Wales 2006, Australia}

\doi{XX.XXXX/pasa.XXXX.XX}

\received {dd Mmm YYYY}
\revised  {dd Mmm YYYY}
\accepted {dd Mmm YYYY}
\published{dd Mmm YYYY}

\keywords{radio continuum: stars - stars: flare - stars: variables: general - X-rays: stars - stars: Wolf-Rayet}

\begin{document}

\begin{abstract}
We present a new release of the Sydney Radio Star Catalogue, a catalogue of radio stars detected at frequencies up to 20\,GHz. The new version contains \srsctotstars\, stars, more than doubling the number of stars in the previous version, which contained 865 stars. We include both radio detections and non-detections in this release of the catalogue. This means that there are now \srscIdet\, Stokes \textit{I} detections of the \srsctotstars\, radio stars, \srscvasterobs\, variability measurements, and a further 56\,594 upper limits from ASKAP detections where a star was not detected. The newly included stars were identified previously in the literature, by cross-matching with large sky radio surveys against known star catalogues, by variability and by circular polarisation. Where available, we now include ASKAP circular polarisation (Stokes \textit{V}) detections (\srscVdetuni\, of the \srsctotstars\, stars) and non-detections. We find that 207 of the stars are in the Scorpius-Centaurus Association, providing an age estimate for those stars. The new release of the Sydney Radio Star catalogue is available at \url{radiostars.org}.
\end{abstract}

\section{Introduction}
\label{sec: intro}

Radio detections of stars can be used to trace particle acceleration and magnetospheric currents in stellar atmospheres \citep{2019ApJ...871..214V}, probe stellar space weather environments \citep{2020ApJ...905...23Z} and connect our understanding of stellar magnetic fields to planetary magnetic fields \citep{2024A&A...692A..66K}. Detailed studies of radio stars can also be used to measure the altitude of radio emission in stellar atmospheres \citep{zic_uvceti},  model magnetic fields and rotation axis inclinations of brown dwarfs \citep{2015ApJ...802..106L}, and measure plasma densities in the coronae of stars \citep{VilladsenBursts}. For reviews on radio stars please see \citet{1985ARA&A..23..169D}, \citet{2024NatAs...8.1359C}, \citet{2026aask.bookE..46C}, \citet{2026aask.bookE.156D}, and \citet{2026PASA...43....6M} for example.

The first version of the Sydney Radio Star Catalogue \citep[hereafter SRSCv1.0;][]{srsc} included 865 stars with 3\,405 detections at frequencies $<3$\,GHz. It identified stars in wide field surveys using the Australian SKA Pathfinder \citep[ASKAP\footnote{\href{https://www.atnf.csiro.au/projects/askap/index.html}{https://www.atnf.csiro.au/projects/askap/index.html}};][]{2021PASA...38....9H} and included stars identified in surveys by SKA pathfinder and precursor instruments. It has since been used to support a wide range of investigations; including: a study of scallop shell binary star DG CVn \citep{2025A&A...701A..69K}, searches for long period radio transients \citep{2026MNRAS.545f2008L}, and investigating radio emission from brown dwarfs \citep{2025A&A...699A.337P,2026AJ....172...17S}.

We developed the first version of the SRSC as a resource for the community to study radio emission from stars. Here we present a new release, SRSCv2.0, which expands and improves on the previous catalogue. In Section\,\ref{sec: radio id} we describe the methods used to identify new radio stars, identify repeat detections of those stars, and verify the radio star identifications in SRSCv2.0. In Section\,\ref{sec: srsc changes} we describe the differences between SRSCv2.0 and SRSCv1.0 including changes in the information provided and changes to the catalogue format. In Section\,\ref{sec: star properties} we present some of the properties of the stars. We summarise in Section\,\ref{sec: summary}.

\section{Radio star identification methods}
\label{sec: radio id}

The stars in this new version of the SRSC have been identified by via a number of methods. The stars numbered from SRSC\,00000 to SRSC\,00864 in SRSCv2.0 were identified in SRSCv1.0 \citep{srsc}. The new stars have been found by (i) searching for stars in studies published prior to this work; (ii) cross-matching ASKAP and Karl G. Jansky Very Large Array \citep[VLA;][]{perley2011} sky survey source catalogues with star catalogues; (iii) untargeted radio variable source searches and (iv) untargeted radio circular polarisation searches. These approaches are described in the following subsections.

\subsection{Cross-matching}
\label{sec: cross matching}

The method used for cross-matching for SRSCv2.0 is the same as the method presented in Section 2.2 of \citet{srsc} for SRSCv1.0, with some minor changes. We have included VLA all-sky catalogues as well as ASKAP observations in our cross-match and some additional star catalogues.

\subsubsection{ASKAP sample preparation}

We used all publicly available ASKAP observations up to 2026 November 27. At that time, there were 20\,195 ASKAP epochs with a total of over 20\,000 hours on sky. 

The following steps, which we explain in detail below, were performed to form the ASKAP catalogues used for cross-matching:
\begin{enumerate}
    \item \label{step 1} For each ASKAP \texttt{selavy} \citep{2012MNRAS.421.3242W,2012PASA...29..371W} radio component catalogue, extract the resolved components from observations with integration times longer than 7\,200\,s.
    \item \label{step 2} Remove sources with $F_{\mathrm{peak}} > 500$\,mJy or $F_{\mathrm{int}} > 500$\,mJy.
    \item \label{step 3} Remove sources with a position within 4\arcsec\ of a galaxy identified in the Milliquas \citep{milliquas} and 6dFGSzDR3 \citep{2005ASPC..329...11J,2009MNRAS.399..683J} Active Galactic Nuclei (AGN) catalogues. 
    \item  \label{step 4} Remove any source within 4\arcsec\ of a resolved source identified in an observation with integration times longer than 7\,200\,s in step\,\ref{step 1}.
    \item  \label{step 5} Combine the remaining unresolved sources with integration time $t_{\mathrm{int}}\leq$1,000\,s into a single catalogue (\ashort) and remove duplicate sources.
    \item  \label{step 6} Combine the remaining unresolved sources with integration time $t_{\mathrm{int}}>$1,000\,s into a single catalogue (\along) and remove duplicate sources.
\end{enumerate}

Non-thermal radio emission from stars is expected to be unresolved as stars are typically significantly smaller than current survey radio telescope resolutions. As such, we removed resolved sources in step\,\ref{step 1}. We classified sources as resolved and unresolved in step\,\ref{step 1} using the ratio of their peak flux density ($F_{\mathrm{peak}}$) to integrated flux density ($F_{\mathrm{int}}$). Sources with $F_{\mathrm{int}} / F_{\mathrm{peak}} > 1.5$ were considered resolved. The \texttt{selavy} source extractor also identifies sources with siblings. These are typically multi-component sources. Sources with a \texttt{selavy} \\``has\_siblings'' parameter equal to zero were considered unresolved while sources with has\_siblings>0 were considered resolved and removed.

We saved the resolved sources identified in step\,\ref{step 1} from observations with integration times longer than 7\,200\,s. The higher sensitivity of longer observations means that sources with faint extended emission are identified, where that faint emission is not detected in shorter observations. We used these identifications of resolved emission in longer observations to remove sources in shorter integration observations in step\,\ref{step 4}.

The brightest radio detection of a star in SRSCv1.0 was Apep with flux densities close to 200\,mJy. The brightest unresolved sources identified in the radio are typically AGN. As such, we removed sources with flux densities >500\,mJy in step\,\ref{step 2}. This means that we may have missed an exceptionally bright flare from a radio star. However, we have aimed for a reliable sample of radio stars, which typically means a compromise in completeness. Removing extremely bright radio sources reduces the chance coincidence with bright AGN and increases the reliability of the sample.

We further reduced the contamination from AGN by removing ASKAP sources with positions within 4\arcsec\ of galaxies identified in the Milliquas \citep{milliquas} and 6dFGSzDR3 \citep{2005ASPC..329...11J,2009MNRAS.399..683J} AGN catalogues. The typical astrometric accuracy of ASKAP sources is 1--2\arcsec. We used a conservative radius of double the largest typical position accuracy in this step and the following steps.

Due to surveys like the Rapid ASKAP Continuum Survey \citep[RACS;][]{2021PASA...38...58H,2023PASA...40...34D,2024PASA...41....3D,2025PASA...42...38D,2026PASA...43...92D} and Variables and Slow Transients with ASKAP \citep[VAST;][]{VAST,Murphy2021,2026PASA...43...39D}, many ASKAP observations have $t_{\mathrm{int}}<$1,000\,s. Therefore, in this version of the SRSC, we divided the ASKAP observations in two based on integration time: 16\,797 observations with $t_{\mathrm{int}}\leq$1,000\,s and 3\,066 observations with $t_{\mathrm{int}}>$1,000\,s. We divided the ASKAP resolved sources into \ashort\ and \along\ in steps\,\ref{step 5} and \ref{step 6}. We removed duplicate sources using the same method in SRSCv1.0 (Section 2.2.1.): two sources were considered the same source if they were detected in two different epochs and the separation between the two sources was less than the average of the semi-major axis of the two sources.

\ashort\ contained 5\,196\,326 sources and \along\ contained 11\,648\,280 sources. There were significantly more sources in the \along\ catalogue despite a smaller number of overall observations. This is because the longer ASKAP observations have a significantly higher sensitivity, which means that the sky density was higher in those observations. Further, many of the shorter observations were repeated observations of the sky and duplicate sources were removed. The only increase to the number of sources in the short observations should be due to transient sources.

\subsubsection{VLA sample preparation}
\label{sec: vla prep}

We included two VLA sky surveys as radio source catalogues for cross-matching: the Faint Images of the Radio Sky at Twenty-centimetres \citep[FIRST;][]{1994ASPC...61..165B,1995ApJ...450..559B} and the VLA Sky Survey \citep[VLASS;][]{2021ApJS..255...30G} epochs 1 and 2. FIRST and VLASS both have typical absolute astrometric accuracies of an arcsecond or better. We did not cross match to other all sky radio surveys such as the National Radio Astronomy Observatory (NRAO) VLA Sky Survey \citep[NVSS;][]{1993AAS...183.6402C}, the Sydney University Molonglo Sky Survey \citep[SUMSS;][]{1999AJ....117.1578B,2003MNRAS.342.1117M}, and the Galactic and Extra-Galactic All-Sky Murchison Widefield Array \citep[MWA;][]{2012rsri.confE..36T} Survey \citep[GLEAM;][]{2017MNRAS.464.1146H} or GLEAM-X \citep{2024PASA...41...54R} due to their lower resolutions and therefore positional precision.

The FIRST survey was performed at 1\,400\,MHz using the VLA in B-configuration. The observations were completed between 1993 and 2011. FIRST covered the northern sky above a Declination of $\sim-10^{\circ}$ and had a sky area of over 10\,000 square degrees. It had a astrometric accuracy of 1\arcsec\, and a typical root-mean-square (RMS) noise of $\sim0.2$ mJy \citep[][]{1994ASPC...61..165B}.

FIRST has previously been used to identify radio stars via cross-matching \citep{1999AJ....117.1568H} with the Hipparcos catalogue \citep{hipparcos}, Tycho catalogue \citep{1997A&A...323L..57H}, the Third Catalogue of Nearby Stars \citep{1991adc..rept.....G} and the Guide Star Catalog I \citep[GSC-I][]{1990AJ.....99.2019L}. We have elected to use FIRST again here for cross-matching due to the newer, more extensive star catalogues that are now available.

VLASS was performed at 2\,000--4\,000\,MHz using the VLA in B- and BnA-configuration. Epoch 1 was completed between 2017 and 2019 and epoch 2 was completed between 2020 and 2022. The VLASS surveys covered the northern sky above a Declination of $\sim-40^{\circ}$. Epoch 1 had an astrometric uncertainty of 0\farcs5 and Epoch 2 had an astrometric uncertainty of 0\farcs2.

Similar to the processing performed on the ASKAP data sets, we removed sources in the FIRST and VLASS surveys with $F_{\mathrm{int}} / F_{\mathrm{peak}} > 1.5$ and where $F_{\mathrm{peak}} > 500$\,mJy or $F_{\mathrm{int}} > 500$\,mJy. We also applied the filters 
\texttt{Duplicate\_flag}$<2$ to remove duplicate sources, \texttt{S\_Code}$\neq$E and 
\texttt{Quality\_flag}$=0$ to both VLASS epochs \citep{2021ApJS..255...30G}. We also removed sources with positions within 2\arcsec, 1\arcsec and 0\farcs4 of Milliquas and 6dFGSzDR3 from FIRST, VLASS epoch 1, and VLASS epoch 2 respectively. The final catalogues used for cross-matching contained 676\,468, 970\,610, and 980\,712 sources respectively for FIRST, VLASS epoch 1, and VLASS epoch 2.

\subsubsection{Star catalogues}

We used the same four star catalogues as in \citet{srsc}, plus some additional star catalogues. The catalogues used for the SRSCv1.0 were:
\begin{itemize}
    \item the Fifth Catalogue of Nearby Stars \citep[CNS5;][]{2023AA...670A..19G};
    \item the stellar content of the \textit{ROSAT} all-sky survey catalogue \citep[][hereafter ``\textit{ROSAT} stellar'']{2022A&A...664A.105F};
    \item the \textit{XMM-Newton} slew survey \citep[][hereafter ``\textit{XMM-Newton} stellar'']{2018A&A...614A.125F};
    \item the Galactic Wolf-Rayet Catalogue\footnote{\href{https://pacrowther.staff.shef.ac.uk/WRcat/}{https://pacrowther.staff.shef.ac.uk/WRcat/}} \citep{2015MNRAS.447.2322R}.
\end{itemize}
The additional catalogues were:
\begin{itemize}
    \item the \textit{Gaia} Catalogue of Nearby Stars \citep[GCNS;][]{2021A&A...649A...6G};
    \item the catalogue of \textit{eROSITA} stellar identifications \citep[\textit{eROSITA} stellar,][]{2024A&A...684A.121F}.
\end{itemize}

We checked for non-stellar components in these catalogues using their SIMBAD object types \citep{simbad}. We removed any source with galaxy, AGN, quasar or X-ray binary classifications. We excluded X-ray binaries as the radio emission is typically due to accretion onto the compact object, rather than emission associated directly with the stellar component or magnetic interaction between the two components.
We show the number of stars in each catalogue in Table\,\ref{tab: Optical catalogue lengths}. We applied \texttt{p-coronal}$>0.95$ and \texttt{p-ij}$>0.95$ to the \textit{eROSITA} Stellar table \citep{2024A&A...684A.121F}. The GCNS contains 331\,312 stars over the whole sky and \textit{eROSITA} Stellar contains 75\,464 stars over half the sky; resulting in sky densities of 8 and 3.8 stars per square degree respectively. To reduce the chance coincidence and achieve a 98\% reliability, we used volume limited subsets of these catalogues \citep[similar to][]{2023arXiv231207162Y}, as shown in Table\,\ref{tab: Optical catalogue lengths}.

\begin{table}
\caption{Number of sources, $N_{star}$, in the star catalogues used for cross-matching.}
    \centering
    \begin{tabular}{lrrr}
Star catalogue & $N_{star}$ &  $N_{star}$ (Dec $<+50^{\circ}$) & $N_{star}$ (Dec $>-40^{\circ}$) \\
\hline
\hline
CNS5 & 5\,891 & 5\,177 & 4\,862\\
\textit{ROSAT} Stellar & 27\,869 & 23\,008  & 22\,534\\
\textit{XMM-Newton} Stellar & 5\,010 & 4\,375  & 3\,357\\
Wolf-Rayet & 668 & 652  & 368 \\
GCNS & 331\,312 & 293\,311 & 271\,208 \\
GCNS$_{\mathrm{\leq50pc}}$ & 40\,231 & 35\,632 & 33\,030 \\
GCNS$_{\mathrm{\leq45pc}}$ & 29\,292 & 25\,885 & 24\,035 \\
\textit{eROSITA} Stellar & 75\,464 & 75\,464 & 39\,157 \\
\textit{eROSITA} Stellar$_{\mathrm{\leq250pc}}$ & 47\,909 & 47\,909 & 25\,312 \\
\textit{eROSITA} Stellar$_{\mathrm{\leq90pc}}$ & 11\,643 & 11\,643 & 6\,868 \\
\textit{eROSITA} Stellar$_{\mathrm{\leq60pc}}$ & 5\,492 & 5\,492 & 3\,387 \\
    \hline
    \end{tabular}
    \label{tab: Optical catalogue lengths}
 \end{table}

\subsubsection{Cross-match reliability}
\label{sec: xmatch reliabilty}

We used the same method as in SRSCv1.0 \citep{srsc} to determine the reliability of the cross-matches and the appropriate cross-match radius for each cross-match between the radio and stellar source catalogues. We required a reliability of at least 98\%, where the reliability, $R$, is given by $R=1-N_{\mathrm{random}} / N_{\mathrm{true}}$. $N_{\mathrm{true}}$ is the number of matches at a given radius using the true coordinates for both catalogues and $N_{\mathrm{random}}$ is the number of matches at a given radius as a result of a 100\,000 iteration Monte Carlo simulation. A full description of the Monte Carlo simulation method is in Section 2.2.3. of \citet{srsc}. 

In general, the optical astrometric accuracy of a source is better than the radio astrometric accuracy. We used the typical astrometric accuracy of the radio catalogues as the minimum allowed cross-match radius and twice the typical position accuracy of the radio catalogues as the maximum allowed cross-match radius. For example, the typical astrometric accuracy for VLASS epoch 1 is 0\farcs5. The minimum allowed cross-match radius is therefore 0\farcs5. If a reliability of 98\% is only achieved at a radius smaller than 0\farcs5, we did not cross-match between VLASS epoch 1 and that star catalogue. The maximum allowed cross-match radius would be 1\arcsec. If a reliability of 98\% is reached at a radius higher than 1\arcsec, we used a cross-match radius of 1\arcsec. If the a reliability of 98\% is reached at a radius between 0\farcs5 and 1\arcsec, we used that radius as the cross-match radius.

The cross-match radii for each combination of radio and star catalogue are shown in Table\,\ref{tab: mc results}. This table also shows the number of matches as a result of using the radius shown in the table. For the final cross-match to identify radio stars, the match radius in Table\,\ref{tab: mc results} was used and the star positions were proper-motion corrected to the epoch of the radio observation. If a cross-match was not performed due to the reliability radius being smaller than the minimum allowed, that row is left blank. Note that there is overlap between the cross-match results for different combinations of radio and stellar catalogues.

 \begin{table*}
\caption{Results of the Monte Carlo analysis and star catalogue cross-matches.
    For each radio-star catalogue cross-match we show the 98\% radius, the cross-match radius used, and the number of matches found. Missing values indicate where the reliability radius was smaller than the minimum allowed match radius; except in the case of FIRST--Wolf-Rayet where there are no values because there were no matches at all. 
    }
    \centering
    \begin{tabular}{l|A{1.2cm}A{1.2cm}A{1.4cm}|A{1.2cm}A{1.2cm}A{1.4cm}}
 & \multicolumn{3}{c|}{ASKAP$_{\leq1000\mathrm{s}}$} & \multicolumn{3}{c}{ASKAP$_{>1000\mathrm{s}}$} \\
 & 98\% radius & Match radius & Num. matches & 98\% radius & Match radius & Num. matches \\
\hline
CNS5 & 4.3\arcsec & 4.0\arcsec & 167 & 2.1\arcsec & 2.1\arcsec & 103 \\
GCNS$_{\leq50\mathrm{pc}}$ & 2.0\arcsec & 2.0\arcsec & 248 & - & - & - \\
\textit{ROSAT} stellar & 4.1\arcsec & 4.0\arcsec & 667 & 2.9\arcsec & 2.9\arcsec & 741 \\
\textit{XMM-Newton} stellar & 6.1\arcsec & 4.0\arcsec & 272 & 4.2\arcsec & 4.0\arcsec & 385 \\
\textit{eROSITA}$_{\leq250\mathrm{pc}}$ stellar & 2.1\arcsec & 2.1\arcsec & 385 & - & - & - \\
\textit{eROSITA}$_{\leq90\mathrm{pc}}$ stellar & - & - & - & 2.0\arcsec & 2.0\arcsec & 281 \\
Wolf-Rayet & 4.6\arcsec & 4.0\arcsec & 13 & 5.1\arcsec & 4.0\arcsec & 15 \\
\hline
 & \multicolumn{3}{c|}{VLASS1} & \multicolumn{3}{c}{VLASS2} \\
 & 98\% radius & Match radius & Num. matches & 98\% radius & Match radius & Num. matches \\
\hline
CNS5 & 3.1\arcsec & 1.0\arcsec & 18 & 3.3\arcsec & 0.4\arcsec & 16 \\
GCNS & 0.7\arcsec & 0.7\arcsec & 55 & 0.8\arcsec & 0.4\arcsec & 61 \\
\textit{ROSAT} stellar & 4.2\arcsec & 1.0\arcsec & 154 & 4.4\arcsec & 0.4\arcsec & 150 \\
\textit{XMM-Newton} stellar & 7.1\arcsec & 1.0\arcsec & 67 & 8.1\arcsec & 0.4\arcsec & 72 \\
\textit{eROSITA} stellar & 0.8\arcsec & 0.8\arcsec & 66 & 0.9\arcsec & 0.4\arcsec & 67 \\
Wolf-Rayet & 8.2\arcsec & 1.0\arcsec & 7 & 7.8\arcsec & 0.4\arcsec & 4 \\
\hline
 & \multicolumn{3}{c|}{FIRST} & \multicolumn{3}{c}{ } \\
 & 98\% radius & Match radius & Num. matches &   &   &   \\
\hline
CNS5 & 2.5\arcsec & 2.0\arcsec & 7 &  &  &  \\
GCNS$_{\leq45\mathrm{pc}}$ & 1.1\arcsec & 1.1\arcsec & 12 &  &  &  \\
\textit{ROSAT} stellar & 2.8\arcsec & 2.0\arcsec & 31 &  &  &  \\
\textit{XMM-Newton} stellar & 5.5\arcsec & 2.0\arcsec & 17 &  &  &  \\
\textit{eROSITA}$_{\leq60\mathrm{pc}}$ stellar & 1.1\arcsec & 1.1\arcsec & 2 &  &  &  \\
Wolf-Rayet & - & - & - &  &  &  \\
    \end{tabular}
    \label{tab: mc results}
 \end{table*}

\subsection{Prior star identifications}
\label{sec: lit search}

\subsubsection{The Catalogue of Radio Stars}

Prior to the release of SRSCv1.0, the previous canonical radio star catalogue, the Catalogue of Radio stars \citep[CRS;][]{Wendker_1978,Wendker_1987,Wendker_1995}, contained stars identified through various methods and also included stars that were considered candidates.  

We assessed the reliability of each radio star identification in the CRS. Stars were included in the SRSC if they were detected at least once using a radio interferometer, as opposed to a candidate or upper limit. For stars that met that criterion, detections and upper limits from prior work have been included in the \rtab. We only included stars detected at least once below 20\,GHz.   The stars included in the SRSC from the CRS are stars SRSC 00865 to SRSC 01000 (inclusive) in SRSCv2.0. Note that the assessment of CRS star reliability is ongoing and the list of included detections is not exhaustive.

The start times, end times, integration times, and centre frequencies for the literature detections should be treated as approximations. The Stokes \textit{V} convention, i.e. if RCP is negative or positive, should be treated with caution and checked for use cases related to circular polarisation. This is due to the often limited information provided in older work. 

\subsubsection{Hot magnetic radio stars}

As well as stars identified in the CRS, we included the stars identified as hot magnetic radio stars by \citet{2025PASA...42..147D}. This added 24 unique stars to the SRSC that were not already included.

\subsection{Short timescale variability}
\label{sec: vaster method}

We searched for stars by their variability on 15 minute timescales using VASTER. VASTER is a short-timescale imaging and transient detection pipeline \citep{2026arXiv260620067W}. It first started running on ASKAP in 2025 July. It produces 15 minute images of all ASKAP survey project data. It also identifies candidate transient sources that are then manually inspected by members of the VAST collaboration. Confirmed radio transients are then investigated to identify their progenitors. This was done by searching for position coincidence between the radio position and sources in SIMBAD and \textit{Gaia} DR3. As of 2026 September 08, 58 unique stars were identified using this method. Of those, 43 were already included in SRSCv1.0. The remaining fifteen have been added to SRSCv2.0.

\subsection{Circular polarisation}
\label{sec: Emil stars}

One of the methods VAST uses to identify interesting potential variable sources is a basic check for significant circular polarisation. This often results in identification of circularly polarised stellar sources. This basic Stokes \textit{V} check is not as extensive as the circular polarisation search presented in \citet{2021MNRAS.502.5438P} and \citet{2024MNRAS.tmp..161P}. Instead, the process takes the pipeline-generated Stokes \textit{I} component list for an ASKAP field, removes weak components (signal to noise ratio (SNR) $<4$) and removes components outside of the beam half-power point and those that appear slightly resolved ($F_{\mathrm{int}}/F_{\mathrm{peak}}>2$). The remaining component list is then used to probe the Stokes \textit{V} image for peaks with SNR $>4$ within $\pm 2$ pixels from each component location. This process is performed on all publicly available ASKAP data.

Of those circularly polarised sources found in this quick check, we excluded sources near pulsars, rotating radio transients, and long period radio transients. We also only included sources with a Stokes \textit{V} SNR$>10$ and a circular polarisation fraction $|V|/I>0.1$.
This search method resulted in 25 unique stars being added to SRSCv2.0 that were not already included in SRSCv1.0.

\subsection{Repeat ASKAP detections and upper limits}
\label{sec: flux extraction}

In SRSCv1.0 we used the publicly available ASKAP \texttt{selavy} Stokes \textit{I} source component catalogues to identify further radio detections of SRSC stars. In this new version we have included: (i) VLASS and FIRST detections; (ii) ASKAP \texttt{selavy} detections, (iii) ASKAP Stokes \textit{I} non-detections, and (iv) ASKAP Stokes \textit{V} detections and non-detections.

\subsubsection{VLASS and FIRST repeat detections}

We cross-matched the stars in SRSCv2.0, identified using the methods described above, with both VLASS epochs and FIRST. We did not apply all of the filtering described in Section\,\ref{sec: vla prep}. We applied the \texttt{S\_Code}$\neq$E and 
\texttt{Quality\_flag}$=0$ filtering, but not the flux density and duplicate filtering. This is because we now want to record all detections, including repeat detections. As the SRSCv2.0 stars are now known radio stars, we used a larger cross-matching radius than in Section\,\ref{sec: xmatch reliabilty}. We used radii of 1\farcs5, 0\farcs6, and 3\arcsec\ for VLASS epoch 1, VLASS epoch 2, and FIRST respectively. This corresponds to three times the typical astrometric uncertainty for each survey.

In the previous version of the catalogue we included stars and radio measurements identified by \citet{2023arXiv231207162Y} found using VLASS data. These stars remain in the SRSC. However, we have updated the \rtab\ to include the complete VLASS information where possible and removed the corresponding rows of incomplete VLASS data sourced directly from the tables in \citet{2023arXiv231207162Y}. We used a smaller cross-match radius here than was used by \citet{2023arXiv231207162Y}. Therefore, not all rows have been replaced as the detections were not identified in our cross-matching.

\subsubsection{ASKAP Stokes \textit{I} repeat detections}

We used the publicly available ASKAP \texttt{selavy} component catalogues to identify repeat detections of the stars in SRSCv2.0. We downloaded all available Stokes \textit{I} component catalogues from the CSIRO ASKAP Science Data Archive (CASDA)\footnote{\href{https://research.csiro.au/casda/}{https://research.csiro.au/casda/}} on 2026 November 27.

We cross-matched every star in SRSCv2.0 with every source in the available \texttt{selavy} Stokes \textit{I} source catalogues. We used a cross-match radius of 6\arcsec, three times the typical uncertainty in the ASKAP position. We used a larger radius than in the identification step as we were identifying detections of stars that are now known radio stars.

\subsubsection{ASKAP Stokes \textit{I} upper limits}

ASKAP has performed many repeat observations of the sky with a range of integration times, from a few minutes to 12 hours. This means that the sensitivity varies depending on the integration time, as well as the frequency. Radio stars are also known to be highly variable \citep[e.g.][]{srsc}. This means that there are many more ASKAP observations of SRSCv2.0 stars then there are detections in the \texttt{selavy} Stokes \textit{I} source catalogues. In some fields, \texttt{selavy} is not applied to the edge of the field where the noise is typically higher. This means that there are some cases where a star is detected, but that detection is not in the \texttt{selavy} component catalogue.

In this version of the SRSC, we aim to include both these missed, edge-case detections and the ASKAP non-detections of the stars. To do this, we needed to (i) download all of the publicly available ASKAP images of all of the stars and (ii) extract the flux densities and RMS values.

To achieve (i), we used the CASDA cutout service to download image cutouts of every ASKAP Stokes \textit{I} observation of every SRSCv2.0 star. Each Stokes \textit{I} cutout was 4\arcmin$\times$4\arcmin\ around each star. These cutouts are available online\footnote{\url{https://doi.org/10.5281/zenodo.23875628}}.

We used \texttt{Aegean}\footnote{\url{https://github.com/PaulHancock/Aegean}} \citep{2012MNRAS.422.1812H,2018PASA...35...11H} to perform source finding and extract flux densities from the Stokes \textit{I} and Stokes \textit{V} image cutouts to achieve (ii).
We chose this method as there is some scatter in the positions of the stars from epoch to epoch as well as the uncertainty in the radio position. Using \texttt{Aegean} to search for a source allows the radio position to vary.

We used the standard \texttt{Aegean} method. We first ran the Background and Noise Estimation tool (\texttt{BANE}) on all images. This was followed by using \texttt{Aegean}.

We extracted the local RMS from the \texttt{BANE} output. If \texttt{Aegean} identified a source within 6\arcsec\ of the proper motion corrected position of the star that had a peak Stokes \textit{I} SNR$>5$, we recorded that value for the star. 
In cases where no source was identified using \texttt{Aegean}, we recorded the local RMS value and upper limit. The upper limits provided in SRSCv2.0 are $3\times$RMS.

We excluded detections where \texttt{Aegean} had an error in the flux density extraction indicated by a negative uncertainty in any column.

We removed non-detections where the observation had higher than expected RMS noise values in the Stokes \textit{I} images. We did this by dividing the \texttt{Aegean} extracted RMS values into observations with $t_{\mathrm{int}}\leq$1\,000\,s and observations with $t_{\mathrm{int}}>$1\,000\,s. For these two sets we determined the median RMS value for all observations. We removed observations where the RMS was five times higher the the median RMS of the set of observations. 

\subsubsection{ASKAP Stokes \textit{V} repeat detections and upper limits}

The ASKAP CASDA database includes both Stokes \textit{I} and Stokes \textit{V} images for most observations. We therefore aimed to include the Stokes \textit{V} detections and upper limits for the stars in the SRSCv2.0, where an ASKAP Stokes \textit{V} image was available. The ASKAP Stokes \textit{V} convention was adjusted in the ASKAPsoft pipeline \citep{2019ascl.soft12003G} from SB16000 to conform to the IAU/IEEE convention \citep[positive \textit{V} = RCP;][]{2021hai1.book..127R}. We have corrected the pre-SB16000 measurements in \rtab, but not the Stokes \textit{V} image cutouts, to agree with this convention.

Stokes \textit{V} \texttt{selavy} component catalogues are not part of the standard ASKAP processing and are therefore not available. To extract Stokes \textit{V} flux densities and upper limits, we followed the same cutout and \texttt{Aegean} method as described above for the ASKAP Stokes \textit{I} observations. We first retrieved Stokes \textit{V} 4\arcmin$\times$4\arcmin\ image cutouts for each each star. These cutouts are available online\footnote{\url{https://doi.org/10.5281/zenodo.23875628}}. We then used the standard \texttt{Aegean} method as described above. When using \texttt{Aegean} to extract the Stokes \textit{V} flux density, we included the \texttt{--negative} parameter to allow for negative flux densities.

Leakage can be present in Stokes \textit{V} images. To avoid including Stokes \textit{V} detections caused by leakage, we required a Stokes \textit{V} SNR$>5$ and $|V_{\mathrm{peak}}|/I_{\mathrm{peak}} > 0.08$ where both Stokes \textit{I} and \textit{V} values were recorded. We chose $|V_{\mathrm{peak}}|/I_{\mathrm{peak}} > 0.08$ as a conservative limit informed by the $|V_{\mathrm{peak}}|/I_{\mathrm{peak}} > 0.06$ used by \citet{2021MNRAS.502.5438P} to account for leakage. We treated observations where the \texttt{Aegean} Stokes \textit{V} measurement did not meet these thresholds as non-detections, recording the local RMS value and upper limits ($3\times$RMS).

The RMS noise in ASKAP Stokes \textit{I} images is typically higher than the RMS noise in ASKAP Stokes \textit{V} images, often due to bright sources in the Stokes \textit{I} images. In some cases the difference can be significant. This resulted in some cases where a star is detected in Stokes \textit{V} but not Stokes \textit{I}. In these cases, we used $3\times$RMS$_{\mathrm{I}}$ as the $V_I$ value to calculate $|V_{\mathrm{peak}}|/I_{\mathrm{peak}}$ and applied the same $|V_{\mathrm{peak}}|/I_{\mathrm{peak}} > 0.08$ requirement as above. This applies to 93 rows in \rtab\ corresponding to 74 stars.

\subsection{Star identification verification}

We applied tests to determine if any erroneous identifications were in the SRSC. As there are now many more observations of all stars, we performed these verification checks on both newly added stars and stars identified in SRSCv1.0. These tests included cross-matching to the Australian Telescope National Facility (ATNF) pulsar catalogue \citep{2005AJ....129.1993M}\footnote{\href{https://www.atnf.csiro.au/research/pulsar/psrcat}{https://www.atnf.csiro.au/research/pulsar/psrcat}}, checking for non-star identifications in SIMBAD, and manual inspection of stars with unusual luminosities, $F_{\mathrm{int}}/F_{\mathrm{peak}}>3$, or no SIMBAD identification.
Table\,\ref{tab: excluded stars} lists the stars excluded after verification and the reason for exclusion. For stars that were removed from SRSCv1.0, we did not re-number the following stars' identifiers to maintain consistency between versions.

\begin{table*}[]
    \centering
    \begin{tabular}{l|lP{11cm}}
        Star identifier & SRSC version & Reason for exclusion \\
        \hline
        Gaia DR3 6017423046276206720 & SRSCv2.0 & Unusually high luminosity. Likely confusion with a nearby, closer star. \\
        Gaia DR3 6126193058690691712 & SRSCv2.0 & Unusually high luminosity. Likely confusion with a nearby, closer star. \\
        Gaia DR3 5799949541899609600 & SRSCv2.0 & Unusually high luminosity. Identified as known long period radio transient ASKAP J$144834-685644$ \citep{2025MNRAS.542.1208A}. \\
        Gaia DR3 4600317759688297088 & SRSCv2.0 & Confused with nearby ($\sim6$\arcsec) QSO\\
        Gaia DR3 5573086105150410496 & SRSCv2.0 & Radio detection was identified as one lobe of a double-lobed radio source\\
        HD 26676 & SRSCv2.0 & First identified as a radio star by \citet{1977Natur.269..581S}. The radio source (Figure\,\ref{fig: HD 26676}) is highly extended and resembles a double-lobed galaxy.\\
        WRAY 15-682 & SRSCv1.0 & Radio detection is an extended radio bubble around the star, shown in Figure\,\ref{fig: WRAY 15-682}. Varying sensitivity and $uv$-coverage in the different ASKAP images means that the brighter central region is not apparent in most images and the source appears only as an unresolved bubble.\\
        Gaia DR3 3117120863523946368 & SRSCv1.0 & We identified this star as a duplicate of Ross 614, which was also included in SRSCv1.0. We therefore removed Gaia DR3 3117120863523946368.
    \end{tabular}
    \caption{Sources removed from the SRSC and the reason they were removed. We have also included a column identifying which version of the SRSC the star was initially included in.}
    \label{tab: excluded stars}
\end{table*}

\begin{figure}
\caption{ASKAP Stokes \textit{I} image cutout of HD 26676 from the FLASH survey. This was observed on 2026-02-14 with an integration time of 7216\,s and a central frequency of 855.5\,MHz.
The white cross in both images represents the \textit{Gaia} J2016 position of HD 26676. The proper-motion amplitude of the star is 30.5\,mas/yr. Red contours at 0.5, 2.4, 4.3, 6.2, 8.1 and 10.0 mJy show the morphology of the radio emission.}
\includegraphics[width=\columnwidth]{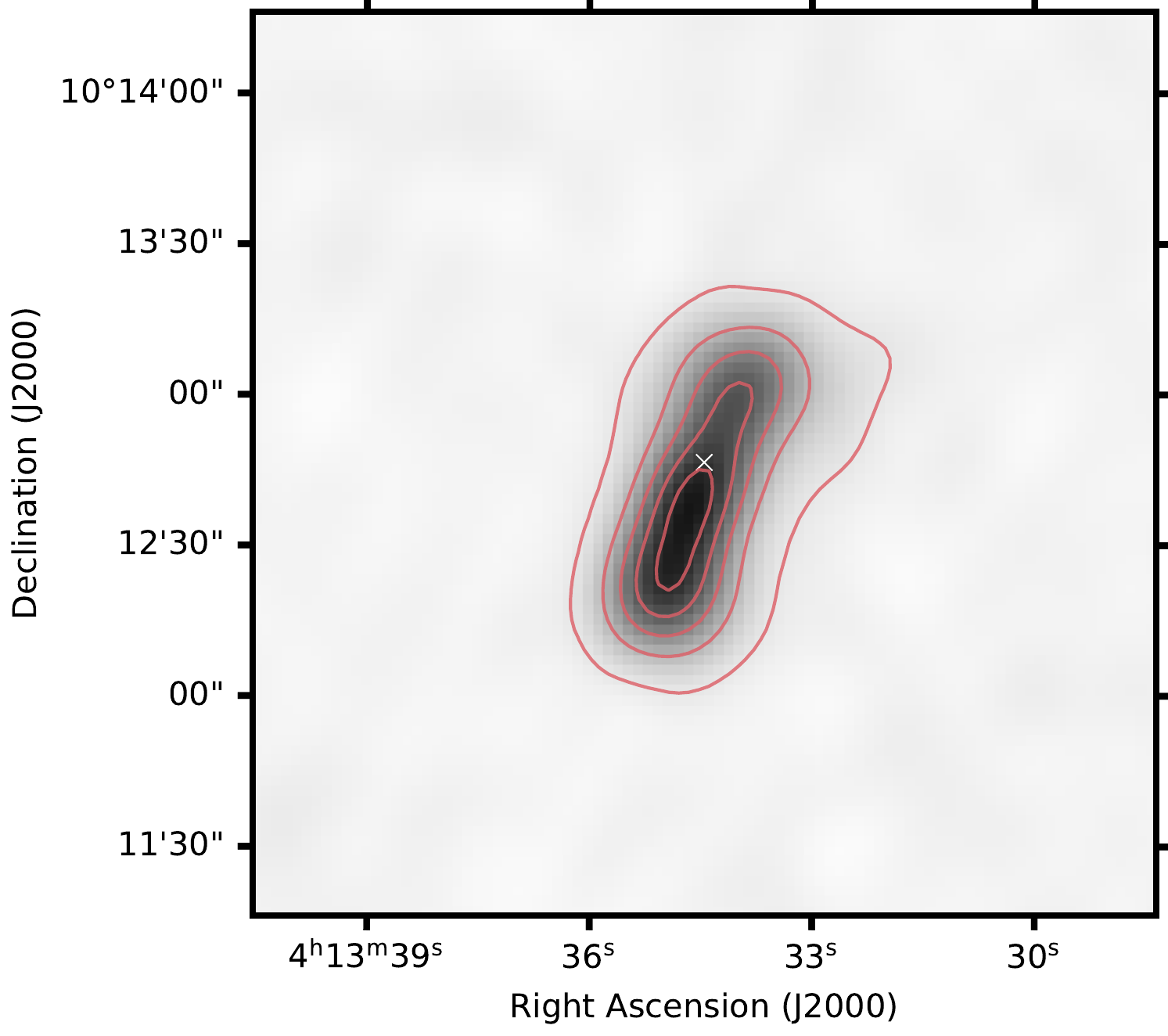}
\label{fig: HD 26676}
\end{figure}

\begin{figure}
\caption{ASKAP Stokes \textit{I} image cutout of WRAY 15-682. This is an EMU image observed on 2024-03-25 with a central frequency of 943.5\,MHz. The white cross in both images represents the \textit{Gaia} J2016 position of WRAY 15-682. The proper-motion amplitude of the star is 6.5\,mas/yr. Red contours at 0.5, 2.4, 4.3, 6.2, 8.1 and 10.0 mJy show the morphology of the radio emission.}
\includegraphics[width=\columnwidth]{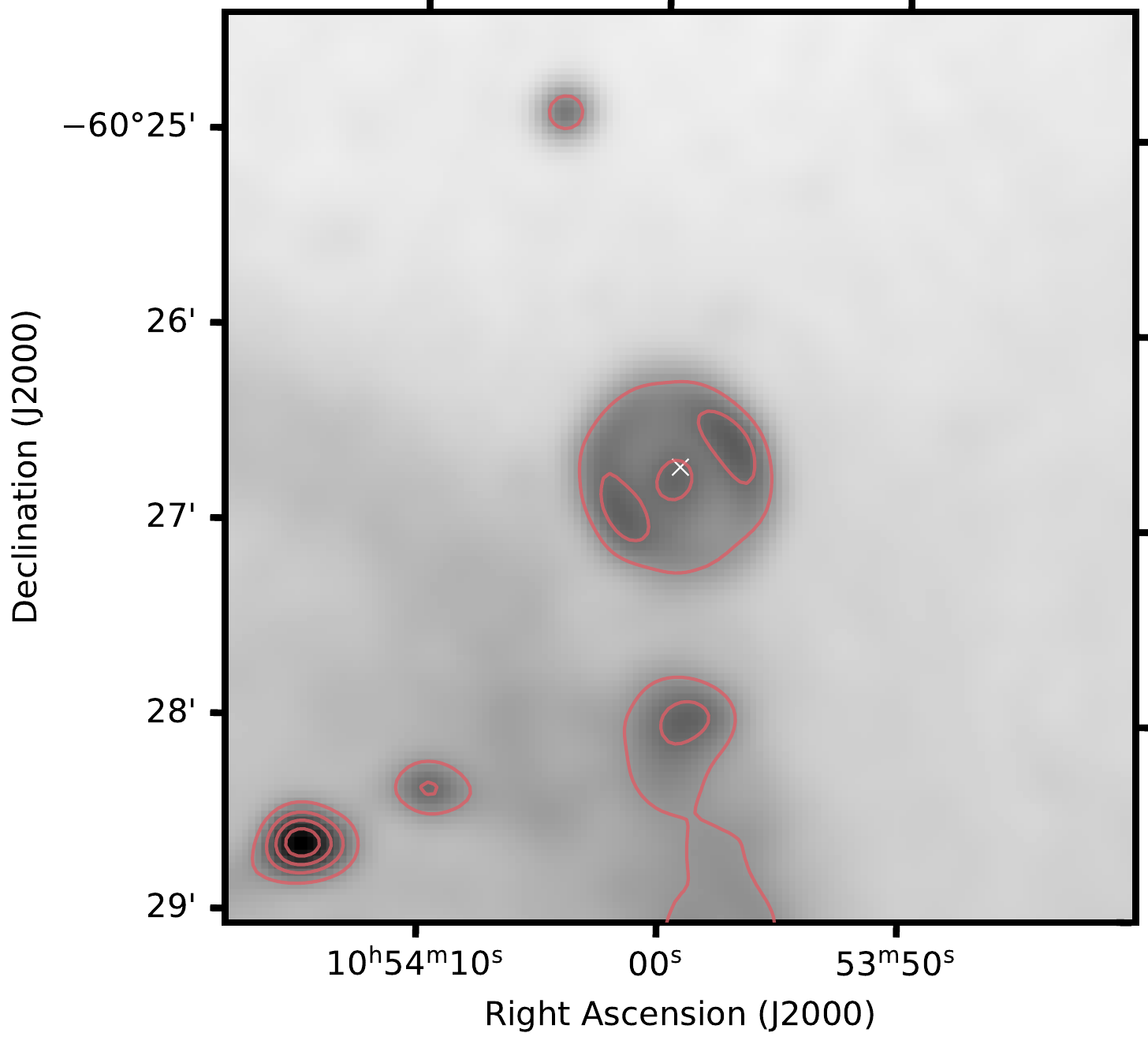}
\label{fig: WRAY 15-682}
\end{figure}

\subsubsection{Possible binary systems}

Some pairs of stars were identified as the same radio source without identification as binary systems in the literature. These pairs of sources were:
\begin{enumerate}
    \item \label{bin1} Gaia DR3 2890290412120413312 and\\ Gaia DR3 2890290412120413440
    \item \label{bin2} Gaia DR3 2177958025812096256 and\\ Gaia DR3 2177958025822091520
    \item \label{bin3} Gaia DR3 5337278278787851136 (WR 38b) and\\ Gaia DR3 5337278278787846784 (WR 39)
\end{enumerate}

Pairs \ref{bin1} and \ref{bin2} are pairs of stars that have a small separation, and the two stars in each pair have similar proper motions and distances. We therefore label both pairs as a binary systems. 

Pair \ref{bin3} consists of two different Wolf Rayet binaries that are not associated with each other. To remove them as duplicates in the set of unique SRSC radio stars, we have allocated them a binary system flag.

\section{Changes to the SRSC format}
\label{sec: srsc changes}

We have minimised the changes to the SRSC \stab\ and \rtab. 
The \stab\ includes new columns with identifiers for each star from a variety of surveys. As in SRSCv1.0, these identifiers were found exclusively using SIMBAD \citep{simbad}. If a star had an identifier from the survey linked in SIMBAD, that identifier was included. We did not cross-match to any surveys using any other method. SRSCv1.0 included identifiers from:
\begin{itemize}
    \item \textit{Gaia} DR3 \citep{GaiaMission,GaiaDR3,GaiaDR3_Validation}
    \item Tycho \citep{TYCHO_2,TYCHO_2_Validation}
    \item Hipparcos \citep{hipparcos}
    \item 2MASS \citep{2MASS}
    \item GCVS \citep{GCVS}
    \item UCAC4 \citep{UCAC4}
\end{itemize}
SRSCv2.0 includes the above identifiers, and now also includes identifiers from:
\begin{itemize}
    \item \textit{ROSAT} all-sky survey bright source catalogue \citep[1RXS;][]{1999A&A...349..389V}
    \item \textit{TESS} Input Catalogue \citep[TIC;][] {2018AJ....156..102S,2019AJ....158..138S}
    \item Wide-field Infrared Survey Explorer Final Release Source Catalog Identifier \citep[WISE;][]{2010AJ....140.1868W,2012wise.rept....1C}
    \item AllWISE source catalog identifier \citep{2010AJ....140.1868W,2011ApJ...731...53M}.
    \item The Fifth Catalogue of Nearby Stars \citep{2023AA...670A..19G}
\end{itemize}
These identifications were found by querying SIMBAD using \texttt{astroquery}\footnote{\href{https://astroquery.readthedocs.io/en/latest/simbad/simbad.html}{https://astroquery.readthedocs.io/en/latest/simbad/simbad.html}}. We searched for each source based on the names that we had available to us.

The Identification\_method column in the \stab\ is the same as in SRSCv1.0. However, it now includes a value (32) for a star identified in previous studies. This is to indicate those stars identified in the literature search described in Section\,\ref{sec: lit search}.

A full description of the \stab\ is shown in Table\,\ref{tab: star table}.

There are two new columns in the \rtab: \\ I\_measurement\_type and V\_measurement\_type. \\ I\_measurement\_type and V\_measurement\_type indicate whether the recorded Stokes \textit{I} and Stokes \textit{V} (respectively) peak and integrated flux density values are detections (Detection), upper limits from past studies (Upper limit), \texttt{Aegean} extracted detections (Aegean detection), \texttt{Aegean} extracted upper limits (Aegean upper limit), VASTER measurements (VASTER), or if no measurement is available (No measurement). The only case where no Stokes \textit{I} measurement was available was for the Low Frequency Array \citep[LOFAR;][]{2013A&A...556A...2V} Two-metre Sky Survey \citep[LoTSS;][]{2017A&A...598A.104S,2022A&A...659A...1S} in Stokes \textit{V} \citep[V-LoTSS][]{vlotss} measurements included in SRSCv1.0. VASTER was included as a separate flag as the method for measuring the flux density is different to typical ASKAP \texttt{selavy} measurements \citep{2026arXiv260620067W}.

Some rows in the SRSCv1.0 \rtab\ have now been removed. 
These were ASKAP observations that have since been further reviewed by the ASKAP telescope team and survey teams and have been rejected due to quality issues. Many of these observations have since been reprocessed. This means that the reprocessed detection has been included in the \rtab. For some observations reprocessing could not be performed and the detection has been removed from the \rtab\ entirely.

A full description of the \rtab\ columns is shown in Table\,\ref{tab: radio table}.

\section{Properties of stars in SRSCv2.0}
\label{sec: star properties}

There are now \srsctotstars\, total stars in the SRSC. If we only count binary stars as one star rather than two, there are \srscunistars\, unique radio stars. Some properties of SRSCv2.0 include:
\begin{itemize}
    \item 1\,252 stars that were not in SRSCv1.0
    \item \hassimbad\, stars that are in SIMBAD
    \item \hasgaia\, that are in Gaia DR3
    \item \srscradobsuni\, radio observations of the \srscunistars\, unique radio stars, including \srscIdet\, Stokes \textit{I} detections (plus \srscvasterobs\, VASTER measurements), compared to 3\,405 Stokes \textit{I} detections in SRSCv1.0
    \item \srscVdet\, Stokes \textit{V} detections of \srscVdetuni\, of the \srsctotstars\, total radio stars
    \item \multiRadio\, unique stars have multiple radio detections, leaving \oneRadio\, with only a single radio detection (plus one star with only VASTER measurements)
    \item If we consider only ASKAP observations:
    \begin{itemize}
        \item \multiASKAP\, stars have multiple detections
        \item \oneASKAP\, have a single ASKAP detection
        \item 194 have been observed but not detected using ASKAP
        \item 75 have not been observed by ASKAP
    \end{itemize}    
\end{itemize}

\begin{figure*}
\caption{Sky map in Galactic coordinates showing the positions of the \srsctotstars\, stars in SRSCv2.0. Stars in the Scorpius-Centaurus association are circled in dark purple and stars in the Orion-Perseus complex are circled in orange.
The background shows diffuse radio emission at 
888\,MHz plotted using the Python interface to Global Diffuse Sky Models \citep[\href{https://github.com/telegraphic/pygdsm}{\texttt{pyGDSM}}][]{2016ascl.soft03013P}  package.
}
\includegraphics[width=\columnwidth]{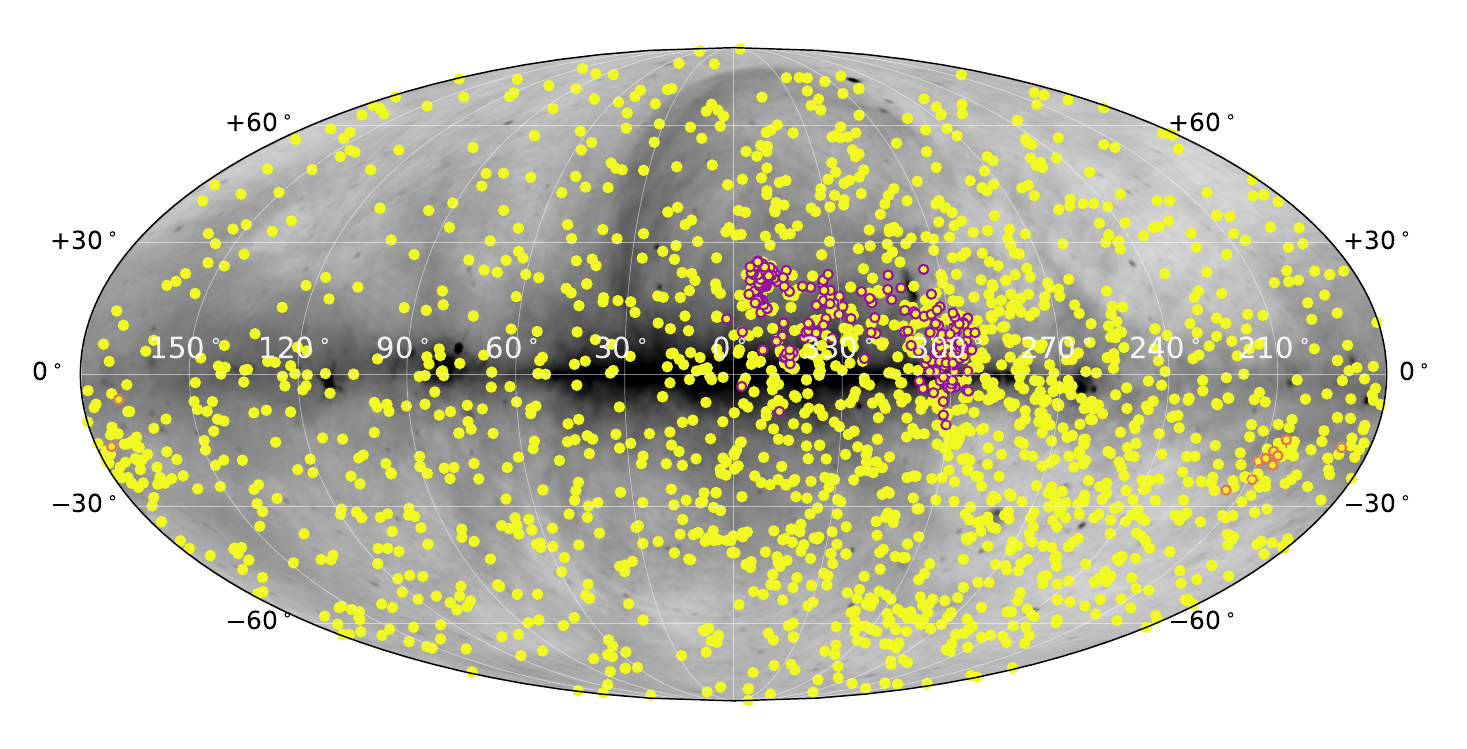}
\label{fig: skymap}
\end{figure*}

\begin{figure}
\caption{Histogram of the \texttt{rgeo} distances \citet{2021AJ....161..147B} for 1\,968 of the \srsctotstars\, stars in SRSCv2.0.}
\includegraphics[width=\columnwidth]{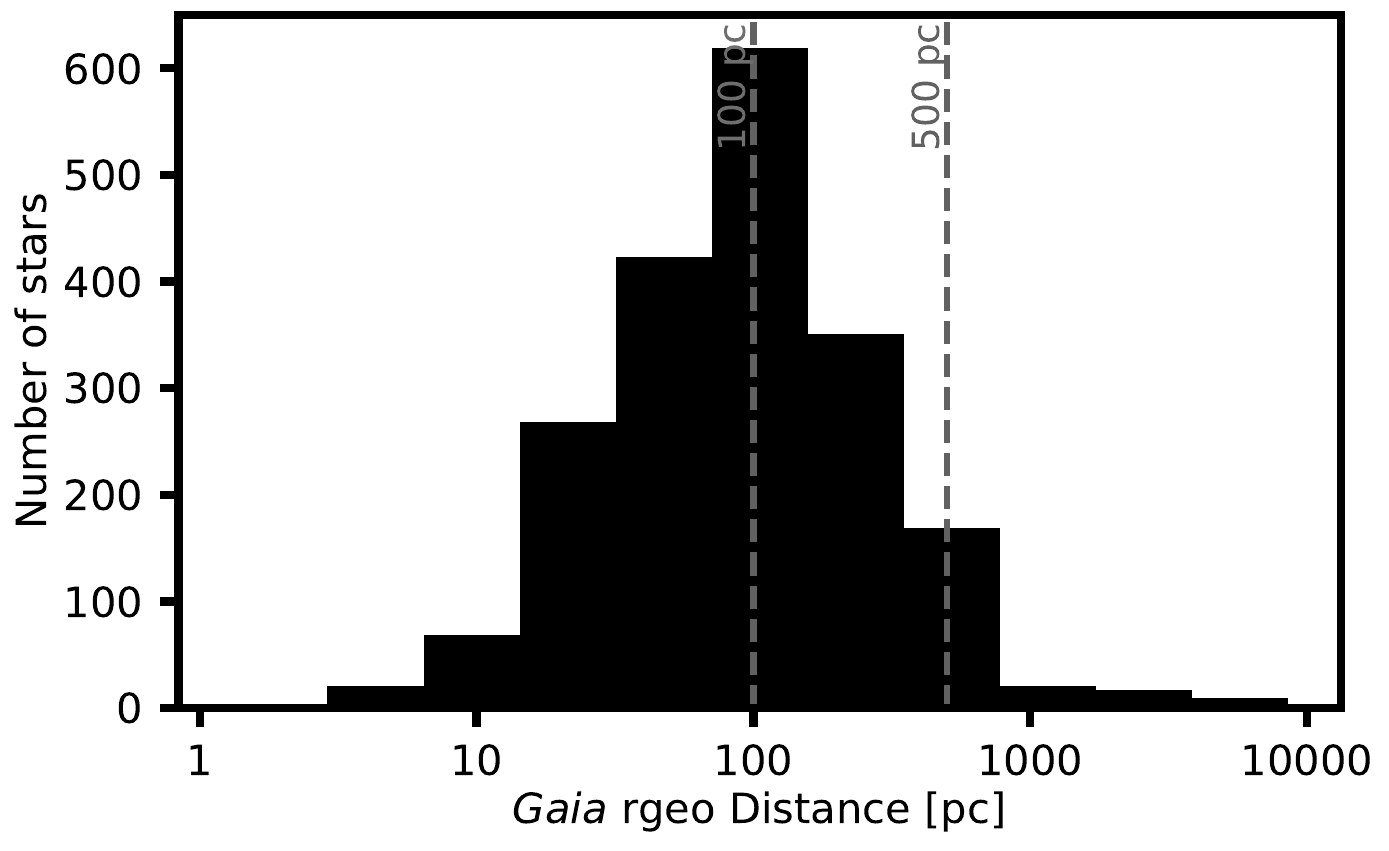}
\label{fig: dist hist}
\end{figure}

\begin{figure*}
\caption{Wedge plots showing the Galactic longitude of the stars and the distance, coloured by the median radio flux density. The left plot shows all SRSC stars with the radial axis showing the $\mathrm{log}_{10}$ of the distance to each star. The right plot shows the stars within 500\,pc. In both plots we can see the overdensities corresponding to the Sco-Cen Association.}
\includegraphics[width=0.43\columnwidth]{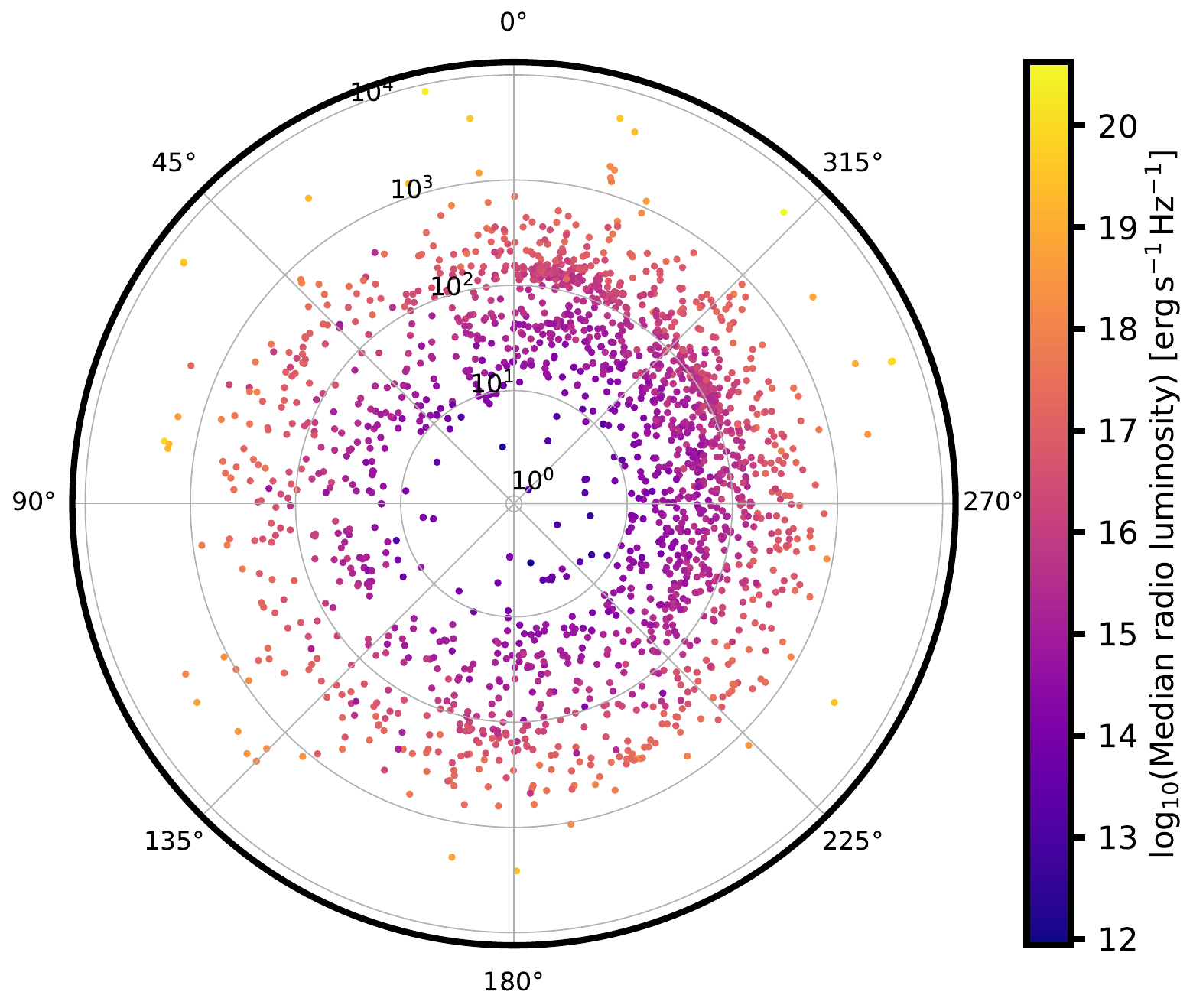}
\includegraphics[width=0.43\columnwidth]{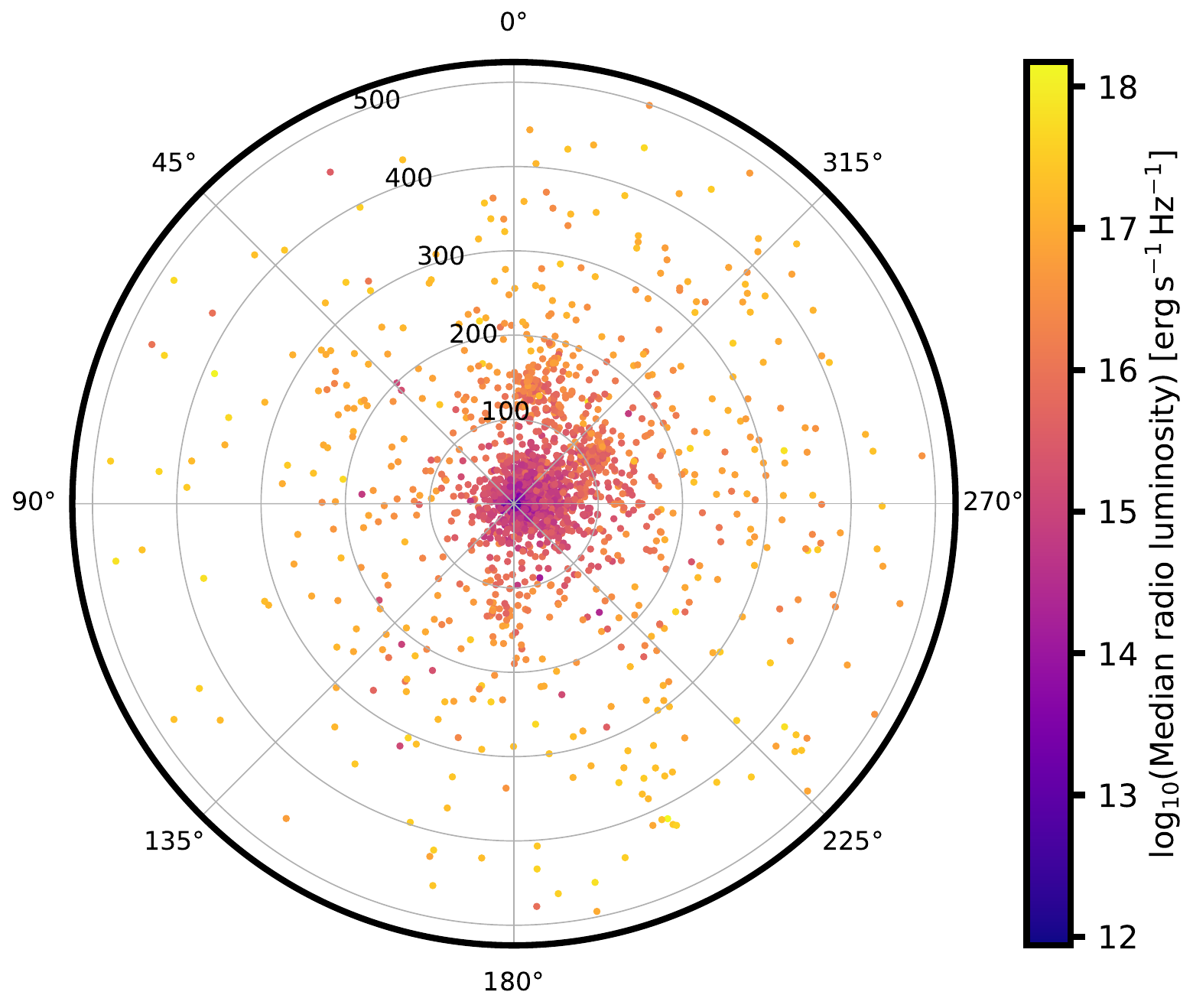}
\label{fig: wedges}
\end{figure*}

We show a sky map of the SRSCv2.0 stars in Figure\,\ref{fig: skymap}. Of the \srsctotstars\, total stars, 1\,968 have a geometric distance (\texttt{rgeo}) from \citet{2021AJ....161..147B}. We show the distribution of distances in Figure\,\ref{fig: dist hist}.  We can see that stars are distributed relatively evenly across the sky, with more stars on the right (southern hemisphere) of Figure\,\ref{fig: skymap} due to the repeat coverage of the sky by ASKAP. Most of the stars in the SRSC are closer than 500\,pc. We can see in the wedge plots in Figure\,\ref{fig: wedges} that there is a distance dependence on the luminosity. This is because of the sensitivity bias of the radio telescopes \citep[Malmquist bias][]{1922MeLuF.100....1M,1925MeLuF.106....1M}.

We identified 204 unique (207 total) SRSCv2.0 stars in the Scorpius Centaurus (Sco-Cen) complex using the member identification by \citet{2022AJ....163...24L}. Sco-Cen is is an OB association containing stars with ages $10$--$20$\,Myr. The association is $\sim100$--$200$\,pc away, making it the closest OB association to the Sun. We can see an over-density of stars in the sky map in Figure\,\ref{fig: skymap} caused by stars in Sco-cen. There are also more stars at $\sim100$--$200$\,pc than expected in Figure\,\ref{fig: dist hist}, similarly caused by stars in Sco-Cen. We identified thirteen stars in the Orion-Perseus complex using the Montreal Open Cluster Database \citep[MOCAdb;][]{2026ApJS..287....8G}.

\subsection{Colour magnitude diagram}
\label{sec: CMD}

\begin{figure*}
\caption{Colour-magnitude diagram of the SRSCv2.0 stars with a \textit{Gaia} \texttt{rgeo} distance. The radio luminosity is based on the median peak flux density regardless of frequency. There are 21 stars in the SRSC with no peak Stokes \textit{I} flux density recorded, the median integrated flux density regardless of frequency is shown here for those stars.
}
\includegraphics[width=\columnwidth]{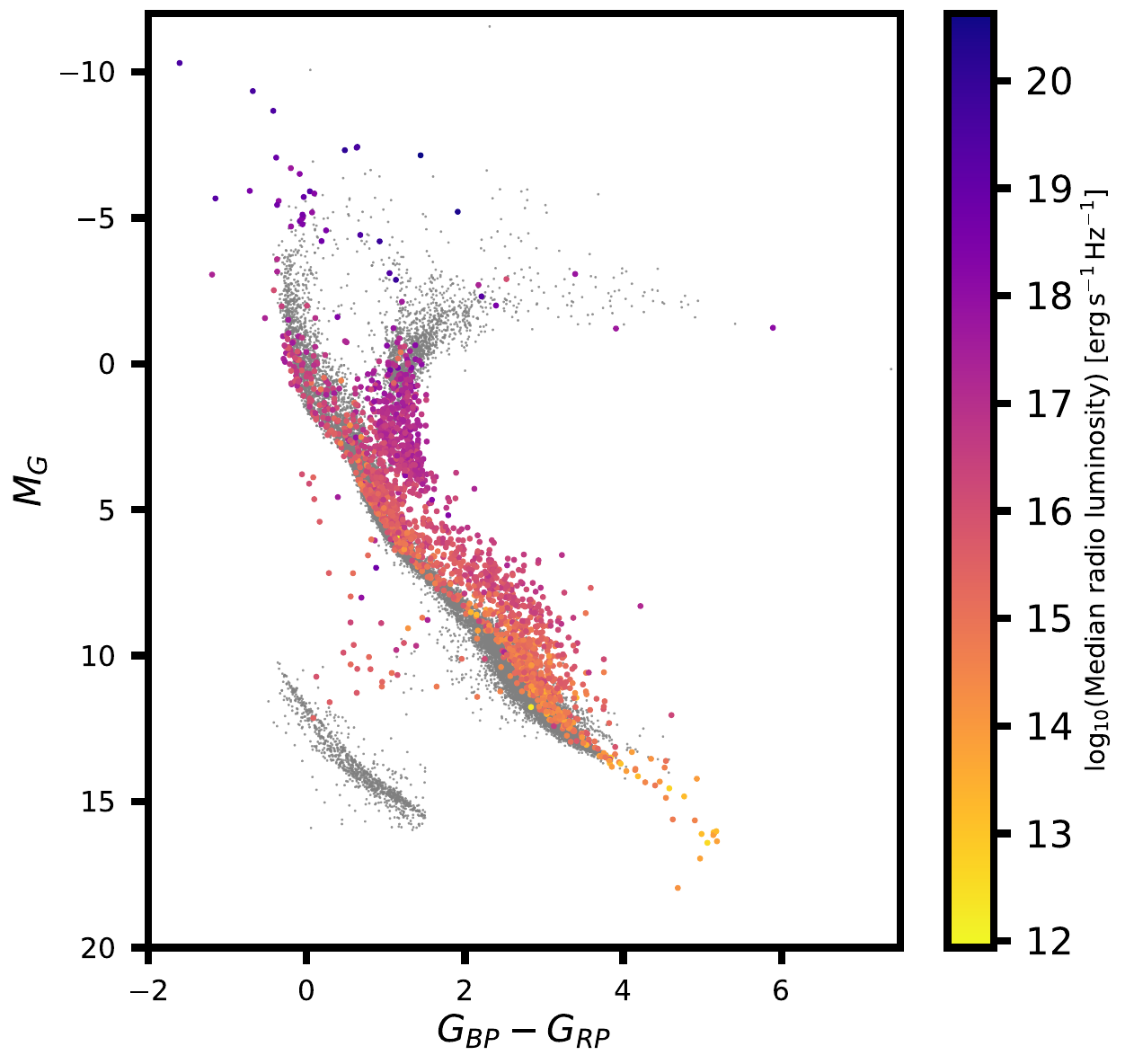}
\label{fig: cmd}
\end{figure*}

The colour-magnitude diagram (CMD) in Figure\,\ref{fig: cmd} shows the SRSCv2.0 using the \textit{Gaia} \texttt{rgeo} distance to calculate the absolute G magnitude. The specific radio luminosity is from the median peak flux density of each star. The radio luminosity does not take different frequencies into account. The G magnitude and $BP-RP$ colour have been extinction and redenning corrected using the CTIO V dust model in the \texttt{mwdust} package \citep{2016ApJ...818..130B}\footnote{\href{https://pypi.org/project/mwdust/}{https://pypi.org/project/mwdust/}}. We used $A_G = 0.789 \times A_V$ and $E(BP-RP) = 0.413 \times A_V$ according to \citet{2019ApJ...877..116W}. All of the stars below the main sequence are cataclysmic variables (CVs) that have previously been identified as radio emitting, except for Gaia DR3 1846427022035230592 and~ 961025698716736768 from SRSCv1.0.

\subsection{\gudel--Benz relation}
\label{sec: GB}

\begin{figure*}
\caption{\gudel--Benz relation showing the ROSAT X-ray luminosities on the left and the eROSITA luminosities on the right. The same median radio luminosity values as in Figure\,\ref{fig: cmd} were used here. We have highlighted the stars in the Sco-Cen association, stars in the Ori-Per cluster, and candidate RS CVns in both plots. We have included radio and X-ray detected UCDs from \citet{2024A&A...687A..95M}.}
\includegraphics[width=\columnwidth]{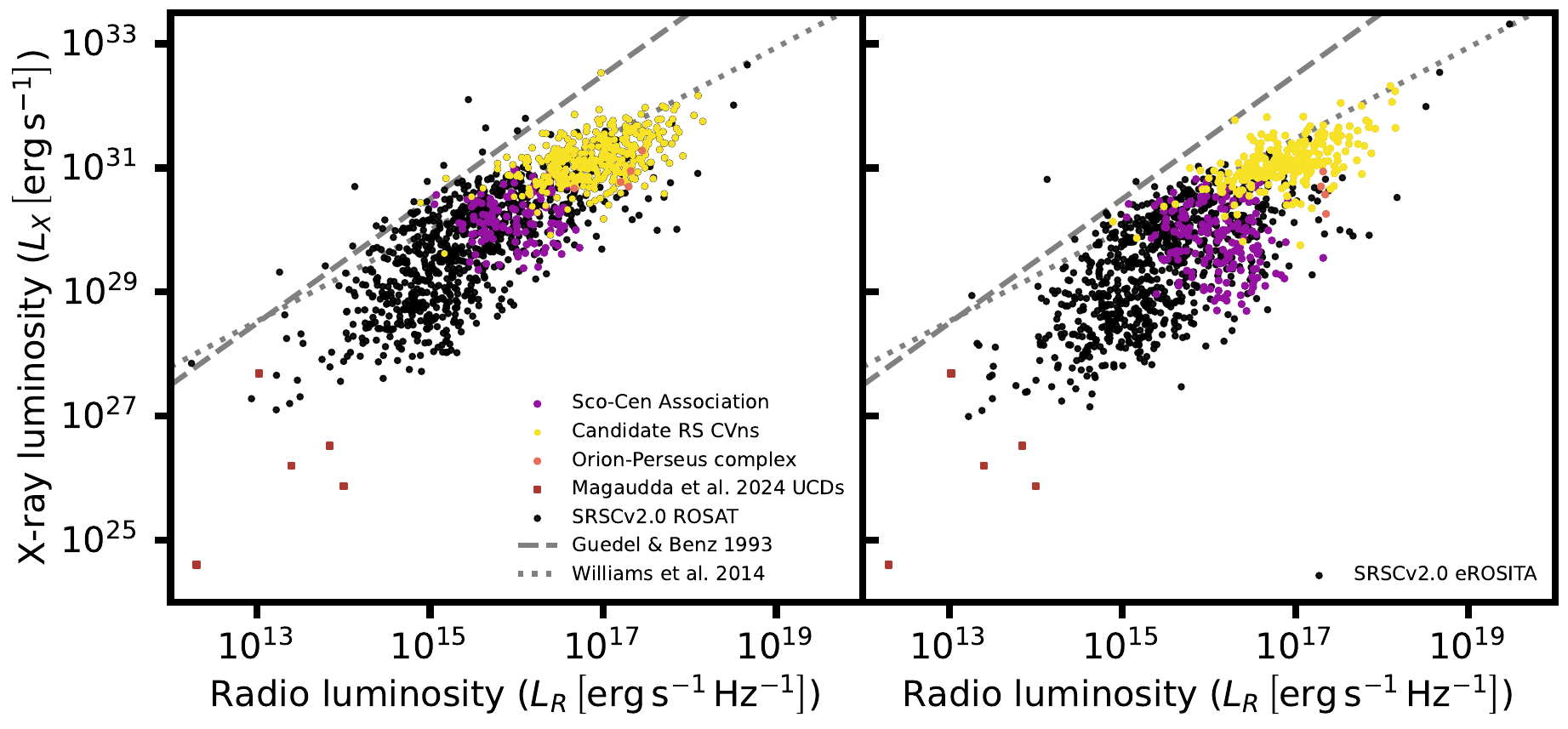}
\label{fig: GB}
\end{figure*}

The \gudel--Benz relation is a correlation between the radio and X-ray luminosity of active stars. The relation implies that the corona is heated by the same mechanism that accelerates non-thermal electrons. It was originally demonstrated using simultaneous radio luminosities at $5$--$9$\,GHz and X-ray luminosities in the soft X-ray band ($\sim0.1$--$2.4$\,keV) \citep{1993ApJ...405L..63G}. We show the \gudel--Benz relation for SRSCv2.0 stars in Figure\,\ref{fig: GB}. There are 1\,363 SRSC stars with both a ROSAT \citep{ROSAT_RASS,2000IAUC.7432....3V} flux and an \texttt{rgeo} distance, and 1\,231 SRSC stars with both an eROSITA \citep[extended ROentgen Survey with an Imaging Telescope Array,][]{2021A&A...647A...1P} flux and an \texttt{rgeo} distance. We also show ultracool dwarfs (UCDs) from \citet{2024A&A...687A..95M}. The original \gudel--Benz relation from \citet{1993ApJ...405L..63G} is defined by the relation $L_X/L_R \approx 10^{15.5}$ where $L_R$ ($\mathrm{erg}\,\mathrm{s}^{-1}\,\mathrm{Hz}^-1$) and $L_X$ ($\mathrm{erg}\,\mathrm{s}^{-1}$) are the quiescent radio specific and X-ray luminosities respectively. We now more commonly use the fitted relation from \citet{2014ApJ...785....9W}: $\log_{10}\left[ L_R \right] = 1.36\left( \log_{10}\left[ L_X \right] - 18.96 \right)$.

\begin{figure}
\caption{Selected subsets shown in Figure\,\ref{fig: GB}. The candidate RS CVns shown here and in Figure\,\ref{fig: GB} are not confirmed RS CVns; however, RS CVn typically occupy this region of the CMD \citep{2022ApJ...927..222L}. We performed cuts on colour and magnitude to select this region, where $-1.6 < M_{G} < 4.5$ and $0.7 < BP-RP < 1.7$ and $M_{G} < 3.6 \times (BP-RP) - 0.09$. }
\includegraphics[width=\columnwidth]{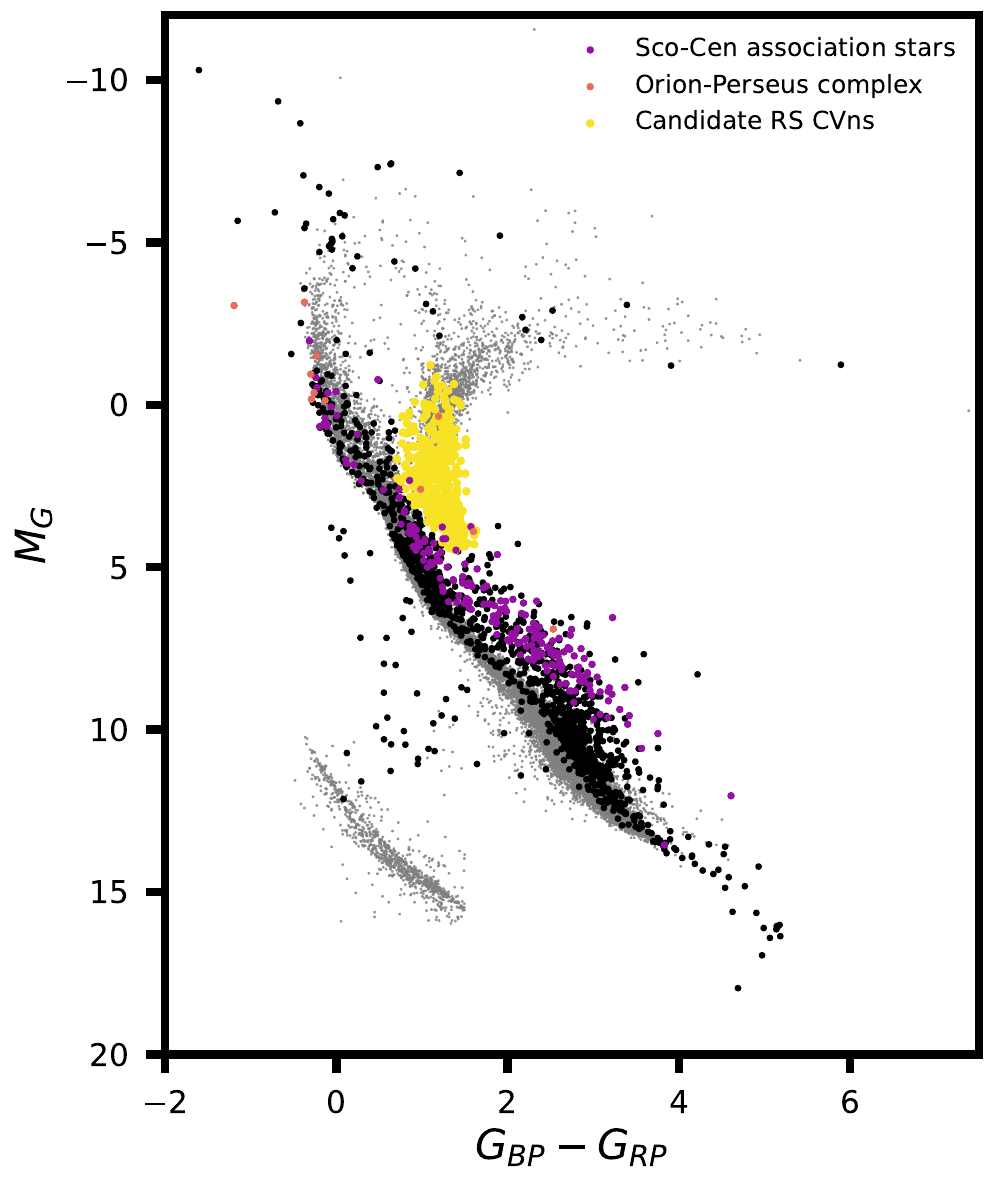}
\label{fig: GB CMD}
\end{figure}

The \gudel--Benz plots shown in Figure\,\ref{fig: GB} were constructed using radio and X-ray detections that are not strictly simultaneous. We also do not consider frequency or time variability in our measurements of the median radio flux density. We have highlighted the stars from the Sco-Cen association and Orion-Perseus complex as well as likely RS CVn type stars, the positions of these stars in the colour-magnitude diagram are shown in Figure\,\ref{fig: GB CMD}. 

We can see in Figure\,\ref{fig: GB} that the population of stars that occupy the expected region for RS CVns adheres most closely to the \citet{2014ApJ...785....9W} \gudel--Benz relation. In general, the SRSC stars do not align with the \citet{1993ApJ...405L..63G} relation. Stars with lower X-ray and radio luminosities deviate from both \gudel--Benz relations and are either over-luminous in the radio or under-luminous in the X-ray. These stars are typically the cooler M dwarfs. This trend continues down to the UCDs. A detailed investigation of how the \gudel--Benz varies with e.g. stellar type, binarity, and frequency will be performed as part of future work.

\subsection{Rotation activity relation}
\label{sec: Rossby}

\begin{figure}
\caption{The ratio of the radio luminosity to the bolometric luminosity against a proxy for the Rossby number: $P^{-2}R^{-4}\approx\frac{1}{R_{o}^2}$ \citep{2014ApJ...794..144R}. We have highlighted the stars from the Sco-Cen association and Orion-Perseus complex as well as likely RS CVn type stars, shown in Figure\,\ref{fig: GB CMD}. We used the minimum radio luminosity for each star as the frequency of the measurement is needed to calculate $L_{\mathrm{rad}}/L_{\mathrm{bol}}$.}
\includegraphics[width=\columnwidth]{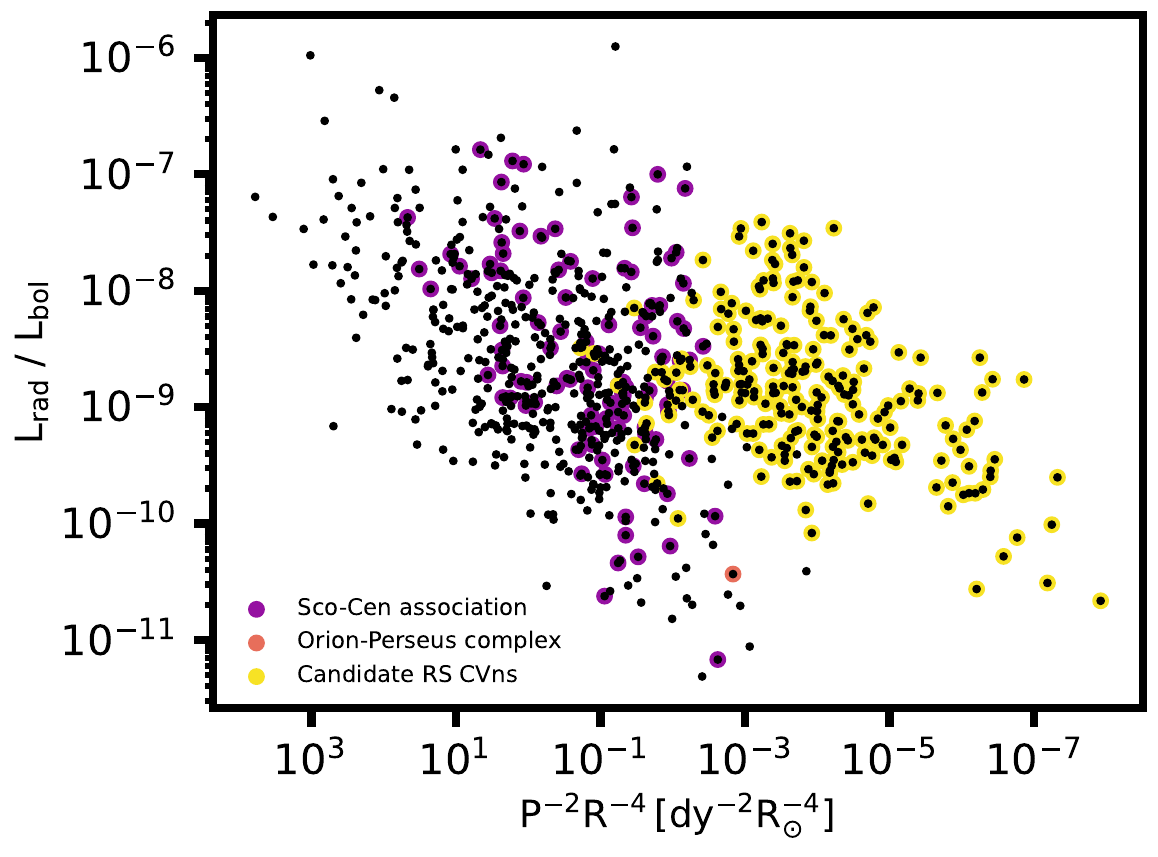}
\label{fig: Rossby}
\end{figure}

The Rossby number is given by $\mathrm{R_o}=P/\tau$ where $P$ is the rotation period of a star and $\tau$ is the convective turnover time. Rotation period has long been associated with magnetic activity and where magnetic activity is inversely proportional to $\mathrm{R_o}$ \citep{1978GApFD...9..241D,2001MNRAS.326..877M,2014ApJ...794..144R}. It is therefore often used to show magnetic activity scaling.
We used a proxy for the Rossby number where $P^{-2}R^{-4}\approx\frac{1}{R_{o}^2}$ \citep{2014ApJ...794..144R}, where $R$ is the stellar radius. 
We used the \textit{TESS} All-Sky Rotation Survey \citep[TARS;][]{2026ApJS..284...75B} to find the rotation periods of 1\,229 stars in the SRSCv2.0, and  the astrophysical parameters from the Gaia DR3 Astrophysical Parameters\footnote{\href{https://gaia.aip.de/metadata/gaiadr3/astrophysical_parameters/}{https://gaia.aip.de/metadata/gaiadr3/astrophysical\_parameters/}} to find the stellar radius 
(\texttt{radius\_gspphot}) and bolometric luminosity 
(\texttt{lum\_flame}). There are 1\,072 stars in SRSCv2.0 that have both a radius and bolometric luminosity value. Of those stars, 777 have a period from TARS as well as a radius, bolometric luminosity,
and the required radio information. We show those 777 stars in Figure\,\ref{fig: Rossby}.
We can see that as the Rossby number increases the radio luminosity decreases relative to the bolometric luminosity. This decrease is steeper for main sequence stars than it is for the candidate RS CVn systems. Further investigation of the relationship between radio luminosity and stellar properties such as the Rossby number will be part of future work.

\subsection{WISE colour-colour diagram}
\label{sec: WISE colour-colour}

\begin{figure}
\caption{WISE colour-colour diagram showing the stars with WISE information from SRSCv2.0 and the WISE regions from \citet{2010AJ....140.1868W}. The region where $[3.4]-[4.6] > 1$ or $[4.6]-[12] > 1$ is shaded in pale blue.}
\includegraphics[width=\columnwidth]{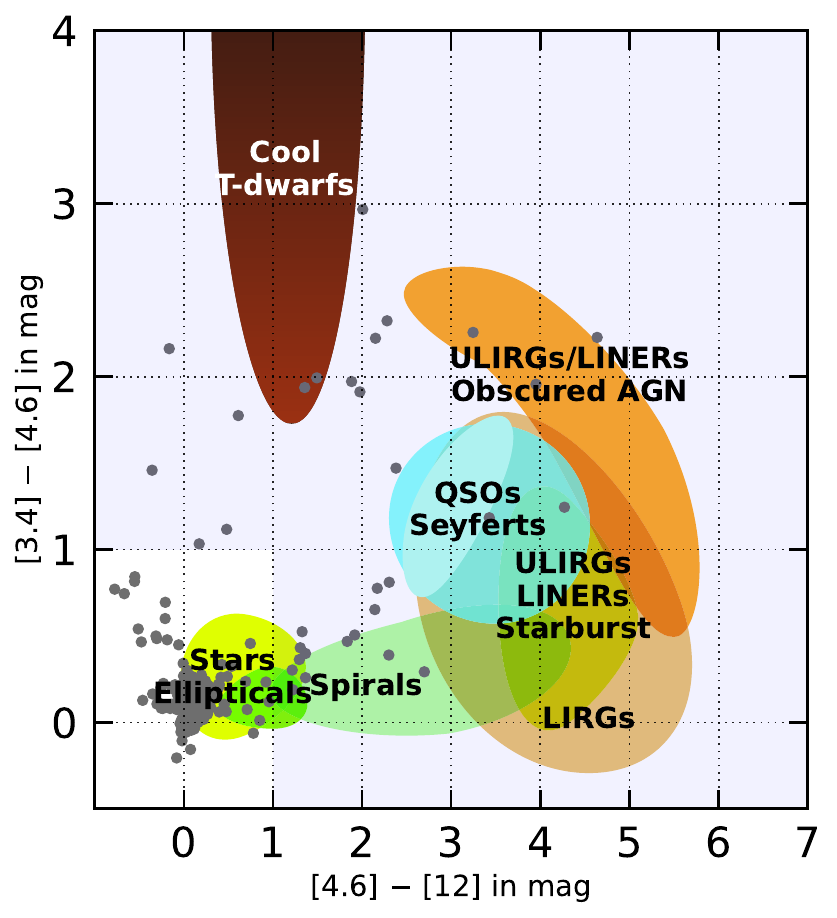}
\label{fig: WISE}
\end{figure}

There are 361 stars in SRSCv2.0 that have a  Wide-field Infrared Survey Explorer Final Release Source Catalog Identifier \citep{2010AJ....140.1868W,2012wise.rept....1C} identifier recorded in SIMBAD. We used those WISE identifiers to obtain the WISE colours for those stars. The WISE colour-colour plot \citep{2010AJ....140.1868W} is shown in Figure\,\ref{fig: WISE}. We can see that most SRSC stars are in the expected region for stars. We manually inspected the stars with either $[3.4]-[4.6] > 1$ or $[4.6]-[12] > 1$. All such stars were either known brown dwarfs, colliding wind binaries, or cataclysmic variables.

\section{Summary}
\label{sec: summary}

We have presented a new version of the SRSC: SRSCv2.0. This new version contains over 2\,000 stars, more than doubling the number of stars presented in SRSCv1.0. SRSCv2.0 includes over 68\,000 observations of the \srsctotstars\ radio stars. SRSCv2.0 includes ASKAP Stokes \textit{V} detections and non-detections where available. We have also presented some of the properties of the stars in SRSCv2.0 using the CMD, \gudel--Benz relation, and Rossby number. SRSCv1.0 has already been used for many science cases, SRSCv2.0 increases the potential science cases with more than double the number of stars and twenty times the number of radio observations.

\section*{Acknowledgements}
LND would like to thank the stellar astronomy community in Australia for their support and for discussions and questions at the yearly national stars and planets meetings and at the Stellar and Planetary Research in Greater Sydney (SPRIGS) meetings.

LND would like to acknowledge the Gadigal People of the Eora nation, the traditional owners of the land on which most of this work was completed.

Part of this research was conducted as part of the Australian Research Council Centre of Excellence for Gravitational Wave Discovery (OzGrav), project number CE230100016.  DK was suported by NSF grant AST-2511757. 

This scientific work uses data obtained from Inyarrimanha Ilgari Bundara, the CSIRO Murchison Radio-astronomy Observatory. We acknowledge the Wajarri Yamaji People as the Traditional Owners and Native Title Holders of the Observatory site. CSIRO’s ASKAP radio telescope is part of the Australia Telescope National Facility (\url{https://ror.org/05qajvd42}). Operation of ASKAP is funded by the Australian Government with support from the National Collaborative Research Infrastructure Strategy. ASKAP uses the resources of the Pawsey Supercomputing Research Centre. Establishment of ASKAP, Inyarrimanha Ilgari Bundara, the CSIRO Murchison Radio-astronomy Observatory and the Pawsey Supercomputing Research Centre are initiatives of the Australian Government, with support from the Government of Western Australia and the Science and Industry Endowment Fund.

This paper includes archived data obtained through the CSIRO ASKAP Science Data Archive, CASDA (\url{http://data.csiro.au}).

This work has made use of data from the European Space Agency (ESA) mission
\href{https://www.cosmos.esa.int/gaia}{\it Gaia}, processed by the {\it Gaia}
Data Processing and Analysis Consortium (\href{https://www.cosmos.esa.int/web/gaia/dpac/consortium}{DPAC}). Funding for the DPAC
has been provided by national institutions, in particular the institutions
participating in the {\it Gaia} Multilateral Agreement.

This work uses data from eROSITA, the soft X-ray instrument aboard SRG, a joint Russian-German science mission supported by the Russian Space Agency (Roskosmos), in the interests of the Russian Academy of Sciences represented by its Space Research Institute (IKI), and the Deutsches Zentrum f{\"u}r Luft- und Raumfahrt (DLR). The SRG spacecraft was built by Lavochkin Association (NPOL) and its subcontractors, and is operated by NPOL with support from the Max Planck Institute for Extraterrestrial Physics (MPE).
The development and construction of the eROSITA X-ray instrument was led by MPE, with contributions from the Dr. Karl Remeis Observatory Bamberg \& ECAP (FAU Erlangen-N{\"u}rnberg), the University of Hamburg Observatory, the Leibniz Institute for Astrophysics Potsdam (AIP), and the Institute for Astronomy and Astrophysics of Universit{\"a}t T{\"u}bingen, with the support of DLR and the Max Planck Society. The Argelander Institute for Astronomy of the University of Bonn and the Ludwig Maximilians Universit{\"a}t M{\"unchen} also participated in the science preparation for eROSITA. The eROSITA data shown here were processed using the eSASS software system developed by the German eROSITA consortium.

This research made use of \href{http://www.astropy.org}{Astropy}, a community-developed core Python package for astronomy \citep{2013A&A...558A..33A,2018AJ....156..123A}; and APLpy, an open-source plotting package for Python \citep{2012ascl.soft08017R}.

This research has made use of the \href{https://doi.org/10.26093/cds/vizier}{VizieR} catalogue access tool \citep{2000A&AS..143...23O} and the SIMBAD Database \citep{2000A&AS..143....9W}, both operated at the CDS, Strasbourg, France.

This publication makes use of data products from the Wide-field Infrared Survey Explorer, which is a joint project of the University of California, Los Angeles, and the Jet Propulsion Laboratory/California Institute of Technology, funded by the National Aeronautics and Space Administration.

This paper includes data collected by the TESS mission. Funding for the TESS mission is provided by the NASA's Science Mission Directorate.


\section*{Data Availability}

The Sydney Radio Star Catalogue is available at \href{https://radiostars.org/}{https://radiostars.org/} and on Vizier\footnote{The catalogue will be available on Vizier upon acceptance}.
Version 1.0 of the Sydney Radio Star Catalogue (SRSCv1.0) is available on {Vizier}\footnote{{Available at CDS via anonymous ftp to cdsarc.u-strasbg.fr
(130.79.128.5) or via
\href{https://cdsarc.cds.unistra.fr/viz-bin/cat/J/other/PASA/41.84}{https://cdsarc.cds.unistra.fr/viz-bin/cat/J/other/PASA/41.84}}}.
ASKAP data are available in the CSIRO ASKAP Science Data Archive (CASDA)\footnote{\href{https://research.csiro.au/casda/}{https://research.csiro.au/casda/}}. 
The ASKAP Stokes \textit{I} and \textit{V} image cutouts of the SRSCv2.0 stars are available on Zenodo\footnote{\url{https://doi.org/10.5281/zenodo.23875628}} as well as the supplementary files such as the \textit{Gaia}, \textit{ROSAT}, \textit{eROSITA}, \textit{WISE} and TARS information.
The code to produce the figures in this manuscript are available on Github\footnote{\url{https://github.com/AstroLaura/SRSCv2.0}}.

\bibliography{main}

@article{2012MNRAS.421.3242W,
	title        = {{DUCHAMP: a 3D source finder for spectral-line data}},
	author       = {{Whiting}, Matthew T.},
	year         = 2012,
	month        = apr,
	journal      = {\mnras},
	volume       = 421,
	number       = 4,
	pages        = {3242--3256},
	doi          = {10.1111/j.1365-2966.2012.20548.x},
	archiveprefix = {arXiv},
	eprint       = {1201.2710},
	primaryclass = {astro-ph.IM},
	adsurl       = {https://ui.adsabs.harvard.edu/abs/2012MNRAS.421.3242W}
}

@article{2012PASA...29..371W,
	title        = {{Source-Finding for the Australian Square Kilometre Array Pathfinder}},
	author       = {{Whiting}, M. and {Humphreys}, B.},
	year         = 2012,
	month        = aug,
	journal      = {\pasa},
	volume       = 29,
	number       = 3,
	pages        = {371--381},
	doi          = {10.1071/AS12028},
	archiveprefix = {arXiv},
	eprint       = {1208.2479},
	primaryclass = {astro-ph.IM},
	adsurl       = {https://ui.adsabs.harvard.edu/abs/2012PASA...29..371W}
}

@article{2022A&A...664A.105F,
	title        = {{The stellar content of the ROSAT all-sky survey}},
	author       = {{Freund}, S. and {Czesla}, S. and {Robrade}, J. and {Schneider}, P.~C. and {Schmitt}, J.~H.~M.~M.},
	year         = 2022,
	month        = aug,
	journal      = {\aap},
	volume       = 664,
	pages        = {A105},
	doi          = {10.1051/0004-6361/202142573},
	eid          = {A105},
	archiveprefix = {arXiv},
	eprint       = {2205.12874},
	primaryclass = {astro-ph.SR},
	adsurl       = {https://ui.adsabs.harvard.edu/abs/2022A&A...664A.105F}
}

@article{2018A&A...614A.125F,
	title        = {{The stellar content of the XMM-Newton slew survey}},
	author       = {{Freund}, S. and {Robrade}, J. and {Schneider}, P.~C. and {Schmitt}, J.~H.~M.~M.},
	year         = 2018,
	month        = jun,
	journal      = {\aap},
	volume       = 614,
	pages        = {A125},
	doi          = {10.1051/0004-6361/201732009},
	eid          = {A125},
	archiveprefix = {arXiv},
	eprint       = {1712.07410},
	primaryclass = {astro-ph.SR},
	adsurl       = {https://ui.adsabs.harvard.edu/abs/2018A&A...614A.125F}
}

@article{2015MNRAS.447.2322R,
	title        = {{Spatial distribution of Galactic Wolf-Rayet stars and implications for the global population}},
	author       = {{Rosslowe}, C.~K. and {Crowther}, P.~A.},
	year         = 2015,
	month        = mar,
	journal      = {\mnras},
	volume       = 447,
	number       = 3,
	pages        = {2322--2347},
	doi          = {10.1093/mnras/stu2525},
	archiveprefix = {arXiv},
	eprint       = {1412.0699},
	primaryclass = {astro-ph.SR},
	adsurl       = {https://ui.adsabs.harvard.edu/abs/2015MNRAS.447.2322R}
}

@article{2023PASA...40...34D,
	title        = {{The Rapid ASKAP Continuum Survey IV: continuum imaging at 1367.5 MHz and the first data release of RACS-mid}},
	author       = {{Duchesne}, S.~W. and {Thomson}, A.~J.~M. and {Pritchard}, J. and {Lenc}, E. and {Moss}, V.~A. and {McConnell}, D. and {Wieringa}, M.~H. and {Whiting}, M.~T. and {Wang}, Z. and {Wang}, Y. and {Rose}, K. and {Raja}, W. and {Murphy}, Tara and {Leung}, J.~K. and {Huynh}, M.~T. and {Hotan}, A.~W. and {Hodgson}, T. and {Heald}, G.~H.},
	year         = 2023,
	month        = aug,
	journal      = {\pasa},
	volume       = 40,
	pages        = {e034},
	doi          = {10.1017/pasa.2023.31},
	eid          = {e034},
	archiveprefix = {arXiv},
	eprint       = {2306.07194},
	primaryclass = {astro-ph.IM},
	adsurl       = {https://ui.adsabs.harvard.edu/abs/2023PASA...40...34D}
}

@article{2021PASA...38...58H,
	title        = {{The Rapid ASKAP Continuum Survey Paper II: First Stokes I Source Catalogue Data Release}},
	author       = {{Hale}, Catherine L. and {McConnell}, D. and {Thomson}, A.~J.~M. and {Lenc}, E. and {Heald}, G.~H. and {Hotan}, A.~W. and {Leung}, J.~K. and {Moss}, V.~A. and {Murphy}, T. and {Pritchard}, J. and {Sadler}, E.~M. and {Stewart}, A.~J. and {Whiting}, M.~T.},
	year         = 2021,
	month        = nov,
	journal      = {\pasa},
	volume       = 38,
	pages        = {e058},
	doi          = {10.1017/pasa.2021.47},
	eid          = {e058},
	archiveprefix = {arXiv},
	eprint       = {2109.00956},
	primaryclass = {astro-ph.GA},
	adsurl       = {https://ui.adsabs.harvard.edu/abs/2021PASA...38...58H}
}

@article{2013A&A...558A..33A,
	title        = {{Astropy: A community Python package for astronomy}},
	author       = {{Astropy Collaboration} and {Robitaille}, Thomas P. and {Tollerud}, Erik J. and {Greenfield}, Perry and {Droettboom}, Michael and {Bray}, Erik and {Aldcroft}, Tom and {Davis}, Matt and {Ginsburg}, Adam and {Price-Whelan}, Adrian M. and {Kerzendorf}, Wolfgang E. and {Conley}, Alexander and {Crighton}, Neil and {Barbary}, Kyle and {Muna}, Demitri and {Ferguson}, Henry and {Grollier}, Fr{\'e}d{\'e}ric and {Parikh}, Madhura M. and {Nair}, Prasanth H. and {Unther}, Hans M. and {Deil}, Christoph and {Woillez}, Julien and {Conseil}, Simon and {Kramer}, Roban and {Turner}, James E.~H. and {Singer}, Leo and {Fox}, Ryan and {Weaver}, Benjamin A. and {Zabalza}, Victor and {Edwards}, Zachary I. and {Azalee Bostroem}, K. and {Burke}, D.~J. and {Casey}, Andrew R. and {Crawford}, Steven M. and {Dencheva}, Nadia and {Ely}, Justin and {Jenness}, Tim and {Labrie}, Kathleen and {Lim}, Pey Lian and {Pierfederici}, Francesco and {Pontzen}, Andrew and {Ptak}, Andy and {Refsdal}, Brian and {Servillat}, Mathieu and {Streicher}, Ole},
	year         = 2013,
	month        = {Oct},
	journal      = {\aap},
	volume       = 558,
	pages        = {A33},
	doi          = {10.1051/0004-6361/201322068},
	eid          = {A33},
	archiveprefix = {arXiv},
	eprint       = {1307.6212},
	primaryclass = {astro-ph.IM},
	adsurl       = {https://ui.adsabs.harvard.edu/abs/2013A&A...558A..33A}
}

@article{2018AJ....156..123A,
	title        = {{The Astropy Project: Building an Open-science Project and Status of the v2.0 Core Package}},
	author       = {{Astropy Collaboration} and {Price-Whelan}, A.~M. and {Sip{\H{o}}cz}, B.~M. and {G{\"u}nther}, H.~M. and {Lim}, P.~L. and {Crawford}, S.~M. and {Conseil}, S. and {Shupe}, D.~L. and {Craig}, M.~W. and {Dencheva}, N. and {Ginsburg}, A. and {Vand erPlas}, J.~T. and {Bradley}, L.~D. and {P{\'e}rez-Su{\'a}rez}, D. and {de Val-Borro}, M. and {Aldcroft}, T.~L. and {Cruz}, K.~L. and {Robitaille}, T.~P. and {Tollerud}, E.~J. and {Ardelean}, C. and {Babej}, T. and {Bach}, Y.~P. and {Bachetti}, M. and {Bakanov}, A.~V. and {Bamford}, S.~P. and {Barentsen}, G. and {Barmby}, P. and {Baumbach}, A. and {Berry}, K.~L. and {Biscani}, F. and {Boquien}, M. and {Bostroem}, K.~A. and {Bouma}, L.~G. and {Brammer}, G.~B. and {Bray}, E.~M. and {Breytenbach}, H. and {Buddelmeijer}, H. and {Burke}, D.~J. and {Calderone}, G. and {Cano Rodr{\'\i}guez}, J.~L. and {Cara}, M. and {Cardoso}, J.~V.~M. and {Cheedella}, S. and {Copin}, Y. and {Corrales}, L. and {Crichton}, D. and {D'Avella}, D. and {Deil}, C. and {Depagne}, {\'E}. and {Dietrich}, J.~P. and {Donath}, A. and {Droettboom}, M. and {Earl}, N. and {Erben}, T. and {Fabbro}, S. and {Ferreira}, L.~A. and {Finethy}, T. and {Fox}, R.~T. and {Garrison}, L.~H. and {Gibbons}, S.~L.~J. and {Goldstein}, D.~A. and {Gommers}, R. and {Greco}, J.~P. and {Greenfield}, P. and {Groener}, A.~M. and {Grollier}, F. and {Hagen}, A. and {Hirst}, P. and {Homeier}, D. and {Horton}, A.~J. and {Hosseinzadeh}, G. and {Hu}, L. and {Hunkeler}, J.~S. and {Ivezi{\'c}}, {\v{Z}}. and {Jain}, A. and {Jenness}, T. and {Kanarek}, G. and {Kendrew}, S. and {Kern}, N.~S. and {Kerzendorf}, W.~E. and {Khvalko}, A. and {King}, J. and {Kirkby}, D. and {Kulkarni}, A.~M. and {Kumar}, A. and {Lee}, A. and {Lenz}, D. and {Littlefair}, S.~P. and {Ma}, Z. and {Macleod}, D.~M. and {Mastropietro}, M. and {McCully}, C. and {Montagnac}, S. and {Morris}, B.~M. and {Mueller}, M. and {Mumford}, S.~J. and {Muna}, D. and {Murphy}, N.~A. and {Nelson}, S. and {Nguyen}, G.~H. and {Ninan}, J.~P. and {N{\"o}the}, M. and {Ogaz}, S. and {Oh}, S. and {Parejko}, J.~K. and {Parley}, N. and {Pascual}, S. and {Patil}, R. and {Patil}, A.~A. and {Plunkett}, A.~L. and {Prochaska}, J.~X. and {Rastogi}, T. and {Reddy Janga}, V. and {Sabater}, J. and {Sakurikar}, P. and {Seifert}, M. and {Sherbert}, L.~E. and {Sherwood-Taylor}, H. and {Shih}, A.~Y. and {Sick}, J. and {Silbiger}, M.~T. and {Singanamalla}, S. and {Singer}, L.~P. and {Sladen}, P.~H. and {Sooley}, K.~A. and {Sornarajah}, S. and {Streicher}, O. and {Teuben}, P. and {Thomas}, S.~W. and {Tremblay}, G.~R. and {Turner}, J.~E.~H. and {Terr{\'o}n}, V. and {van Kerkwijk}, M.~H. and {de la Vega}, A. and {Watkins}, L.~L. and {Weaver}, B.~A. and {Whitmore}, J.~B. and {Woillez}, J. and {Zabalza}, V. and {Astropy Contributors}},
	year         = 2018,
	month        = {Sep},
	journal      = {\aj},
	volume       = 156,
	number       = 3,
	pages        = 123,
	doi          = {10.3847/1538-3881/aabc4f},
	eid          = 123,
	archiveprefix = {arXiv},
	eprint       = {1801.02634},
	primaryclass = {astro-ph.IM},
	adsurl       = {https://ui.adsabs.harvard.edu/abs/2018AJ....156..123A}
}

@misc{2012ascl.soft08017R,
	title        = {{APLpy: Astronomical Plotting Library in Python}},
	author       = {{Robitaille}, T. and {Bressert}, E.},
	year         = 2012,
	month        = aug,
	howpublished = {Astrophysics Source Code Library},
	archiveprefix = {ascl},
	eprint       = {1208.017},
	adsurl       = {https://ui.adsabs.harvard.edu/abs/2012ascl.soft08017R}
}

@article{2000A&AS..143...23O,
	title        = {{The VizieR database of astronomical catalogues}},
	author       = {{Ochsenbein}, F. and {Bauer}, P. and {Marcout}, J.},
	year         = 2000,
	month        = apr,
	journal      = {\aaps},
	volume       = 143,
	pages        = {23--32},
	doi          = {10.1051/aas:2000169},
	archiveprefix = {arXiv},
	eprint       = {astro-ph/0002122},
	primaryclass = {astro-ph},
	adsurl       = {https://ui.adsabs.harvard.edu/abs/2000A&AS..143...23O}
}

@article{2000A&AS..143....9W,
	title        = {{The SIMBAD astronomical database. The CDS reference database for astronomical objects}},
	author       = {{Wenger}, M. and {Ochsenbein}, F. and {Egret}, D. and {Dubois}, P. and {Bonnarel}, F. and {Borde}, S. and {Genova}, F. and {Jasniewicz}, G. and {Lalo{\"e}}, S. and {Lesteven}, S. and {Monier}, R.},
	year         = 2000,
	month        = Apr,
	journal      = {Astronomy and Astrophysics Supplement Series},
	volume       = 143,
	pages        = {9--22},
	doi          = {10.1051/aas:2000332},
	archiveprefix = {arXiv},
	eprint       = {astro-ph/0002110},
	primaryclass = {astro-ph},
	adsurl       = {https://ui.adsabs.harvard.edu/#abs/2000A&AS..143....9W}
}

@article{ROSAT_RASS,
	title        = {{The ROSAT all-sky survey bright source catalogue}},
	author       = {{Voges}, W. and {Aschenbach}, B. and {Boller}, Th. and {Br{\"a}uninger}, H. and {Briel}, U. and {Burkert}, W. and {Dennerl}, K. and {Englhauser}, J. and {Gruber}, R. and {Haberl}, F. and {Hartner}, G. and {Hasinger}, G. and {K{\"u}rster}, M. and {Pfeffermann}, E. and {Pietsch}, W. and {Predehl}, P. and {Rosso}, C. and {Schmitt}, J.~H.~M.~M. and {Tr{\"u}mper}, J. and {Zimmermann}, H.~U.},
	year         = 1999,
	month        = sep,
	journal      = {\aap},
	volume       = 349,
	pages        = {389--405},
	doi          = {10.48550/arXiv.astro-ph/9909315},
	archiveprefix = {arXiv},
	eprint       = {astro-ph/9909315},
	primaryclass = {astro-ph},
	adsurl       = {https://ui.adsabs.harvard.edu/abs/1999A&A...349..389V}
}

@article{hipparcos,
	title        = {{The HIPPARCOS Catalogue}},
	author       = {{Perryman}, M.~A.~C. and {Lindegren}, L. and {Kovalevsky}, J. and {Hoeg}, E. and {Bastian}, U. and {Bernacca}, P.~L. and {Cr{\'e}z{\'e}}, M. and {Donati}, F. and {Grenon}, M. and {Grewing}, M. and {van Leeuwen}, F. and {van der Marel}, H. and {Mignard}, F. and {Murray}, C.~A. and {Le Poole}, R.~S. and {Schrijver}, H. and {Turon}, C. and {Arenou}, F. and {Froeschl{\'e}}, M. and {Petersen}, C.~S.},
	year         = 1997,
	month        = jul,
	journal      = {\aap},
	volume       = 323,
	pages        = {L49-L52},
	adsurl       = {https://ui.adsabs.harvard.edu/abs/1997A&A...323L..49P}
}

@article{milliquas,
	title        = {{The Million Quasars (Milliquas) Catalogue, v8}},
	author       = {{Flesch}, Eric Wim},
	year         = 2023,
	month        = dec,
	journal      = {The Open Journal of Astrophysics},
	volume       = 6,
	pages        = 49,
	doi          = {10.21105/astro.2308.01505},
	eid          = 49,
	archiveprefix = {arXiv},
	eprint       = {2308.01505},
	primaryclass = {astro-ph.GA},
	adsurl       = {https://ui.adsabs.harvard.edu/abs/2023OJAp....6E..49F}
}

@inproceedings{2005ASPC..329...11J,
	title        = {{The 6dF Galaxy Survey: First Data Release}},
	author       = {{Jones}, H. and {Saunders}, W. and {Colless}, M. and {Read}, M. and {Parker}, Q. and {Watson}, F. and {Campbell}, L.},
	year         = 2005,
	month        = jun,
	booktitle    = {Nearby Large-Scale Structures and the Zone of Avoidance},
	series       = {Astronomical Society of the Pacific Conference Series},
	volume       = 329,
	pages        = 11,
	editor       = {{Fairall}, Anthony P. and {Woudt}, Patrick A.},
	adsurl       = {https://ui.adsabs.harvard.edu/abs/2005ASPC..329...11J}
}

@article{2009MNRAS.399..683J,
	title        = {{The 6dF Galaxy Survey: final redshift release (DR3) and southern large-scale structures}},
	author       = {{Jones}, D. Heath and {Read}, Mike A. and {Saunders}, Will and {Colless}, Matthew and {Jarrett}, Tom and {Parker}, Quentin A. and {Fairall}, Anthony P. and {Mauch}, Thomas and {Sadler}, Elaine M. and {Watson}, Fred G. and {Burton}, Donna and {Campbell}, Lachlan A. and {Cass}, Paul and {Croom}, Scott M. and {Dawe}, John and {Fiegert}, Kristin and {Frankcombe}, Leela and {Hartley}, Malcolm and {Huchra}, John and {James}, Dionne and {Kirby}, Emma and {Lahav}, Ofer and {Lucey}, John and {Mamon}, Gary A. and {Moore}, Lesa and {Peterson}, Bruce A. and {Prior}, Sayuri and {Proust}, Dominique and {Russell}, Ken and {Safouris}, Vicky and {Wakamatsu}, Ken-Ichi and {Westra}, Eduard and {Williams}, Mary},
	year         = 2009,
	month        = oct,
	journal      = {\mnras},
	volume       = 399,
	number       = 2,
	pages        = {683--698},
	doi          = {10.1111/j.1365-2966.2009.15338.x},
	archiveprefix = {arXiv},
	eprint       = {0903.5451},
	primaryclass = {astro-ph.CO},
	adsurl       = {https://ui.adsabs.harvard.edu/abs/2009MNRAS.399..683J}
}

@article{simbad,
	title        = {{The SIMBAD astronomical database. The CDS reference database for astronomical objects}},
	author       = {{Wenger}, M. and {Ochsenbein}, F. and {Egret}, D. and {Dubois}, P. and {Bonnarel}, F. and {Borde}, S. and {Genova}, F. and {Jasniewicz}, G. and {Lalo{\"e}}, S. and {Lesteven}, S. and {Monier}, R.},
	year         = 2000,
	month        = apr,
	journal      = {\aaps},
	volume       = 143,
	pages        = {9--22},
	doi          = {10.1051/aas:2000332},
	archiveprefix = {arXiv},
	eprint       = {astro-ph/0002110},
	primaryclass = {astro-ph},
	adsurl       = {https://ui.adsabs.harvard.edu/abs/2000A&AS..143....9W}
}

@article{GaiaMission,
	title        = {{The Gaia mission}},
	author       = {{Gaia Collaboration} and {Prusti}, T. and {de Bruijne}, J.~H.~J. and {Brown}, A.~G.~A. and {Vallenari}, A. and {Babusiaux}, C. and {Bailer-Jones}, C.~A.~L. and {Bastian}, U. and {Biermann}, M. and {Evans}, D.~W. and et al.},
	year         = 2016,
	month        = nov,
	journal      = {\aap},
	volume       = 595,
	pages        = {A1},
	doi          = {10.1051/0004-6361/201629272},
	eid          = {A1},
	archiveprefix = {arXiv},
	eprint       = {1609.04153},
	primaryclass = {astro-ph.IM},
	adsurl       = {https://ui.adsabs.harvard.edu/abs/2016A&A...595A...1G}
}

@article{GaiaDR3,
	title        = {{Gaia Data Release 3. Summary of the content and survey properties}},
	author       = {{Gaia Collaboration} and {Vallenari}, A. and {Brown}, A.~G.~A. and {Prusti}, T. and {de Bruijne}, J.~H.~J. and {Arenou}, F. and {Babusiaux}, C. and {Biermann}, M. and {Creevey}, O.~L. and {Ducourant}, C. and et al.},
	year         = 2023,
	month        = jun,
	journal      = {\aap},
	volume       = 674,
	pages        = {A1},
	doi          = {10.1051/0004-6361/202243940},
	eid          = {A1},
	archiveprefix = {arXiv},
	eprint       = {2208.00211},
	primaryclass = {astro-ph.GA},
	adsurl       = {https://ui.adsabs.harvard.edu/abs/2023A&A...674A...1G}
}

@article{GaiaDR3_Validation,
	title        = {{Gaia Data Release 3. Catalogue validation}},
	author       = {{Babusiaux}, C. and {Fabricius}, C. and {Khanna}, S. and {Muraveva}, T. and {Reyl{\'e}}, C. and {Spoto}, F. and {Vallenari}, A. and {Luri}, X. and {Arenou}, F. and {{\'A}lvarez}, M.~A. and {Anders}, F. and {Antoja}, T. and {Balbinot}, E. and {Barache}, C. and {Bauchet}, N. and {Bossini}, D. and {Busonero}, D. and {Cantat-Gaudin}, T. and {Carrasco}, J.~M. and {Dafonte}, C. and {Diakit{\'e}}, S. and {Figueras}, F. and {Garcia-Gutierrez}, A. and {Garofalo}, A. and {Helmi}, A. and {Jim{\'e}nez-Arranz}, {\'O}. and {Jordi}, C. and {Kervella}, P. and {Kostrzewa-Rutkowska}, Z. and {Leclerc}, N. and {Licata}, E. and {Manteiga}, M. and {Masip}, A. and {Mongui{\'o}}, M. and {Ramos}, P. and {Robichon}, N. and {Robin}, A.~C. and {Romero-G{\'o}mez}, M. and {S{\'a}ez}, A. and {Santove{\~n}a}, R. and {Spina}, L. and {Torralba Elipe}, G. and {Weiler}, M.},
	year         = 2023,
	month        = jun,
	journal      = {\aap},
	volume       = 674,
	pages        = {A32},
	doi          = {10.1051/0004-6361/202243790},
	eid          = {A32},
	archiveprefix = {arXiv},
	eprint       = {2206.05989},
	primaryclass = {astro-ph.SR},
	adsurl       = {https://ui.adsabs.harvard.edu/abs/2023A&A...674A..32B}
}

@article{TYCHO_2,
	title        = {{The Tycho-2 catalogue of the 2.5 million brightest stars}},
	author       = {{H{\o}g}, E. and {Fabricius}, C. and {Makarov}, V.~V. and {Urban}, S. and {Corbin}, T. and {Wycoff}, G. and {Bastian}, U. and {Schwekendiek}, P. and {Wicenec}, A.},
	year         = 2000,
	month        = mar,
	journal      = {\aap},
	volume       = 355,
	pages        = {L27-L30},
	adsurl       = {https://ui.adsabs.harvard.edu/abs/2000A&A...355L..27H}
}

@article{TYCHO_2_Validation,
	title        = {{Construction and verification of the Tycho-2 Catalogue}},
	author       = {{H{\o}g}, E. and {Fabricius}, C. and {Makarov}, V.~V. and {Bastian}, U. and {Schwekendiek}, P. and {Wicenec}, A. and {Urban}, S. and {Corbin}, T. and {Wycoff}, G.},
	year         = 2000,
	month        = may,
	journal      = {\aap},
	volume       = 357,
	pages        = {367--386},
	adsurl       = {https://ui.adsabs.harvard.edu/abs/2000A&A...357..367H}
}

@article{2MASS,
	title        = {{The Two Micron All Sky Survey (2MASS)}},
	author       = {{Skrutskie}, M.~F. and {Cutri}, R.~M. and {Stiening}, R. and {Weinberg}, M.~D. and {Schneider}, S. and {Carpenter}, J.~M. and {Beichman}, C. and {Capps}, R. and {Chester}, T. and {Elias}, J. and {Huchra}, J. and {Liebert}, J. and {Lonsdale}, C. and {Monet}, D.~G. and {Price}, S. and {Seitzer}, P. and {Jarrett}, T. and {Kirkpatrick}, J.~D. and {Gizis}, J.~E. and {Howard}, E. and {Evans}, T. and {Fowler}, J. and {Fullmer}, L. and {Hurt}, R. and {Light}, R. and {Kopan}, E.~L. and {Marsh}, K.~A. and {McCallon}, H.~L. and {Tam}, R. and {Van Dyk}, S. and {Wheelock}, S.},
	year         = 2006,
	month        = feb,
	journal      = {\aj},
	volume       = 131,
	number       = 2,
	pages        = {1163--1183},
	doi          = {10.1086/498708},
	adsurl       = {https://ui.adsabs.harvard.edu/abs/2006AJ....131.1163S}
}

@article{GCVS,
	title        = {{General catalogue of variable stars: Version GCVS 5.1}},
	author       = {{Samus'}, N.~N. and {Kazarovets}, E.~V. and {Durlevich}, O.~V. and {Kireeva}, N.~N. and {Pastukhova}, E.~N.},
	year         = 2017,
	month        = jan,
	journal      = {Astronomy Reports},
	volume       = 61,
	number       = 1,
	pages        = {80--88},
	doi          = {10.1134/S1063772917010085},
	adsurl       = {https://ui.adsabs.harvard.edu/abs/2017ARep...61...80S}
}

@article{UCAC4,
	title        = {{The Fourth US Naval Observatory CCD Astrograph Catalog (UCAC4)}},
	author       = {{Zacharias}, N. and {Finch}, C.~T. and {Girard}, T.~M. and {Henden}, A. and {Bartlett}, J.~L. and {Monet}, D.~G. and {Zacharias}, M.~I.},
	year         = 2013,
	month        = feb,
	journal      = {\aj},
	volume       = 145,
	number       = 2,
	pages        = 44,
	doi          = {10.1088/0004-6256/145/2/44},
	eid          = 44,
	archiveprefix = {arXiv},
	eprint       = {1212.6182},
	primaryclass = {astro-ph.IM},
	adsurl       = {https://ui.adsabs.harvard.edu/abs/2013AJ....145...44Z}
}

@article{Wendker_1987,
	title        = {{A catalogue of stars emitting radio continuum.}},
	author       = {{Wendker}, H.~J.},
	year         = 1987,
	month        = apr,
	journal      = {\aaps},
	volume       = 69,
	pages        = {87--89},
	adsurl       = {https://ui.adsabs.harvard.edu/abs/1987A&AS...69...87W}
}

@article{Wendker_1978,
	title        = {{A catalogue of radio stars.}},
	author       = {{Wendker}, H.~J.},
	year         = 1978,
	month        = jan,
	journal      = {Astronomische Abhandlungen der Hamburger Sternwarte},
	volume       = 10,
	pages        = {3--41},
	adsurl       = {https://ui.adsabs.harvard.edu/abs/1978AAHam..10....3W}
}

@article{Wendker_1995,
	title        = {{Radio continuum emission from stars: a catalogue update.}},
	author       = {{Wendker}, H.~J.},
	year         = 1995,
	month        = jan,
	journal      = {\aaps},
	volume       = 109,
	pages        = {177--179},
	adsurl       = {https://ui.adsabs.harvard.edu/abs/1995A&AS..109..177W}
}

@article{vlotss,
	title        = {{V-LoTSS: The circularly polarised LOFAR Two-metre Sky Survey}},
	author       = {{Callingham}, J.~R. and {Shimwell}, T.~W. and {Vedantham}, H.~K. and {Bassa}, C.~G. and {O'Sullivan}, S.~P. and {Yiu}, T.~W.~H. and {Bloot}, S. and {Best}, P.~N. and {Hardcastle}, M.~J. and {Haverkorn}, M. and {Kavanagh}, R.~D. and {Lamy}, L. and {Pope}, B.~J.~S. and {R{\"o}ttgering}, H.~J.~A. and {Schwarz}, D.~J. and {Tasse}, C. and {van Weeren}, R.~J. and {White}, G.~J. and {Zarka}, P. and {Bomans}, D.~J. and {Bonafede}, A. and {Bonato}, M. and {Botteon}, A. and {Bruggen}, M. and {Chy{\.z}y}, K.~T. and {Drabent}, A. and {Emig}, K.~L. and {Gloudemans}, A.~J. and {G{\"u}rkan}, G. and {Hajduk}, M. and {Hoang}, D.~N. and {Hoeft}, M. and {Iacobelli}, M. and {Kadler}, M. and {Kunert-Bajraszewska}, M. and {Mingo}, B. and {Morabito}, L.~K. and {Nair}, D.~G. and {P{\'e}rez-Torres}, M. and {Ray}, T.~P. and {Riseley}, C.~J. and {Rowlinson}, A. and {Shulevski}, A. and {Sweijen}, F. and {Timmerman}, R. and {Vaccari}, M. and {Zheng}, J.},
	year         = 2023,
	month        = feb,
	journal      = {\aap},
	volume       = 670,
	pages        = {A124},
	doi          = {10.1051/0004-6361/202245567},
	eid          = {A124},
	archiveprefix = {arXiv},
	eprint       = {2212.09815},
	primaryclass = {astro-ph.GA},
	adsurl       = {https://ui.adsabs.harvard.edu/abs/2023A&A...670A.124C}
}

@article{2023arXiv231207162Y,
	title        = {{Radio emission as a stellar activity indicator}},
	author       = {{Yiu}, T.~W.~H. and {Vedantham}, H.~K. and {Callingham}, J.~R. and {G{\"u}nther}, M.~N.},
	year         = 2024,
	month        = apr,
	journal      = {\aap},
	volume       = 684,
	pages        = {A3},
	doi          = {10.1051/0004-6361/202347657},
	eid          = {A3},
	archiveprefix = {arXiv},
	eprint       = {2312.07162},
	primaryclass = {astro-ph.SR},
	adsurl       = {https://ui.adsabs.harvard.edu/abs/2024A&A...684A...3Y}
}

@article{2021A&A...649A...6G,
	title        = {{Gaia Early Data Release 3. The Gaia Catalogue of Nearby Stars}},
	author       = {{Gaia Collaboration} and {Smart}, R.~L. and {Sarro}, L.~M. and {Rybizki}, J. and {Reyl{\'e}}, C. and {Robin}, A.~C. and {Hambly}, N.~C. and {Abbas}, U. and {Barstow}, M.~A. and {de Bruijne}, J.~H.~J. and et al.},
	year         = 2021,
	month        = may,
	journal      = {\aap},
	volume       = 649,
	pages        = {A6},
	doi          = {10.1051/0004-6361/202039498},
	eid          = {A6},
	archiveprefix = {arXiv},
	eprint       = {2012.02061},
	primaryclass = {astro-ph.SR},
	adsurl       = {https://ui.adsabs.harvard.edu/abs/2021A&A...649A...6G}
}

@article{2021PASA...38....9H,
	title        = {{Australian square kilometre array pathfinder: I. system description}},
	author       = {{Hotan}, A.~W. and {Bunton}, J.~D. and {Chippendale}, A.~P. and {Whiting}, M. and {Tuthill}, J. and {Moss}, V.~A. and {McConnell}, D. and {Amy}, S.~W. and {Huynh}, M.~T. and {Allison}, J.~R. and {Anderson}, C.~S. and {Bannister}, K.~W. and {Bastholm}, E. and {Beresford}, R. and {Bock}, D.~C. -J. and {Bolton}, R. and {Chapman}, J.~M. and {Chow}, K. and {Collier}, J.~D. and {Cooray}, F.~R. and {Cornwell}, T.~J. and {Diamond}, P.~J. and {Edwards}, P.~G. and {Feain}, I.~J. and {Franzen}, T.~M.~O. and {George}, D. and {Gupta}, N. and {Hampson}, G.~A. and {Harvey-Smith}, L. and {Hayman}, D.~B. and {Heywood}, I. and {Jacka}, C. and {Jackson}, C.~A. and {Jackson}, S. and {Jeganathan}, K. and {Johnston}, S. and {Kesteven}, M. and {Kleiner}, D. and {Koribalski}, B.~S. and {Lee-Waddell}, K. and {Lenc}, E. and {Lensson}, E.~S. and {Mackay}, S. and {Mahony}, E.~K. and {McClure-Griffiths}, N.~M. and {McConigley}, R. and {Mirtschin}, P. and {Ng}, A.~K. and {Norris}, R.~P. and {Pearce}, S.~E. and {Phillips}, C. and {Pilawa}, M.~A. and {Raja}, W. and {Reynolds}, J.~E. and {Roberts}, P. and {Roxby}, D.~N. and {Sadler}, E.~M. and {Shields}, M. and {Schinckel}, A.~E.~T. and {Serra}, P. and {Shaw}, R.~D. and {Sweetnam}, T. and {Troup}, E.~R. and {Tzioumis}, A. and {Voronkov}, M.~A. and {Westmeier}, T.},
	year         = 2021,
	month        = mar,
	journal      = {\pasa},
	volume       = 38,
	pages        = {e009},
	doi          = {10.1017/pasa.2021.1},
	eid          = {e009},
	archiveprefix = {arXiv},
	eprint       = {2102.01870},
	primaryclass = {astro-ph.IM},
	adsurl       = {https://ui.adsabs.harvard.edu/abs/2021PASA...38....9H}
}

@article{2013A&A...556A...2V,
	title        = {{LOFAR: The LOw-Frequency ARray}},
	author       = {{van Haarlem}, M.~P. and {Wise}, M.~W. and {Gunst}, A.~W. and {Heald}, G. and {McKean}, J.~P. and {Hessels}, J.~W.~T. and {de Bruyn}, A.~G. and {Nijboer}, R. and {Swinbank}, J. and {Fallows}, R. and {Brentjens}, M. and {Nelles}, A. and {Beck}, R. and {Falcke}, H. and {Fender}, R. and {H{\"o}randel}, J. and {Koopmans}, L.~V.~E. and {Mann}, G. and {Miley}, G. and {R{\"o}ttgering}, H. and {Stappers}, B.~W. and {Wijers}, R.~A.~M.~J. and {Zaroubi}, S. and {van den Akker}, M. and {Alexov}, A. and {Anderson}, J. and {Anderson}, K. and {van Ardenne}, A. and {Arts}, M. and {Asgekar}, A. and {Avruch}, I.~M. and {Batejat}, F. and {B{\"a}hren}, L. and {Bell}, M.~E. and {Bell}, M.~R. and {van Bemmel}, I. and {Bennema}, P. and {Bentum}, M.~J. and {Bernardi}, G. and {Best}, P. and {B{\^\i}rzan}, L. and {Bonafede}, A. and {Boonstra}, A. -J. and {Braun}, R. and {Bregman}, J. and {Breitling}, F. and {van de Brink}, R.~H. and {Broderick}, J. and {Broekema}, P.~C. and {Brouw}, W.~N. and {Br{\"u}ggen}, M. and {Butcher}, H.~R. and {van Cappellen}, W. and {Ciardi}, B. and {Coenen}, T. and {Conway}, J. and {Coolen}, A. and {Corstanje}, A. and {Damstra}, S. and {Davies}, O. and {Deller}, A.~T. and {Dettmar}, R. -J. and {van Diepen}, G. and {Dijkstra}, K. and {Donker}, P. and {Doorduin}, A. and {Dromer}, J. and {Drost}, M. and {van Duin}, A. and {Eisl{\"o}ffel}, J. and {van Enst}, J. and {Ferrari}, C. and {Frieswijk}, W. and {Gankema}, H. and {Garrett}, M.~A. and {de Gasperin}, F. and {Gerbers}, M. and {de Geus}, E. and {Grie{\ss}meier}, J. -M. and {Grit}, T. and {Gruppen}, P. and {Hamaker}, J.~P. and {Hassall}, T. and {Hoeft}, M. and {Holties}, H.~A. and {Horneffer}, A. and {van der Horst}, A. and {van Houwelingen}, A. and {Huijgen}, A. and {Iacobelli}, M. and {Intema}, H. and {Jackson}, N. and {Jelic}, V. and {de Jong}, A. and {Juette}, E. and {Kant}, D. and {Karastergiou}, A. and {Koers}, A. and {Kollen}, H. and {Kondratiev}, V.~I. and {Kooistra}, E. and {Koopman}, Y. and {Koster}, A. and {Kuniyoshi}, M. and {Kramer}, M. and {Kuper}, G. and {Lambropoulos}, P. and {Law}, C. and {van Leeuwen}, J. and {Lemaitre}, J. and {Loose}, M. and {Maat}, P. and {Macario}, G. and {Markoff}, S. and {Masters}, J. and {McFadden}, R.~A. and {McKay-Bukowski}, D. and {Meijering}, H. and {Meulman}, H. and {Mevius}, M. and {Middelberg}, E. and {Millenaar}, R. and {Miller-Jones}, J.~C.~A. and {Mohan}, R.~N. and {Mol}, J.~D. and {Morawietz}, J. and {Morganti}, R. and {Mulcahy}, D.~D. and {Mulder}, E. and {Munk}, H. and {Nieuwenhuis}, L. and {van Nieuwpoort}, R. and {Noordam}, J.~E. and {Norden}, M. and {Noutsos}, A. and {Offringa}, A.~R. and {Olofsson}, H. and {Omar}, A. and {Orr{\'u}}, E. and {Overeem}, R. and {Paas}, H. and {Pandey-Pommier}, M. and {Pandey}, V.~N. and {Pizzo}, R. and {Polatidis}, A. and {Rafferty}, D. and {Rawlings}, S. and {Reich}, W. and {de Reijer}, J. -P. and {Reitsma}, J. and {Renting}, G.~A. and {Riemers}, P. and {Rol}, E. and {Romein}, J.~W. and {Roosjen}, J. and {Ruiter}, M. and {Scaife}, A. and {van der Schaaf}, K. and {Scheers}, B. and {Schellart}, P. and {Schoenmakers}, A. and {Schoonderbeek}, G. and {Serylak}, M. and {Shulevski}, A. and {Sluman}, J. and {Smirnov}, O. and {Sobey}, C. and {Spreeuw}, H. and {Steinmetz}, M. and {Sterks}, C.~G.~M. and {Stiepel}, H. -J. and {Stuurwold}, K. and {Tagger}, M. and {Tang}, Y. and {Tasse}, C. and {Thomas}, I. and {Thoudam}, S. and {Toribio}, M.~C. and {van der Tol}, B. and {Usov}, O. and {van Veelen}, M. and {van der Veen}, A. -J. and {ter Veen}, S. and {Verbiest}, J.~P.~W. and {Vermeulen}, R. and {Vermaas}, N. and {Vocks}, C. and {Vogt}, C. and {de Vos}, M. and {van der Wal}, E. and {van Weeren}, R. and {Weggemans}, H. and {Weltevrede}, P. and {White}, S. and {Wijnholds}, S.~J. and {Wilhelmsson}, T. and {Wucknitz}, O. and {Yatawatta}, S. and {Zarka}, P. and {Zensus}, A. and {van Zwieten}, J.},
	year         = 2013,
	month        = Aug,
	journal      = {\aap},
	volume       = 556,
	doi          = {10.1051/0004-6361/201220873},
	adsurl       = {https://ui.adsabs.harvard.edu/#abs/2013A&A...556A...2V}
}

@article{2021AA...654A..21T,
	title        = {{Coherent radio emission from a population of RS Canum Venaticorum systems}},
	author       = {{Toet}, S.~E.~B. and {Vedantham}, H.~K. and {Callingham}, J.~R. and {Veken}, K.~C. and {Shimwell}, T.~W. and {Zarka}, P. and {R{\"o}ttgering}, H.~J.~A. and {Drabent}, A.},
	year         = 2021,
	month        = oct,
	journal      = {\aap},
	volume       = 654,
	pages        = {A21},
	doi          = {10.1051/0004-6361/202141163},
	eid          = {A21},
	archiveprefix = {arXiv},
	eprint       = {2107.06690},
	primaryclass = {astro-ph.SR},
	adsurl       = {https://ui.adsabs.harvard.edu/abs/2021A&A...654A..21T}
}

@article{2017A&A...598A.104S,
	title        = {{The LOFAR Two-metre Sky Survey. I. Survey description and preliminary data release}},
	author       = {{Shimwell}, T.~W. and {R{\"o}ttgering}, H.~J.~A. and {Best}, P.~N. and {Williams}, W.~L. and {Dijkema}, T.~J. and {de Gasperin}, F. and {Hardcastle}, M.~J. and {Heald}, G.~H. and {Hoang}, D.~N. and {Horneffer}, A. and {Intema}, H. and {Mahony}, E.~K. and {Mandal}, S. and {Mechev}, A.~P. and {Morabito}, L. and {Oonk}, J.~B.~R. and {Rafferty}, D. and {Retana-Montenegro}, E. and {Sabater}, J. and {Tasse}, C. and {van Weeren}, R.~J. and {Br{\"u}ggen}, M. and {Brunetti}, G. and {Chy{\.z}y}, K.~T. and {Conway}, J.~E. and {Haverkorn}, M. and {Jackson}, N. and {Jarvis}, M.~J. and {McKean}, J.~P. and {Miley}, G.~K. and {Morganti}, R. and {White}, G.~J. and {Wise}, M.~W. and {van Bemmel}, I.~M. and {Beck}, R. and {Brienza}, M. and {Bonafede}, A. and {Calistro Rivera}, G. and {Cassano}, R. and {Clarke}, A.~O. and {Cseh}, D. and {Deller}, A. and {Drabent}, A. and {van Driel}, W. and {Engels}, D. and {Falcke}, H. and {Ferrari}, C. and {Fr{\"o}hlich}, S. and {Garrett}, M.~A. and {Harwood}, J.~J. and {Heesen}, V. and {Hoeft}, M. and {Horellou}, C. and {Israel}, F.~P. and {Kapi{\'n}ska}, A.~D. and {Kunert-Bajraszewska}, M. and {McKay}, D.~J. and {Mohan}, N.~R. and {Orr{\'u}}, E. and {Pizzo}, R.~F. and {Prandoni}, I. and {Schwarz}, D.~J. and {Shulevski}, A. and {Sipior}, M. and {Smith}, D.~J.~B. and {Sridhar}, S.~S. and {Steinmetz}, M. and {Stroe}, A. and {Varenius}, E. and {van der Werf}, P.~P. and {Zensus}, J.~A. and {Zwart}, J.~T.~L.},
	year         = 2017,
	month        = feb,
	journal      = {\aap},
	volume       = 598,
	pages        = {A104},
	doi          = {10.1051/0004-6361/201629313},
	eid          = {A104},
	archiveprefix = {arXiv},
	eprint       = {1611.02700},
	primaryclass = {astro-ph.IM},
	adsurl       = {https://ui.adsabs.harvard.edu/abs/2017A&A...598A.104S}
}

@article{2022A&A...659A...1S,
	title        = {{The LOFAR Two-metre Sky Survey. V. Second data release}},
	author       = {{Shimwell}, T.~W. and {Hardcastle}, M.~J. and {Tasse}, C. and {Best}, P.~N. and {R{\"o}ttgering}, H.~J.~A. and {Williams}, W.~L. and {Botteon}, A. and {Drabent}, A. and {Mechev}, A. and {Shulevski}, A. and {van Weeren}, R.~J. and {Bester}, L. and {Br{\"u}ggen}, M. and {Brunetti}, G. and {Callingham}, J.~R. and {Chy{\.z}y}, K.~T. and {Conway}, J.~E. and {Dijkema}, T.~J. and {Duncan}, K. and {de Gasperin}, F. and {Hale}, C.~L. and {Haverkorn}, M. and {Hugo}, B. and {Jackson}, N. and {Mevius}, M. and {Miley}, G.~K. and {Morabito}, L.~K. and {Morganti}, R. and {Offringa}, A. and {Oonk}, J.~B.~R. and {Rafferty}, D. and {Sabater}, J. and {Smith}, D.~J.~B. and {Schwarz}, D.~J. and {Smirnov}, O. and {O'Sullivan}, S.~P. and {Vedantham}, H. and {White}, G.~J. and {Albert}, J.~G. and {Alegre}, L. and {Asabere}, B. and {Bacon}, D.~J. and {Bonafede}, A. and {Bonnassieux}, E. and {Brienza}, M. and {Bilicki}, M. and {Bonato}, M. and {Calistro Rivera}, G. and {Cassano}, R. and {Cochrane}, R. and {Croston}, J.~H. and {Cuciti}, V. and {Dallacasa}, D. and {Danezi}, A. and {Dettmar}, R.~J. and {Di Gennaro}, G. and {Edler}, H.~W. and {En{\ss}lin}, T.~A. and {Emig}, K.~L. and {Franzen}, T.~M.~O. and {Garc{\'\i}a-Vergara}, C. and {Grange}, Y.~G. and {G{\"u}rkan}, G. and {Hajduk}, M. and {Heald}, G. and {Heesen}, V. and {Hoang}, D.~N. and {Hoeft}, M. and {Horellou}, C. and {Iacobelli}, M. and {Jamrozy}, M. and {Jeli{\'c}}, V. and {Kondapally}, R. and {Kukreti}, P. and {Kunert-Bajraszewska}, M. and {Magliocchetti}, M. and {Mahatma}, V. and {Ma{\l}ek}, K. and {Mandal}, S. and {Massaro}, F. and {Meyer-Zhao}, Z. and {Mingo}, B. and {Mostert}, R.~I.~J. and {Nair}, D.~G. and {Nakoneczny}, S.~J. and {Nikiel-Wroczy{\'n}ski}, B. and {Orr{\'u}}, E. and {Pajdosz-{\'S}mierciak}, U. and {Pasini}, T. and {Prandoni}, I. and {van Piggelen}, H.~E. and {Rajpurohit}, K. and {Retana-Montenegro}, E. and {Riseley}, C.~J. and {Rowlinson}, A. and {Saxena}, A. and {Schrijvers}, C. and {Sweijen}, F. and {Siewert}, T.~M. and {Timmerman}, R. and {Vaccari}, M. and {Vink}, J. and {West}, J.~L. and {Wo{\l}owska}, A. and {Zhang}, X. and {Zheng}, J.},
	year         = 2022,
	month        = mar,
	journal      = {\aap},
	volume       = 659,
	pages        = {A1},
	doi          = {10.1051/0004-6361/202142484},
	eid          = {A1},
	archiveprefix = {arXiv},
	eprint       = {2202.11733},
	primaryclass = {astro-ph.GA},
	adsurl       = {https://ui.adsabs.harvard.edu/abs/2022A&A...659A...1S}
}

@article{2021MNRAS.502.5438P,
	title        = {{A circular polarization survey for radio stars with the Australian SKA Pathfinder}},
	author       = {{Pritchard}, Joshua and {Murphy}, Tara and {Zic}, Andrew and {Lynch}, Christene and {Heald}, George and {Kaplan}, David L. and {Anderson}, Craig and {Banfield}, Julie and {Hale}, Catherine and {Hotan}, Aidan and {Lenc}, Emil and {Leung}, James K. and {McConnell}, David and {Moss}, Vanessa A. and {Raja}, Wasim and {Stewart}, Adam J. and {Whiting}, Matthew},
	year         = 2021,
	month        = apr,
	journal      = {\mnras},
	volume       = 502,
	number       = 4,
	pages        = {5438--5454},
	doi          = {10.1093/mnras/stab299},
	archiveprefix = {arXiv},
	eprint       = {2102.01801},
	primaryclass = {astro-ph.SR},
	adsurl       = {https://ui.adsabs.harvard.edu/abs/2021MNRAS.502.5438P}
}

@article{perley2011,
	title        = {{The Expanded Very Large Array: A New Telescope for New Science}},
	author       = {{Perley}, R.~A. and {Chandler}, C.~J. and {Butler}, B.~J. and {Wrobel}, J.~M.},
	year         = 2011,
	month        = sep,
	journal      = {\apjl},
	volume       = 739,
	number       = 1,
	pages        = {L1},
	doi          = {10.1088/2041-8205/739/1/L1},
	eid          = {L1},
	archiveprefix = {arXiv},
	eprint       = {1106.0532},
	primaryclass = {astro-ph.IM},
	adsurl       = {https://ui.adsabs.harvard.edu/abs/2011ApJ...739L...1P}
}

@inproceedings{1994ASPC...61..165B,
	title        = {{The VLA's FIRST Survey}},
	author       = {{Becker}, Robert H. and {White}, Richard L. and {Helfand}, David J.},
	year         = 1994,
	month        = jan,
	booktitle    = {Astronomical Data Analysis Software and Systems III},
	series       = {Astronomical Society of the Pacific Conference Series},
	volume       = 61,
	pages        = 165,
	editor       = {{Crabtree}, D.~R. and {Hanisch}, R.~J. and {Barnes}, J.},
	adsurl       = {https://ui.adsabs.harvard.edu/abs/1994ASPC...61..165B}
}

@article{1995ApJ...450..559B,
	title        = {{The FIRST Survey: Faint Images of the Radio Sky at Twenty Centimeters}},
	author       = {{Becker}, Robert H. and {White}, Richard L. and {Helfand}, David J.},
	year         = 1995,
	month        = sep,
	journal      = {\apj},
	volume       = 450,
	pages        = 559,
	doi          = {10.1086/176166},
	adsurl       = {https://ui.adsabs.harvard.edu/abs/1995ApJ...450..559B}
}

@article{2021ApJS..255...30G,
	title        = {{A Quick Look at the 3 GHz Radio Sky. I. Source Statistics from the Very Large Array Sky Survey}},
	author       = {{Gordon}, Yjan A. and {Boyce}, Michelle M. and {O'Dea}, Christopher P. and {Rudnick}, Lawrence and {Andernach}, Heinz and {Vantyghem}, Adrian N. and {Baum}, Stefi A. and {Bui}, Jean-Paul and {Dionyssiou}, Mathew and {Safi-Harb}, Samar and {Sander}, Isabel},
	year         = 2021,
	month        = aug,
	journal      = {\apjs},
	volume       = 255,
	number       = 2,
	pages        = 30,
	doi          = {10.3847/1538-4365/ac05c0},
	eid          = 30,
	archiveprefix = {arXiv},
	eprint       = {2102.11753},
	primaryclass = {astro-ph.GA},
	adsurl       = {https://ui.adsabs.harvard.edu/abs/2021ApJS..255...30G}
}

@article{1985ARA&A..23..169D,
	title        = {{Radio emission from the sun and stars.}},
	author       = {{Dulk}, G.~A.},
	year         = 1985,
	month        = jan,
	journal      = {\araa},
	volume       = 23,
	pages        = {169--224},
	doi          = {10.1146/annurev.aa.23.090185.001125},
	adsurl       = {https://ui.adsabs.harvard.edu/abs/1985ARA&A..23..169D}
}

@article{2014ApJ...785....9W,
	title        = {{Trends in Ultracool Dwarf Magnetism. I. X-Ray Suppression and Radio Enhancement}},
	author       = {{Williams}, P.~K.~G. and {Cook}, B.~A. and {Berger}, E.},
	year         = 2014,
	month        = apr,
	journal      = {\apj},
	volume       = 785,
	number       = 1,
	pages        = 9,
	doi          = {10.1088/0004-637X/785/1/9},
	eid          = 9,
	archiveprefix = {arXiv},
	eprint       = {1310.6757},
	primaryclass = {astro-ph.SR},
	adsurl       = {https://ui.adsabs.harvard.edu/abs/2014ApJ...785....9W}
}

@article{1993ApJ...405L..63G,
	title        = {{X-Ray/Microwave Relation of Different Types of Active Stars}},
	author       = {{G\"udel}, Manuel and {Benz}, Arnold O.},
	year         = 1993,
	month        = {Mar},
	journal      = {\apjl},
	volume       = 405,
	pages        = {L63},
	doi          = {10.1086/186766},
	adsurl       = {https://ui.adsabs.harvard.edu/abs/1993ApJ...405L..63G}
}

@article{2022ApJ...926L..30V,
	title        = {{Peculiar Radio-X-Ray Relationship in Active Stars}},
	author       = {{Vedantham}, H.~K. and {Callingham}, J.~R. and {Shimwell}, T.~W. and {Benz}, A.~O. and {Hajduk}, M. and {Ray}, T.~P. and {Tasse}, C. and {Drabent}, A.},
	year         = 2022,
	month        = feb,
	journal      = {\apjl},
	volume       = 926,
	number       = 2,
	pages        = {L30},
	doi          = {10.3847/2041-8213/ac5115},
	eid          = {L30},
	archiveprefix = {arXiv},
	eprint       = {2201.12203},
	primaryclass = {astro-ph.SR},
	adsurl       = {https://ui.adsabs.harvard.edu/abs/2022ApJ...926L..30V}
}

@article{1999AJ....117.1568H,
	title        = {{The FIRST Unbiased Survey for Radio Stars}},
	author       = {{Helfand}, David J. and {Schnee}, Scott and {Becker}, Robert H. and {White}, Richard L. and {McMahon}, Richard G.},
	year         = 1999,
	month        = mar,
	journal      = {\aj},
	volume       = 117,
	number       = 3,
	pages        = {1568--1577},
	doi          = {10.1086/300789},
	adsurl       = {https://ui.adsabs.harvard.edu/abs/1999AJ....117.1568H}
}

@article{VAST,
	title        = {{VAST: An ASKAP Survey for Variables and Slow Transients}},
	author       = {{Murphy}, Tara and {Chatterjee}, Shami and {Kaplan}, David L. and {Banyer}, Jay and {Bell}, Martin E. and {Bignall}, Hayley E. and {Bower}, Geoffrey C. and {Cameron}, Robert A. and {Coward}, David M. and {Cordes}, James M. and {Croft}, Steve and {Curran}, James R. and {Djorgovski}, S.~G. and {Farrell}, Sean A. and {Frail}, Dale A. and {Gaensler}, B.~M. and {Galloway}, Duncan K. and {Gendre}, Bruce and {Green}, Anne J. and {Hancock}, Paul J. and {Johnston}, Simon and {Kamble}, Atish and {Law}, Casey J. and {Lazio}, T. Joseph W. and {Lo}, Kitty K. and {Macquart}, Jean-Pierre and {Rea}, Nanda and {Rebbapragada}, Umaa and {Reynolds}, Cormac and {Ryder}, Stuart D. and {Schmidt}, Brian and {Soria}, Roberto and {Stairs}, Ingrid H. and {Tingay}, Steven J. and {Torkelsson}, Ulf and {Wagstaff}, Kiri and {Walker}, Mark and {Wayth}, Randall B. and {Williams}, Peter K.~G.},
	year         = 2013,
	month        = feb,
	journal      = {\pasa},
	volume       = 30,
	pages        = {e006},
	doi          = {10.1017/pasa.2012.006},
	eid          = {e006},
	archiveprefix = {arXiv},
	eprint       = {1207.1528},
	primaryclass = {astro-ph.IM},
	adsurl       = {https://ui.adsabs.harvard.edu/abs/2013PASA...30....6M}
}

@article{2024MNRAS.tmp..161P,
	title        = {{Multi-epoch sampling of the radio star population with the Australian SKA Pathfinder}},
	author       = {{Pritchard}, Joshua and {Murphy}, Tara and {Heald}, George and {Wheatland}, Michael S. and {Kaplan}, David L. and {Lenc}, Emil and {O'Brien}, Andrew and {Wang}, Ziteng},
	year         = 2024,
	month        = apr,
	journal      = {\mnras},
	volume       = 529,
	number       = 2,
	pages        = {1258--1270},
	doi          = {10.1093/mnras/stae127},
	archiveprefix = {arXiv},
	eprint       = {2312.11031},
	primaryclass = {astro-ph.SR},
	adsurl       = {https://ui.adsabs.harvard.edu/abs/2024MNRAS.529.1258P}
}

@article{2021A&A...647A...1P,
	title        = {{The eROSITA X-ray telescope on SRG}},
	author       = {{Predehl}, P. and {Andritschke}, R. and {Arefiev}, V. and {Babyshkin}, V. and {Batanov}, O. and {Becker}, W. and {B{\"o}hringer}, H. and {Bogomolov}, A. and {Boller}, T. and {Borm}, K. and {Bornemann}, W. and {Br{\"a}uninger}, H. and {Br{\"u}ggen}, M. and {Brunner}, H. and {Brusa}, M. and {Bulbul}, E. and {Buntov}, M. and {Burwitz}, V. and {Burkert}, W. and {Clerc}, N. and {Churazov}, E. and {Coutinho}, D. and {Dauser}, T. and {Dennerl}, K. and {Doroshenko}, V. and {Eder}, J. and {Emberger}, V. and {Eraerds}, T. and {Finoguenov}, A. and {Freyberg}, M. and {Friedrich}, P. and {Friedrich}, S. and {F{\"u}rmetz}, M. and {Georgakakis}, A. and {Gilfanov}, M. and {Granato}, S. and {Grossberger}, C. and {Gueguen}, A. and {Gureev}, P. and {Haberl}, F. and {H{\"a}lker}, O. and {Hartner}, G. and {Hasinger}, G. and {Huber}, H. and {Ji}, L. and {Kienlin}, A. v. and {Kink}, W. and {Korotkov}, F. and {Kreykenbohm}, I. and {Lamer}, G. and {Lomakin}, I. and {Lapshov}, I. and {Liu}, T. and {Maitra}, C. and {Meidinger}, N. and {Menz}, B. and {Merloni}, A. and {Mernik}, T. and {Mican}, B. and {Mohr}, J. and {M{\"u}ller}, S. and {Nandra}, K. and {Nazarov}, V. and {Pacaud}, F. and {Pavlinsky}, M. and {Perinati}, E. and {Pfeffermann}, E. and {Pietschner}, D. and {Ramos-Ceja}, M.~E. and {Rau}, A. and {Reiffers}, J. and {Reiprich}, T.~H. and {Robrade}, J. and {Salvato}, M. and {Sanders}, J. and {Santangelo}, A. and {Sasaki}, M. and {Scheuerle}, H. and {Schmid}, C. and {Schmitt}, J. and {Schwope}, A. and {Shirshakov}, A. and {Steinmetz}, M. and {Stewart}, I. and {Str{\"u}der}, L. and {Sunyaev}, R. and {Tenzer}, C. and {Tiedemann}, L. and {Tr{\"u}mper}, J. and {Voron}, V. and {Weber}, P. and {Wilms}, J. and {Yaroshenko}, V.},
	year         = 2021,
	month        = mar,
	journal      = {\aap},
	volume       = 647,
	pages        = {A1},
	doi          = {10.1051/0004-6361/202039313},
	eid          = {A1},
	archiveprefix = {arXiv},
	eprint       = {2010.03477},
	primaryclass = {astro-ph.HE},
	adsurl       = {https://ui.adsabs.harvard.edu/abs/2021A&A...647A...1P}
}

@article{2010AJ....140.1868W,
	title        = {{The Wide-field Infrared Survey Explorer (WISE): Mission Description and Initial On-orbit Performance}},
	author       = {{Wright}, Edward L. and {Eisenhardt}, Peter R.~M. and {Mainzer}, Amy K. and {Ressler}, Michael E. and {Cutri}, Roc M. and {Jarrett}, Thomas and {Kirkpatrick}, J. Davy and {Padgett}, Deborah and {McMillan}, Robert S. and {Skrutskie}, Michael and {Stanford}, S.~A. and {Cohen}, Martin and {Walker}, Russell G. and {Mather}, John C. and {Leisawitz}, David and {Gautier}, Thomas N., III and {McLean}, Ian and {Benford}, Dominic and {Lonsdale}, Carol J. and {Blain}, Andrew and {Mendez}, Bryan and {Irace}, William R. and {Duval}, Valerie and {Liu}, Fengchuan and {Royer}, Don and {Heinrichsen}, Ingolf and {Howard}, Joan and {Shannon}, Mark and {Kendall}, Martha and {Walsh}, Amy L. and {Larsen}, Mark and {Cardon}, Joel G. and {Schick}, Scott and {Schwalm}, Mark and {Abid}, Mohamed and {Fabinsky}, Beth and {Naes}, Larry and {Tsai}, Chao-Wei},
	year         = 2010,
	month        = dec,
	journal      = {\aj},
	volume       = 140,
	number       = 6,
	pages        = {1868--1881},
	doi          = {10.1088/0004-6256/140/6/1868},
	archiveprefix = {arXiv},
	eprint       = {1008.0031},
	primaryclass = {astro-ph.IM},
	adsurl       = {https://ui.adsabs.harvard.edu/abs/2010AJ....140.1868W}
}

@article{Murphy2021,
	title        = {{The ASKAP Variables and Slow Transients (VAST) Pilot Survey}},
	author       = {{Murphy}, Tara and {Kaplan}, David L. and {Stewart}, Adam J. and {O'Brien}, Andrew and {Lenc}, Emil and {Pintaldi}, Sergio and {Pritchard}, Joshua and {Dobie}, Dougal and {Fox}, Archibald and {Leung}, James K. and {An}, Tao and {Bell}, Martin E. and {Broderick}, Jess W. and {Chatterjee}, Shami and {Dai}, Shi and {d'Antonio}, Daniele and {Doyle}, Gerry and {Gaensler}, B.~M. and {Heald}, George and {Horesh}, Assaf and {Jones}, Megan L. and {McConnell}, David and {Moss}, Vanessa A. and {Raja}, Wasim and {Ramsay}, Gavin and {Ryder}, Stuart and {Sadler}, Elaine M. and {Sivakoff}, Gregory R. and {Wang}, Yuanming and {Wang}, Ziteng and {Wheatland}, Michael S. and {Whiting}, Matthew and {Allison}, James R. and {Anderson}, C.~S. and {Ball}, Lewis and {Bannister}, K. and {Bock}, D.~C. -J. and {Bolton}, R. and {Bunton}, J.~D. and {Chekkala}, R. and {Chippendale}, A.~P. and {Cooray}, F.~R. and {Gupta}, N. and {Hayman}, D.~B. and {Jeganathan}, K. and {Koribalski}, B. and {Lee-Waddell}, K. and {Mahony}, Elizabeth K. and {Marvil}, J. and {McClure-Griffiths}, N.~M. and {Mirtschin}, P. and {Ng}, A. and {Pearce}, S. and {Phillips}, C. and {Voronkov}, M.~A.},
	year         = 2021,
	month        = oct,
	journal      = {\pasa},
	volume       = 38,
	pages        = {e054},
	doi          = {10.1017/pasa.2021.44},
	eid          = {e054},
	archiveprefix = {arXiv},
	eprint       = {2108.06039},
	primaryclass = {astro-ph.HE},
	adsurl       = {https://ui.adsabs.harvard.edu/abs/2021PASA...38...54M}
}

@inproceedings{2012rsri.confE..36T,
	title        = {{Realisation of a low frequency SKA Precursor: The Murchison Widefield Array}},
	author       = {{Tingay}, S. and {Goeke}, R. and {Hewitt}, J.~N. and {Morgan}, E. and {Remillard}, R.~A. and {Williams}, C.~L. and {Bowman}, J.~D. and {Emrich}, E. and {Ord}, S.~M. and {Booler}, T. and {Crosse}, B. and {Pallot}, D. and {Arcus}, W. and {Colegate}, T. and {Hall}, P.~J. and {Herne}, D. and {Lynch}, M.~J. and {Schlagenhaufer}, F. and {Tremblay}, S. and {Wayth}, R.~B. and {Waterson}, M. and {Mitchell}, D.~A. and {Sault}, R.~J. and {Webster}, R.~L. and {Wyithe}, J.~S.~B. and {Morales}, M.~F. and {Hazelton}, B.~J. and {Wicenec}, A. and {Williams}, A. and {Barnes}, D. and {Bernardi}, G. and {Greenhill}, L.~J. and {Kasper}, J.~C. and {Briggs}, F. and {McKinley}, B. and {Bunton}, J.~D. and {deSouza}, L. and {Koenig}, R. and {Pathikulangara}, J. and {Stevens}, J. and {Cappallo}, R.~J. and {Corey}, B.~E. and {Kincaid}, B.~B. and {Kratzenberg}, E. and {Lonsdale}, C.~J. and {McWhirter}, S.~R. and {Rogers}, A.~E.~E. and {Salah}, J.~E. and {Whitney}, A.~R. and {Deshpande}, A. and {Prabu}, T. and {Roshi}, A. and {Udaya-Shankar}, N. and {Srivani}, K.~S. and {Subrahmanyan}, R. and {Gaensler}, B.~M. and {Johnston-Hollitt}, M. and {Kaplan}, D.~L. and {Oberoi}, D.},
	year         = 2012,
	month        = jan,
	booktitle    = {Resolving The Sky - Radio Interferometry: Past, Present and Future},
	pages        = 36,
	eid          = 36,
	archiveprefix = {arXiv},
	eprint       = {1212.1327},
	primaryclass = {astro-ph.IM},
	adsurl       = {https://ui.adsabs.harvard.edu/abs/2012rsri.confE..36T}
}

@article{2020ApJ...904..138S,
	title        = {{Detection of 2-4 GHz Continuum Emission from ɛ Eridani}},
	author       = {{Suresh}, A. and {Chatterjee}, S. and {Cordes}, J.~M. and {Bastian}, T.~S. and {Hallinan}, G.},
	year         = 2020,
	month        = dec,
	journal      = {\apj},
	volume       = 904,
	number       = 2,
	pages        = 138,
	doi          = {10.3847/1538-4357/abc004},
	eid          = 138,
	archiveprefix = {arXiv},
	eprint       = {2010.05929},
	primaryclass = {astro-ph.SR},
	adsurl       = {https://ui.adsabs.harvard.edu/abs/2020ApJ...904..138S}
}

@article{2019ApJ...871..214V,
	title        = {{Ultra-wideband Detection of 22 Coherent Radio Bursts on M Dwarfs}},
	author       = {{Villadsen}, Jackie and {Hallinan}, Gregg},
	year         = 2019,
	month        = feb,
	journal      = {\apj},
	volume       = 871,
	number       = 2,
	pages        = 214,
	doi          = {10.3847/1538-4357/aaf88e},
	eid          = 214,
	archiveprefix = {arXiv},
	eprint       = {1810.00855},
	primaryclass = {astro-ph.SR},
	adsurl       = {https://ui.adsabs.harvard.edu/abs/2019ApJ...871..214V}
}

@article{1989ApJ...340..518B,
	title        = {{A Survey of Radio Emission from Galactic OB Stars}},
	author       = {{Bieging}, J.~H. and {Abbott}, David C. and {Churchwell}, E.~B.},
	year         = 1989,
	month        = may,
	journal      = {\apj},
	volume       = 340,
	pages        = 518,
	doi          = {10.1086/167414},
	adsurl       = {https://ui.adsabs.harvard.edu/abs/1989ApJ...340..518B}
}

@article{2020AdSpR..66.1226B,
	title        = {{Radio observations of magnetic cataclysmic variables}},
	author       = {{Barrett}, Paul and {Dieck}, Christopher and {Beasley}, Anthony J. and {Mason}, Paul A. and {Singh}, Kulinder P.},
	year         = 2020,
	month        = sep,
	journal      = {Advances in Space Research},
	volume       = 66,
	number       = 5,
	pages        = {1226--1234},
	doi          = {10.1016/j.asr.2020.04.007},
	archiveprefix = {arXiv},
	eprint       = {2004.11418},
	primaryclass = {astro-ph.SR},
	adsurl       = {https://ui.adsabs.harvard.edu/abs/2020AdSpR..66.1226B}
}

@article{2021AJ....161..147B,
	title        = {{Estimating Distances from Parallaxes. V. Geometric and Photogeometric Distances to 1.47 Billion Stars in Gaia Early Data Release 3}},
	author       = {{Bailer-Jones}, C.~A.~L. and {Rybizki}, J. and {Fouesneau}, M. and {Demleitner}, M. and {Andrae}, R.},
	year         = 2021,
	month        = mar,
	journal      = {\aj},
	volume       = 161,
	number       = 3,
	pages        = 147,
	doi          = {10.3847/1538-3881/abd806},
	eid          = 147,
	archiveprefix = {arXiv},
	eprint       = {2012.05220},
	primaryclass = {astro-ph.SR},
	adsurl       = {https://ui.adsabs.harvard.edu/abs/2021AJ....161..147B}
}

@article{2020ApJ...905...23Z,
	title        = {{A Flare-type IV Burst Event from Proxima Centauri and Implications for Space Weather}},
	author       = {{Zic}, Andrew and {Murphy}, Tara and {Lynch}, Christene and {Heald}, George and {Lenc}, Emil and {Kaplan}, David L. and {Cairns}, Iver H. and {Coward}, David and {Gendre}, Bruce and {Johnston}, Helen and {MacGregor}, Meredith and {Price}, Danny C. and {Wheatland}, Michael S.},
	year         = 2020,
	month        = dec,
	journal      = {\apj},
	volume       = 905,
	number       = 1,
	pages        = 23,
	doi          = {10.3847/1538-4357/abca90},
	eid          = 23,
	archiveprefix = {arXiv},
	eprint       = {2012.04642},
	primaryclass = {astro-ph.SR},
	adsurl       = {https://ui.adsabs.harvard.edu/abs/2020ApJ...905...23Z}
}

@article{2015ApJ...802..106L,
	title        = {{Wideband Dynamic Radio Spectra of Two Ultra-cool Dwarfs}},
	author       = {{Lynch}, C. and {Mutel}, R.~L. and {G{\"u}del}, M.},
	year         = 2015,
	month        = apr,
	journal      = {\apj},
	volume       = 802,
	number       = 2,
	pages        = 106,
	doi          = {10.1088/0004-637X/802/2/106},
	eid          = 106,
	archiveprefix = {arXiv},
	eprint       = {1405.3516},
	primaryclass = {astro-ph.SR},
	adsurl       = {https://ui.adsabs.harvard.edu/abs/2015ApJ...802..106L}
}

@ARTICLE{srsc,
       author = {{Driessen}, Laura Nicole and {Pritchard}, Joshua and {Murphy}, Tara and {Heald}, George and {Robrade}, Jan and {Das}, Barnali and {Duchesne}, Stefan William and {Kaplan}, David L. and {Lenc}, Emil and {Lynch}, Christene R. and {Mitchell-Bolton}, Jackson and {Pope}, Benjamin J.~S. and {Rose}, Kovi and {Stelzer}, Beate and {Wang}, Yuanming and {Zic}, Andrew},
        title = "{The Sydney Radio Star Catalogue: Properties of radio stars at megahertz to gigahertz frequencies}",
      journal = {\pasa},
         year = 2024,
        month = nov,
       volume = {41},
          eid = {e084},
        pages = {e084},
          doi = {10.1017/pasa.2024.72},
archivePrefix = {arXiv},
       eprint = {2404.07418},
 primaryClass = {astro-ph.SR},
       adsurl = {https://ui.adsabs.harvard.edu/abs/2024PASA...41...84D}
}

@ARTICLE{2024A&A...684A.121F,
       author = {{Freund}, S. and {Czesla}, S. and {Predehl}, P. and {Robrade}, J. and {Salvato}, M. and {Schneider}, P.~C. and {Starck}, H. and {Wolf}, J. and {Schmitt}, J.~H.~M.~M.},
        title = "{The SRG/eROSITA all-sky survey. Identifying the coronal content with HamStar}",
      journal = {\aap},
         year = 2024,
        month = apr,
       volume = {684},
          eid = {A121},
        pages = {A121},
          doi = {10.1051/0004-6361/202348278},
archivePrefix = {arXiv},
       eprint = {2401.17282},
 primaryClass = {astro-ph.SR},
       adsurl = {https://ui.adsabs.harvard.edu/abs/2024A&A...684A.121F}
}

@ARTICLE{2026arXiv260620067W,
       author = {{Wang}, Yuanming and {Dobie}, Dougal and {Murphy}, Tara and {Lenc}, Emil and {Kaplan}, David L. and {Pritchard}, Joshua and {Mitchell}, Daniel and {Raja}, Wasim and {Whiting}, Matthew and {Cole}, Owen and {Hancock}, Paul J. and {Hu}, Jiting and {Lee}, Yu Wing Joshua and {Massen-Hane}, Alex and {Saleheen}, Shibli and {Shao}, Raymond and {Zhang}, Lei and {Bathula}, Adarsh and {Caleb}, Manisha and {Girgaonkar}, Raghav and {Gulati}, Ashna and {Hurley-Walker}, Natasha and {de Ruiter}, Iris and {Shannon}, Ryan M. and {Sivakoff}, Gregory R.},
        title = "{VASTER: The ASKAP real-time fast-imaging pipeline -- overview and discovery of two long period transients}",
      journal = {arXiv e-prints},
         year = 2026,
        month = jun,
          eid = {arXiv:2606.20067},
        pages = {arXiv:2606.20067},
          doi = {10.48550/arXiv.2606.20067},
archivePrefix = {arXiv},
       eprint = {2606.20067},
 primaryClass = {astro-ph.IM},
       adsurl = {https://ui.adsabs.harvard.edu/abs/2026arXiv260620067W}
}

@ARTICLE{2012MNRAS.422.1812H,
       author = {{Hancock}, P.~J. and {Murphy}, T. and {Gaensler}, B.~M. and {Hopkins}, A. and {Curran}, J.~R.},
        title = "{Compact continuum source finding for next generation radio surveys}",
      journal = {\mnras},
         year = 2012,
        month = may,
       volume = {422},
       number = {2},
        pages = {1812-1824},
          doi = {10.1111/j.1365-2966.2012.20768.x},
archivePrefix = {arXiv},
       eprint = {1202.4500},
 primaryClass = {astro-ph.IM},
       adsurl = {https://ui.adsabs.harvard.edu/abs/2012MNRAS.422.1812H}
}

@ARTICLE{2018PASA...35...11H,
       author = {{Hancock}, Paul J. and {Trott}, Cathryn M. and {Hurley-Walker}, Natasha},
        title = "{Source Finding in the Era of the SKA (Precursors): Aegean 2.0}",
      journal = {\pasa},
         year = 2018,
        month = mar,
       volume = {35},
          eid = {e011},
        pages = {e011},
          doi = {10.1017/pasa.2018.3},
archivePrefix = {arXiv},
       eprint = {1801.05548},
 primaryClass = {astro-ph.IM},
       adsurl = {https://ui.adsabs.harvard.edu/abs/2018PASA...35...11H}
}

@ARTICLE{2025PASA...42..147D,
       author = {{Das}, Barnali and {Driessen}, Laura Nicole and {Shultz}, Matt E. and {Pritchard}, Joshua and {Rose}, Kovi and {Wang}, Yuanming and {Lee}, Yu Wing Joshua and {Sivakoff}, Gregory and {Zic}, Andrew and {Murphy}, Tara},
        title = "{VAST-MeMeS: Characterising non-thermal radio emission from magnetic massive stars using the Australian SKA Pathfinder}",
      journal = {\pasa},
         year = 2025,
        month = oct,
       volume = {42},
          eid = {e147},
        pages = {e147},
          doi = {10.1017/pasa.2025.10090},
archivePrefix = {arXiv},
       eprint = {2505.09148},
 primaryClass = {astro-ph.SR},
       adsurl = {https://ui.adsabs.harvard.edu/abs/2025PASA...42..147D}
}

@ARTICLE{1999A&A...349..389V,
       author = {{Voges}, W. and {Aschenbach}, B. and {Boller}, Th. and {Br{\"a}uninger}, H. and {Briel}, U. and {Burkert}, W. and {Dennerl}, K. and {Englhauser}, J. and {Gruber}, R. and {Haberl}, F. and {Hartner}, G. and {Hasinger}, G. and {K{\"u}rster}, M. and {Pfeffermann}, E. and {Pietsch}, W. and {Predehl}, P. and {Rosso}, C. and {Schmitt}, J.~H.~M.~M. and {Tr{\"u}mper}, J. and {Zimmermann}, H.~U.},
        title = "{The ROSAT all-sky survey bright source catalogue}",
      journal = {\aap},
         year = 1999,
        month = sep,
       volume = {349},
        pages = {389-405},
          doi = {10.48550/arXiv.astro-ph/9909315},
archivePrefix = {arXiv},
       eprint = {astro-ph/9909315},
 primaryClass = {astro-ph},
       adsurl = {https://ui.adsabs.harvard.edu/abs/1999A&A...349..389V}
}

@ARTICLE{2000IAUC.7432....3V,
       author = {{Voges}, W. and {Aschenbach}, B. and {Boller}, T. and {Brauninger}, H. and {Briel}, U. and {Burkert}, W. and {Dennerl}, K. and {Englhauser}, J. and {Gruber}, R. and {Haberl}, F. and {Hartner}, G. and {Hasinger}, G. and {Pfeffermann}, E. and {Pietsch}, W. and {Predehl}, P. and {Schmitt}, J. and {Trumper}, J. and {Zimmermann}, U.},
        title = "{Rosat All-Sky Survey Faint Source Catalogue}",
      journal = {\iaucirc},
         year = 2000,
        month = may,
       volume = {7432},
        pages = {3},
       adsurl = {https://ui.adsabs.harvard.edu/abs/2000IAUC.7432....3V}
}

@ARTICLE{2018AJ....156..102S,
       author = {{Stassun}, Keivan G. and {Oelkers}, Ryan J. and {Pepper}, Joshua and {Paegert}, Martin and {De Lee}, Nathan and {Torres}, Guillermo and {Latham}, David W. and {Charpinet}, St{\'e}phane and {Dressing}, Courtney D. and {Huber}, Daniel and {Kane}, Stephen R. and {L{\'e}pine}, S{\'e}bastien and {Mann}, Andrew and {Muirhead}, Philip S. and {Rojas-Ayala}, B{\'a}rbara and {Silvotti}, Roberto and {Fleming}, Scott W. and {Levine}, Al and {Plavchan}, Peter},
        title = "{The TESS Input Catalog and Candidate Target List}",
      journal = {\aj},
         year = 2018,
        month = sep,
       volume = {156},
       number = {3},
          eid = {102},
        pages = {102},
          doi = {10.3847/1538-3881/aad050},
archivePrefix = {arXiv},
       eprint = {1706.00495},
 primaryClass = {astro-ph.EP},
       adsurl = {https://ui.adsabs.harvard.edu/abs/2018AJ....156..102S}
}

@ARTICLE{2019AJ....158..138S,
       author = {{Stassun}, Keivan G. and {Oelkers}, Ryan J. and {Paegert}, Martin and {Torres}, Guillermo and {Pepper}, Joshua and {De Lee}, Nathan and {Collins}, Kevin and {Latham}, David W. and {Muirhead}, Philip S. and {Chittidi}, Jay and {Rojas-Ayala}, B{\'a}rbara and {Fleming}, Scott W. and {Rose}, Mark E. and {Tenenbaum}, Peter and {Ting}, Eric B. and {Kane}, Stephen R. and {Barclay}, Thomas and {Bean}, Jacob L. and {Brassuer}, C.~E. and {Charbonneau}, David and {Ge}, Jian and {Lissauer}, Jack J. and {Mann}, Andrew W. and {McLean}, Brian and {Mullally}, Susan and {Narita}, Norio and {Plavchan}, Peter and {Ricker}, George R. and {Sasselov}, Dimitar and {Seager}, S. and {Sharma}, Sanjib and {Shiao}, Bernie and {Sozzetti}, Alessandro and {Stello}, Dennis and {Vanderspek}, Roland and {Wallace}, Geoff and {Winn}, Joshua N.},
        title = "{The Revised TESS Input Catalog and Candidate Target List}",
      journal = {\aj},
         year = 2019,
        month = oct,
       volume = {158},
       number = {4},
          eid = {138},
        pages = {138},
          doi = {10.3847/1538-3881/ab3467},
archivePrefix = {arXiv},
       eprint = {1905.10694},
 primaryClass = {astro-ph.SR},
       adsurl = {https://ui.adsabs.harvard.edu/abs/2019AJ....158..138S}
}

@ARTICLE{2011ApJ...731...53M,
       author = {{Mainzer}, A. and {Bauer}, J. and {Grav}, T. and {Masiero}, J. and {Cutri}, R.~M. and {Dailey}, J. and {Eisenhardt}, P. and {McMillan}, R.~S. and {Wright}, E. and {Walker}, R. and {Jedicke}, R. and {Spahr}, T. and {Tholen}, D. and {Alles}, R. and {Beck}, R. and {Brandenburg}, H. and {Conrow}, T. and {Evans}, T. and {Fowler}, J. and {Jarrett}, T. and {Marsh}, K. and {Masci}, F. and {McCallon}, H. and {Wheelock}, S. and {Wittman}, M. and {Wyatt}, P. and {DeBaun}, E. and {Elliott}, G. and {Elsbury}, D. and {Gautier}, IV, T. and {Gomillion}, S. and {Leisawitz}, D. and {Maleszewski}, C. and {Micheli}, M. and {Wilkins}, A.},
        title = "{Preliminary Results from NEOWISE: An Enhancement to the Wide-field Infrared Survey Explorer for Solar System Science}",
      journal = {\apj},
         year = 2011,
        month = apr,
       volume = {731},
       number = {1},
          eid = {53},
        pages = {53},
          doi = {10.1088/0004-637X/731/1/53},
archivePrefix = {arXiv},
       eprint = {1102.1996},
 primaryClass = {astro-ph.EP},
       adsurl = {https://ui.adsabs.harvard.edu/abs/2011ApJ...731...53M}
}

@MISC{2012wise.rept....1C,
       author = {{Cutri}, R.~M. and {Wright}, E.~L. and {Conrow}, T. and {Bauer}, J. and {Benford}, D. and {Brandenburg}, H. and {Dailey}, J. and {Eisenhardt}, P.~R.~M. and {Evans}, T. and {Fajardo-Acosta}, S. and {Fowler}, J. and {Gelino}, C. and {Grillmair}, C. and {Harbut}, M. and {Hoffman}, D. and {Jarrett}, T. and {Kirkpatrick}, J.~D. and {Leisawitz}, D. and {Liu}, W. and {Mainzer}, A. and {Marsh}, K. and {Masci}, F. and {McCallon}, H. and {Padgett}, D. and {Ressler}, M.~E. and {Royer}, D. and {Skrutskie}, M.~F. and {Stanford}, S.~A. and {Wyatt}, P.~L. and {Tholen}, D. and {Tsai}, C.~W. and {Wachter}, S. and {Wheelock}, S.~L. and {Yan}, L. and {Alles}, R. and {Beck}, R. and {Grav}, T. and {Masiero}, J. and {McCollum}, B. and {McGehee}, P. and {Papin}, M. and {Wittman}, M.},
        title = "{Explanatory Supplement to the WISE All-Sky Data Release Products}",
 howpublished = {Explanatory Supplement to the WISE All-Sky Data Release Products},
         year = 2012,
        month = mar,
        pages = {1},
       adsurl = {https://ui.adsabs.harvard.edu/abs/2012wise.rept....1C}
}

@ARTICLE{2023AA...670A..19G,
       author = {{Golovin}, Alex and {Reffert}, Sabine and {Just}, Andreas and {Jordan}, Stefan and {Vani}, Akash and {Jahrei{\ss}}, Hartmut},
        title = "{The Fifth Catalogue of Nearby Stars (CNS5)}",
      journal = {\aap},
         year = 2023,
        month = feb,
       volume = {670},
          eid = {A19},
        pages = {A19},
          doi = {10.1051/0004-6361/202244250},
archivePrefix = {arXiv},
       eprint = {2211.01449},
 primaryClass = {astro-ph.SR},
       adsurl = {https://ui.adsabs.harvard.edu/abs/2023A&A...670A..19G}
}

@ARTICLE{2025MNRAS.542.1208A,
       author = {{Anumarlapudi}, Akash and {Kaplan}, David L. and {Rea}, Nanda and {Erasmus}, Nicolas and {Kelson}, Daniel and {Ocker}, Stella Koch and {Lenc}, Emil and {Dobie}, Dougal and {Hurley-Walker}, Natasha and {Sivakoff}, Gregory and {Buckley}, David A.~H. and {Murphy}, Tara and {Pritchard}, Joshua and {Driessen}, Laura and {Rose}, Kovi and {Zic}, Andrew},
        title = "{ASKAP J144834{\ensuremath{-}}685644: a newly discovered long period radio transient detected from radio to X-rays}",
      journal = {\mnras},
         year = 2025,
        month = sep,
       volume = {542},
       number = {2},
        pages = {1208-1232},
          doi = {10.1093/mnras/staf1227},
archivePrefix = {arXiv},
       eprint = {2507.13453},
 primaryClass = {astro-ph.HE},
       adsurl = {https://ui.adsabs.harvard.edu/abs/2025MNRAS.542.1208A}
}

@ARTICLE{1977Natur.269..581S,
       author = {{Strom}, R.~G. and {Harris}, D.~E.},
        title = "{Radio emission from a normal HD26676 star}",
      journal = {\nat},
         year = 1977,
        month = oct,
       volume = {269},
       number = {5629},
        pages = {581-582},
          doi = {10.1038/269581a0},
       adsurl = {https://ui.adsabs.harvard.edu/abs/1977Natur.269..581S}
}

@ARTICLE{1987MNRAS.228..811T,
       author = {{Taylor}, A.~R. and {Waters}, L.~B.~F.~M. and {Lamers}, H.~J.~G.~L.~M. and {Persi}, P. and {Bjorkman}, K.~S.},
        title = "{Radio detection of the Be star psi Persei.}",
      journal = {\mnras},
         year = 1987,
        month = oct,
       volume = {228},
        pages = {811-817},
          doi = {10.1093/mnras/228.4.811},
       adsurl = {https://ui.adsabs.harvard.edu/abs/1987MNRAS.228..811T}
}

@ARTICLE{1972ApJ...178L.139H,
       author = {{Hjellming}, R.~M. and {Webster}, E. and {Balick}, B.},
        title = "{Radio Behavior of {\ensuremath{\beta}} Persei}",
      journal = {\apjl},
         year = 1972,
        month = dec,
       volume = {178},
        pages = {L139},
          doi = {10.1086/181103},
       adsurl = {https://ui.adsabs.harvard.edu/abs/1972ApJ...178L.139H}
}

@ARTICLE{1985ApJ...295..153S,
       author = {{Simon}, T. and {Fekel}, Jr., F.~C. and {Gibson}, D.~M.},
        title = "{AY Ceti : a flaring, spotted star with a hot companion.}",
      journal = {\apj},
         year = 1985,
        month = aug,
       volume = {295},
        pages = {153-161},
          doi = {10.1086/163360},
       adsurl = {https://ui.adsabs.harvard.edu/abs/1985ApJ...295..153S}
}

@ARTICLE{1986AJ.....92..585S,
       author = {{Schmelz}, J.~T. and {Feigelson}, E.~D. and {Schwartz}, D.~A.},
        title = "{A VLA survey of unidentified HEAO-1 X-ray sources.}",
      journal = {\aj},
         year = 1986,
        month = sep,
       volume = {92},
        pages = {585-594},
          doi = {10.1086/114188},
       adsurl = {https://ui.adsabs.harvard.edu/abs/1986AJ.....92..585S}
}

@ARTICLE{1999MNRAS.305..966B,
       author = {{Budding}, E. and {Jones}, K.~L. and {Slee}, O.~B. and {Watson}, L.},
        title = "{Coordinated multiwavelength observations of the RS CVn system CF TUC}",
      journal = {\mnras},
         year = 1999,
        month = may,
       volume = {305},
       number = {4},
        pages = {966-976},
          doi = {10.1046/j.1365-8711.1999.02503.x},
       adsurl = {https://ui.adsabs.harvard.edu/abs/1999MNRAS.305..966B}
}

@ARTICLE{1974PASP...86..652G,
       author = {{Gibson}, D.~M. and {Hjellming}, R.~M.},
        title = "{Variable Radio Emission from CC Cassiopeiae and AR Lacertae}",
      journal = {\pasp},
         year = 1974,
        month = oct,
       volume = {86},
       number = {513},
        pages = {652},
          doi = {10.1086/129659},
       adsurl = {https://ui.adsabs.harvard.edu/abs/1974PASP...86..652G}
}

@ARTICLE{1997ApJ...482..433D,
       author = {{Di Francesco}, James and {Evans}, II, Neal J. and {Harvey}, Paul M. and {Mundy}, Lee G. and {Guilloteau}, Stephane and {Chandler}, Claire J.},
        title = "{Millimeter and Radio Interferometry of Herbig Ae/Be Stars}",
      journal = {\apj},
         year = 1997,
        month = jun,
       volume = {482},
       number = {1},
        pages = {433-441},
          doi = {10.1086/304116},
       adsurl = {https://ui.adsabs.harvard.edu/abs/1997ApJ...482..433D}
}

@ARTICLE{2000ApJ...529..961B,
       author = {{Beasley}, Anthony J. and {G{\"u}del}, Manuel},
        title = "{VLBA Imaging of Quiescent Radio Emission from UX Arietis}",
      journal = {\apj},
         year = 2000,
        month = feb,
       volume = {529},
       number = {2},
        pages = {961-967},
          doi = {10.1086/308292},
       adsurl = {https://ui.adsabs.harvard.edu/abs/2000ApJ...529..961B}
}

@ARTICLE{1975ApJ...200L.143G,
       author = {{Gibson}, D.~M. and {Viner}, M.~R. and {Peterson}, S.~D.},
        title = "{An unusually strong radio outburst in Algol: flux density, spectral, and polarization observations.}",
      journal = {\apjl},
         year = 1975,
        month = sep,
       volume = {200},
        pages = {L143-L145},
          doi = {10.1086/181917},
       adsurl = {https://ui.adsabs.harvard.edu/abs/1975ApJ...200L.143G}
}

@ARTICLE{1982ApJ...263..207B,
       author = {{Bieging}, J.~H. and {Abbott}, D.~C. and {Churchwell}, E.~B.},
        title = "{Mass loss rates for Wolf-rayet stars from radio continuum observations.}",
      journal = {\apj},
         year = 1982,
        month = dec,
       volume = {263},
        pages = {207-214},
          doi = {10.1086/160495},
       adsurl = {https://ui.adsabs.harvard.edu/abs/1982ApJ...263..207B}
}

@ARTICLE{1984ApJ...282..699B,
       author = {{Bieging}, J.~H. and {Cohen}, M. and {Schwartz}, P.~R.},
        title = "{VLA observations of T Tauri stars. II. A luminosity limited survey ofTaurus-Auriga.}",
      journal = {\apj},
         year = 1984,
        month = jul,
       volume = {282},
        pages = {699-708},
          doi = {10.1086/162251},
       adsurl = {https://ui.adsabs.harvard.edu/abs/1984ApJ...282..699B}
}

@ARTICLE{1985AA...149...95P,
       author = {{Pallavicini}, R. and {Willson}, R.~F. and {Lang}, K.~R.},
        title = "{Microwave observations of late-type stars with the Very Large Array.}",
      journal = {\aap},
         year = 1985,
        month = aug,
       volume = {149},
        pages = {95-101},
       adsurl = {https://ui.adsabs.harvard.edu/abs/1985A&A...149...95P}
}

@ARTICLE{1986AJ.....91..602D,
       author = {{Drake}, S.~A. and {Linsky}, J.~L.},
        title = "{Radio continuum emission from winds, chromospheres and coronae of cool giants and supergiants.}",
      journal = {\aj},
         year = 1986,
        month = mar,
       volume = {91},
        pages = {602-620},
          doi = {10.1086/114043},
       adsurl = {https://ui.adsabs.harvard.edu/abs/1986AJ.....91..602D}
}

@ARTICLE{1986AJ.....91.1229D,
       author = {{Drake}, S.~A. and {Simon}, T. and {Linsky}, J.~L.},
        title = "{A 6 centimeter radio survey of short-period active binary stars.}",
      journal = {\aj},
         year = 1986,
        month = may,
       volume = {91},
        pages = {1229-1232},
          doi = {10.1086/114095},
       adsurl = {https://ui.adsabs.harvard.edu/abs/1986AJ.....91.1229D}
}

@ARTICLE{1986ApJ...305..336C,
       author = {{Campbell}, B. and {Persson}, S.~E. and {McGregor}, P.~J.},
        title = "{Images of Star-forming Regions. I. Optical and Radio Morphology of the Bipolar Outflow Source GL 490}",
      journal = {\apj},
         year = 1986,
        month = jun,
       volume = {305},
        pages = {336},
          doi = {10.1086/164251},
       adsurl = {https://ui.adsabs.harvard.edu/abs/1986ApJ...305..336C}
}

@ARTICLE{1988AJ.....95..794B,
       author = {{Bastian}, T.~S. and {Dulk}, G.~A. and {Slee}, O.~B.},
        title = "{A Search for Radio Emission from Flare Stars in the Pleiades}",
      journal = {\aj},
         year = 1988,
        month = mar,
       volume = {95},
        pages = {794},
          doi = {10.1086/114678},
       adsurl = {https://ui.adsabs.harvard.edu/abs/1988AJ.....95..794B}
}

@ARTICLE{1988ApLC..27..247S,
       author = {{Slee}, O.~B. and {Stewart}, R.~T. and {Nelson}, G.~J. and {Wright}, Alan E. and {Dulk}, George A. and {Bastian}, T.~S. and {McKean}, M.},
        title = "{Microwave Spectra and Polarization of Active Stars}",
      journal = {Astrophysical Letters and Communications},
         year = 1988,
        month = dec,
       volume = {27},
        pages = {247},
       adsurl = {https://ui.adsabs.harvard.edu/abs/1988ApL&C..27..247S}
}

@ARTICLE{1989AA...209..296V,
       author = {{van den Oord}, G.~H.~J. and {Kuijpers}, J. and {White}, N.~E. and {van der Hulst}, J.~M. and {Culhane}, J.~L.},
        title = "{A combined radio and X-ray observation of Algol.}",
      journal = {\aap},
         year = 1989,
        month = jan,
       volume = {209},
        pages = {296-304},
       adsurl = {https://ui.adsabs.harvard.edu/abs/1989A&A...209..296V}
}

@ARTICLE{1989ApJ...340L..73T,
       author = {{Torbett}, Michael V. and {Campbell}, Bel},
        title = "{Radio Emission from Symbiotic Variables: CI Cygni, Z Andromedae, and EG Andromedae---Temporal Variability as Clues to the Nature of Symbiotics}",
      journal = {\apjl},
         year = 1989,
        month = may,
       volume = {340},
        pages = {L73},
          doi = {10.1086/185442},
       adsurl = {https://ui.adsabs.harvard.edu/abs/1989ApJ...340L..73T}
}

@ARTICLE{1989ApJS...71..905D,
       author = {{Drake}, Stephen A. and {Simon}, Theodore and {Linsky}, Jeffrey L.},
        title = "{A Survey of the Radio Continuum Emission of RS Canum Venaticorum and Related Active Binary Systems}",
      journal = {\apjs},
         year = 1989,
        month = dec,
       volume = {71},
        pages = {905},
          doi = {10.1086/191402},
       adsurl = {https://ui.adsabs.harvard.edu/abs/1989ApJS...71..905D}
}

@ARTICLE{1990AA...231..453T,
       author = {{Taylor}, A.~R. and {Waters}, L.~B.~F.~M. and {Bjorkman}, K.~S. and {Dougherty}, S.~M.},
        title = "{A radio survey of IRAS-selected Be stars.}",
      journal = {\aap},
         year = 1990,
        month = may,
       volume = {231},
        pages = {453-458},
       adsurl = {https://ui.adsabs.harvard.edu/abs/1990A&A...231..453T}
}

@ARTICLE{1990AJ....100.1610O,
       author = {{O'Neal}, Douglas and {Feigelson}, Eric D. and {Mathieu}, Robert D. and {Myers}, Philip C.},
        title = "{A Radio Survey of Weak T Tauri Stars in Taurus-Auriga}",
      journal = {\aj},
         year = 1990,
        month = nov,
       volume = {100},
        pages = {1610},
          doi = {10.1086/115621},
       adsurl = {https://ui.adsabs.harvard.edu/abs/1990AJ....100.1610O}
}

@ARTICLE{1991AA...248..175D,
       author = {{Dougherty}, S.~M. and {Taylor}, A.~R. and {Waters}, L.~B.~F.~M.},
        title = "{Radio variability of Be stars.}",
      journal = {\aap},
         year = 1991,
        month = aug,
       volume = {248},
        pages = {175},
       adsurl = {https://ui.adsabs.harvard.edu/abs/1991A&A...248..175D}
}

@ARTICLE{1991AA...249..217U,
       author = {{Umana}, G. and {Catalano}, S. and {Rodono}, M.},
        title = "{A Microwave survey of selected Algol systems with the VLA.}",
      journal = {\aap},
         year = 1991,
        month = sep,
       volume = {249},
        pages = {217},
       adsurl = {https://ui.adsabs.harvard.edu/abs/1991A&A...249..217U}
}

@ARTICLE{1991AJ....101.1483D,
       author = {{Drake}, Stephen A. and {Johnson}, Hollis R. and {Brown}, Alexander},
        title = "{A Radio Search for Continuum Emission from S-Type Red Giants with White Dwarf Companions}",
      journal = {\aj},
         year = 1991,
        month = apr,
       volume = {101},
        pages = {1483},
          doi = {10.1086/115780},
       adsurl = {https://ui.adsabs.harvard.edu/abs/1991AJ....101.1483D}
}

@ARTICLE{1992AA...259..149W,
       author = {{White}, S.~M. and {Pallavicini}, R. and {Kundu}, M.~R.},
        title = "{Radio flares and magnetic fields on weak-line T Tauri stars.}",
      journal = {\aap},
         year = 1992,
        month = jun,
       volume = {259},
        pages = {149-154},
       adsurl = {https://ui.adsabs.harvard.edu/abs/1992A&A...259..149W}
}

@ARTICLE{1992AA...264L..31G,
       author = {{Gudel}, M.},
        title = "{Radio and X-ray emission from main-sequence K stars.}",
      journal = {\aap},
         year = 1992,
        month = oct,
       volume = {264},
        pages = {L31-L34},
       adsurl = {https://ui.adsabs.harvard.edu/abs/1992A&A...264L..31G}
}

@ARTICLE{1993AJ....105..563W,
       author = {{White}, S.~M. and {Jackson}, P.~D. and {Kundu}, M.~R.},
        title = "{A 1.5 GHz Radio Survey of the Hyades Open Stellar Cluster}",
      journal = {\aj},
         year = 1993,
        month = feb,
       volume = {105},
        pages = {563},
          doi = {10.1086/116453},
       adsurl = {https://ui.adsabs.harvard.edu/abs/1993AJ....105..563W}
}

@ARTICLE{1993AJ....106..337E,
       author = {{Elias}, II, Nicholas M. and {Guedel}, Manuel},
        title = "{Radio Observations of Peculiar Emission-Line Algol Binary Stars}",
      journal = {\aj},
         year = 1993,
        month = jul,
       volume = {106},
        pages = {337},
          doi = {10.1086/116641},
       adsurl = {https://ui.adsabs.harvard.edu/abs/1993AJ....106..337E}
}

@ARTICLE{1993ApJ...406..692A,
       author = {{Abada-Simon}, Meil and {Lecacheux}, Alain and {Bastian}, Tim S. and {Bookbinder}, Jay A. and {Dulk}, George A.},
        title = "{The Spectrum and Variability of Radio Emission from AE Aquarii}",
      journal = {\apj},
         year = 1993,
        month = apr,
       volume = {406},
        pages = {692},
          doi = {10.1086/172479},
       adsurl = {https://ui.adsabs.harvard.edu/abs/1993ApJ...406..692A}
}

@ARTICLE{1993ApJ...408..660S,
       author = {{Skinner}, Stephen L.},
        title = "{Circularly Polarized Radio Emission from the T Tauri Star Hubble 4}",
      journal = {\apj},
         year = 1993,
        month = may,
       volume = {408},
        pages = {660},
          doi = {10.1086/172626},
       adsurl = {https://ui.adsabs.harvard.edu/abs/1993ApJ...408..660S}
}

@ARTICLE{1993ApJ...410..260S,
       author = {{Seaquist}, E.~R. and {Krogulec}, M. and {Taylor}, A.~R.},
        title = "{A Highly Sensitive Radio Survey of Symbiotic Stars at 3.6 Centimeters}",
      journal = {\apj},
         year = 1993,
        month = jun,
       volume = {410},
        pages = {260},
          doi = {10.1086/172742},
       adsurl = {https://ui.adsabs.harvard.edu/abs/1993ApJ...410..260S}
}

@ARTICLE{1993ApJS...87..217S,
       author = {{Skinner}, Stephen L. and {Brown}, Alexander and {Stewart}, Ron T.},
        title = "{A High-Sensitivity Survey of Radio Continuum Emission from Herbig Ae/Be Stars}",
      journal = {\apjs},
         year = 1993,
        month = jul,
       volume = {87},
        pages = {217},
          doi = {10.1086/191803},
       adsurl = {https://ui.adsabs.harvard.edu/abs/1993ApJS...87..217S}
}

@ARTICLE{1994AA...284...91F,
       author = {{Fox}, D.~C. and {Linsky}, J.~L. and {Veale}, A. and {Dempsey}, R.~C. and {Brown}, A. and {Neff}, J.~E. and {Pagano}, I. and {Rodono}, M. and {Bromage}, G.~E. and {Kuerster}, M. and {Schmitt}, J.~H.~M.~M.},
        title = "{Rotational modulation and flares on RS Canum Venaticorum and BY Draconis stars. XVIII. Coordinated VLA, ROSAT, and IUE observations of RS CVn binaries .}",
      journal = {\aap},
         year = 1994,
        month = apr,
       volume = {284},
        pages = {91-104},
       adsurl = {https://ui.adsabs.harvard.edu/abs/1994A&A...284...91F}
}

@ARTICLE{1995AA...293L..49G,
       author = {{Guedel}, M. and {Schmitt}, J.~H.~M.~M. and {Benz}, A.~O.},
        title = "{A bright X-ray and radio corona on the F0V star 47 Cas?}",
      journal = {\aap},
         year = 1995,
        month = jan,
       volume = {293},
        pages = {L49-L52},
       adsurl = {https://ui.adsabs.harvard.edu/abs/1995A&A...293L..49G}
}

\appendix

\section{\stab\ and \rtab\ column descriptions}
\label{app: column info}

The descriptions of the columns in \stab\, (Table\,\ref{tab: star table}) and \rtab\, (Table\,\ref{tab: radio table}).

\begin{table*}
\caption{Description and units of the columns in the star table.}
\centering
\begin{tabular}{llp{13cm}}
Column name & Units & Description \\
\hline
Identifier &  & A unique identifier for each star in the SRSC. \\
SIMBAD &  & The main identifier from the CDS SIMBAD database \citep{simbad}. \\
Gaia &  & \textit{Gaia} unique source identifier \citep[unique within a particular Data Release,][]{GaiaMission,GaiaDR3,GaiaDR3_Validation}. \\
Tycho &  & TYC1-3 (TYC number) Tycho identifier \citep{TYCHO_2,TYCHO_2_Validation}. \\
2MASS &  & 2MASS designation from the Two Micron All Sky Survey at IPAC \citep{2MASS}. \\
GCVS &  & Designation from the General Catalogue of Variable Stars (GCVS) \citep{GCVS}. \\
HIP &  & Hipparcos input catalogue running number \citep{hipparcos}. \\
UCAC4 &  & Recommended identifier from the Fourth U.S. Naval Observatory CCD Astrograph Catalog \citep{UCAC4}. \\
1RXS &  & Identifier from the 
1$^{\mathrm{st}}$ 
\textit{ROSAT} 
X-ray 
survey \citep{ROSAT_RASS,2000IAUC.7432....3V}. \\
TIC &  & 
\textit{TESS} Input Catalogue identifier \citep{2018AJ....156..102S,2019AJ....158..138S}. \\
WISE &  & Wide-field Infrared Survey Explorer Final Release Source Catalog Identifier \citep{2010AJ....140.1868W,2012wise.rept....1C} \\
AllWISE &  &  AllWISE source catalog identifier \citep{2010AJ....140.1868W,2011ApJ...731...53M}. \\
CNS5 &  & Identifier from the Fifth Catalogue of Nearby Stars \citep{2023AA...670A..19G}. \\
Survey &  & The survey used to provide the astrometric information shown here (i.e. the position, proper-motion and parallax information). \\
Survey\_id &  & Designation of the source in the survey used to provide the astrometric information for the source. \\
Epoch & jyear & The observation epoch of the source in the survey. The RA and Dec provided here is proper-motion correct/observed, all RA and Dec are in the J2000 reference frame. \\
RAdeg & degree & The J2000 RA in degrees proper-motion corrected to the date in the ``Epoch'' column. \\
e\_RAdeg & mas & The uncertainty on the Right Ascension. \\
DEdeg & degree & The J2000 Declination in degrees proper-motion corrected to the date in the ``Epoch'' column. \\
e\_DEdeg & mas & The uncertainty on the Declination. \\
plx & mas & The parallax provided by the survey. \\
e\_plx & mas & The uncertainty on the parallax. \\
pmRA & mas/yr & The proper-motion in Right Ascension ($\times\cos\left(\mathrm{Dec}\right)$). \\
e\_pmRA & mas/yr & The uncertainty on the proper-motion in Right Ascension ($\times\cos\left(\mathrm{Dec}\right)$). \\
pmDE & mas/yr & The proper-motion in Declination. \\
e\_pmDE & mas/yr & The uncertainty on the proper-motion in Declination. \\
Identification\_method &  & Indicates the search methods used to identify the radio emission as stellar emission from this star. The possible values are the sum of cross-match$=2$, variability$=4$, proper-motion$=8$, Stokes V$=16$, Literature$=32$. For example, a source found in both a cross-match and Stokes V search would have a value of $2+16=18$. \\
Radio\_multiple &  & Flag indicating multiple optical matches to one radio source. 0 indicates that there is only one optical match to the radio component. Values of 1 and 2 indicate that there are multiple matches, where 1 is the ``preferred'' source and 2 is a ``duplicate''. This is for ease of use, such that selecting rows where this flag = 0 or 1 results in a set of one-to-one radio to optical matches. If one radio component has multiple optical matches this indicates that the optical matches are multiple components of the same stellar system. \\
\hline
\end{tabular}
\label{tab: star table}
\end{table*}

\begin{table*}
\caption{Description and units of the columns in the radio table.}
\centering
\begin{tabular}{llp{13cm}}
Column name & Units & Description \\
\hline
Identifier &  & A unique identifier for each star in the SRSC. \\
Telescope &  & The radio telescope used for the observation. \\
Survey &  & Name of the radio survey in which the star was identified. \\
Match\_separation & arcec & The separation between the radio and optical position, where the optical position has been proper motion corrected to the epoch of the radio observation. \\
Radio\_id &  & The identifier/name of the radio source in the radio survey. \\
Field &  & The designation/identifier of the radio field or observation in the radio survey. \\
Obs\_date & ISOT & ISOT start time of the radio observation. \\
Exposure & s & Integration time of the radio observation. \\
RAdeg & degree & The Right Ascension in degrees of the source in the radio observation. \\
DEdeg & degree & The Declination in degrees of the source in the radio observation. \\
e\_RAdeg & arcsec & The uncertainty on the Right Ascension. \\
e\_DEdeg & arcsec & The uncertainty on the Declination. \\
Freq & MHz & The central frequency of the radio observation. \\
I\_measurement\_type & & Indicates whether the SpeakI and StotI values are detections (Detection), upper limits from the literature search (Upper limit), Aegean extracted detections (Aegean detection), Aegean extracted upper limits (Aegean upper limit), VASTER measurements (VASTER), or if no Stokes I measurement is available (No measurement). The only case where no Stokes I measurement was available was for the VLoTSS measurements included in SRSCv1.0. \\
SpeakI & mJy/beam & The peak flux density of the Stokes I detection of the source. Where I\_measurement\_type is ``Upper limit'' or ``Aegean upper'', this value is three times the localrmsI  \\
e\_SpeakI & mJy/beam & The uncertainty on the peak flux density of the Stokes I detection of the source. \\
StotI & mJy & The integrated flux density of the Stokes I detection of the source. Where I\_measurement\_type is ``Upper limit'' or ``Aegean upper'', this value is three times the localrmsI \\
e\_StotI & mJy & The uncertainty on the integrated flux density of the Stokes I detection of the source. \\
bmax & arcsec & The major axis of the synthesised beam. \\
bmin & arcsec & The minor axis of the synthesised beam. \\
PA & degree & The position angle of the synthesised beam. \\
e\_bmax & arcsec & Uncertainty on the major axis of the synthesised beam. \\
e\_bmin & arcsec & Uncertainty on the major axis of the synthesised beam. \\
V\_measurement\_type & & Indicates whether the SpeakV and StotV values are detections (Detection), upper limits from the literature search (Upper limit), Aegean extracted detections (Aegean detection), Aegean extracted upper limits (Aegean upper limit), or if no Stokes V measurement is available (No measurement) \\
SpeakV & mJy/beam & The peak flux density of the Stokes V detection of the source. Where V\_measurement\_type is ``Upper limit'' or ``Aegean upper'', this value is three times the localrmsV \\
e\_SpeakV & mJy/beam & The uncertainty on the peak flux density of the Stokes V detection of the source. \\
StotV & mJy & The integrated flux density of the Stokes V detection of the source.  Where V\_measurement\_type is ``Upper limit'' or ``Aegean upper'', this value is three times the localrmsV\\
e\_StotV & mJy & The uncertainty on the integrated flux density of the Stokes V detection of the source. \\
localrmsI & mJy/beam & The local Stokes I rms. \\
localrmsV & mJy/beam & The local Stokes V rms. \\
Ref &  & The reference (bibcode) for the radio star identification. \\
\hline
\end{tabular}
\label{tab: radio table}
\end{table*}
\section{Literature star identification and measurement references}
\label{app: lit refs}

Many of the stars in SRSCv2.0 were identified in previous studies or have one or more flux density measurement from a previous study. This is described in Section\,\ref{sec: lit search}. Table\,\ref{tab: lit references} shows the stars with identifications or flux density measurements from previous studies and the corresponding reference.

\onecolumn
\begin{longtable}{lP{5cm}|lP{5cm}}
\caption{Stars either identified in previous studies or with a flux density measurement from a previous study. See Section\,\ref{sec: lit search} for more information. \label{tab: lit references}}\\
    Reference & SRSC star identifier & Reference & SRSC star identifier \\
    \hline
\citet{1972ApJ...178L.139H} & SRSC 00311  &  \citet{1972Natur.235..270W} & SRSC 00311 \\
\citet{1974PASP...86..652G} & SRSC 00929  &  \citet{1975ApJ...200L.143G} & SRSC 00311 \\
\citet{1981ASSL...89..179F} & SRSC 00898  &  \citet{1982ApJ...263..207B} & SRSC 00906 \\
\citet{1984ApJ...282..699B} & SRSC 00969  &  \citet{1985AA...149...95P} & SRSC 00081, SRSC 00250 \\
\citet{1985AJ.....90..493M} & SRSC 00079, SRSC 00340, SRSC 00929  &  \citet{1985ApJ...295..153S} & SRSC 00340 \\
\citet{1986AJ.....91..602D} & SRSC 00992  &  \citet{1986AJ.....91.1229D} & SRSC 00032, SRSC 00949, SRSC 00956 \\
\citet{1986AJ.....92..585S} & SRSC 00996  &  \citet{1986ApJ...305..336C} & SRSC 00867 \\
\citet{1987MNRAS.228..811T} & SRSC 00872  &  \citet{1988AJ.....95..204M} & SRSC 00032, SRSC 00758, SRSC 00941 \\
\citet{1988AJ.....95..794B} & SRSC 00888  &  \citet{1988ApLC..27..247S} & SRSC 00079 \\
\citet{1989AA...209..296V} & SRSC 00311  &  \citet{1989ApJ...339.1059B} & SRSC 00290 \\
\citet{1989ApJ...340..518B} & SRSC 00894  &  \citet{1989ApJ...340L..73T} & SRSC 00932 \\
\citet{1989ApJS...71..895W} & SRSC 00981  &  \citet{1989ApJS...71..905D} & SRSC 00190, SRSC 00758, SRSC 00896, SRSC 00941, SRSC 00990 \\
\citet{1990AA...231..453T} & SRSC 00872, SRSC 00989  &  \citet{1990AJ....100.1610O} & SRSC 00706, SRSC 00959 \\
\citet{1991AA...248..175D} & SRSC 00872, SRSC 00989  &  \citet{1991AA...249..217U} & SRSC 00949 \\
\citet{1991AJ....101.1483D} & SRSC 00926  &  \citet{1992AA...259..149W} & SRSC 00261 \\
\citet{1992AA...264L..31G} & SRSC 00437  &  \citet{1992Natur.359..808D} & SRSC 00872 \\
\citet{1993AJ....105..563W} & SRSC 00128  &  \citet{1993AJ....106..337E} & SRSC 00925 \\
\citet{1993ApJ...406..692A} & SRSC 00228  &  \citet{1993ApJ...408..660S} & SRSC 00706 \\
\citet{1993ApJ...410..260S} & SRSC 00924, SRSC 00932, SRSC 00970  &  \citet{1993ApJS...87..217S} & SRSC 00976 \\
\citet{1994AA...284...91F} & SRSC 00758  &  \citet{1994ASPC...64..462R} & SRSC 00451 \\
\citet{1994ApJ...422..293W} & SRSC 00437  &  \citet{1995AA...293L..49G} & SRSC 00988 \\
\citet{1995ApJ...438..364K} & SRSC 00500  &  \citet{1995ApJ...443..238R} & SRSC 00997 \\
\citet{1995ApJ...453..207L} & SRSC 00973  &  \citet{1996AJ....111..355C} & SRSC 00706, SRSC 00959 \\
\citet{1996ASPC...93...87R} & SRSC 00991  &  \citet{1996ASPC...93..294B} & SRSC 00943 \\
\citet{1996ASPC...93..303G} & SRSC 00177  &  \citet{1996ASPC...93..306G} & SRSC 00869 \\
\citet{1996ASPC...93..312G} & SRSC 00946, SRSC 00948  &  \citet{1996ASPC...93..321G} & SRSC 00020 \\
\citet{1996ApJ...461.1009L} & SRSC 00971  &  \citet{1997ApJ...482..433D} & SRSC 00975 \\
\citet{1997ApJ...490..735C} & SRSC 00875, SRSC 00876, SRSC 00890, SRSC 00901, SRSC 00960, SRSC 00961, SRSC 00962, SRSC 00963, SRSC 00987  &  \citet{1998AA...329.1010U} & SRSC 00954 \\
\citet{1998AA...332..251S} & SRSC 00871, SRSC 00893  &  \citet{1999AA...342..709U} & SRSC 00949 \\
\citet{1999AA...346..878M} & SRSC 00918  &  \citet{1999AJ....117.1568H} & SRSC 00032, SRSC 00340 \\
\citet{1999MNRAS.305..966B} & SRSC 00020  &  \citet{2000ApJ...529..961B} & SRSC 00250 \\
\citet{2003AA...406..957S} & SRSC 00361  &  \citet{2007AA...469..985F} & SRSC 00986, SRSC 00998, SRSC 00999 \\
\citet{2007ApJ...660..662M} & SRSC 00920, SRSC 00923, SRSC 00940  &  \citet{2012RMxAA..48..243R} & SRSC 01000 \\
\citet{2015MNRAS.451.3801C} & SRSC 00945, SRSC 00953, SRSC 00972  &  \citet{2016ApJ...827...22F} & SRSC 00668 \\
\citet{2016MNRAS.460.3720R} & SRSC 00950  &  \citet{2016MNRAS.463.2229C} & SRSC 00947, SRSC 00952, SRSC 00955, SRSC 00979, SRSC 00980 \\
\citet{2016Natur.537..374M} & SRSC 00922  &  \citet{2018ApJ...857..133B} & SRSC 00870 \\
\citet{2019ApJ...871..214V} & SRSC 00085, SRSC 00177, SRSC 00225, SRSC 00378  &  \citet{2019ApJ...877..123D} & SRSC 00135 \\
\citet{2019MNRAS.483..614Z} & SRSC 00668, SRSC 00866, SRSC 00917  &  \citet{2020AA...633A.130Q} & SRSC 00070 \\
\citet{2020ApJ...904..138S} & SRSC 00870  &  \citet{2020MNRAS.491..560D} & SRSC 00794 \\
\citet{2020MNRAS.493.4657L} & SRSC 00154  &  \citet{2020MNRAS.496.2542H} & SRSC 00886, SRSC 00937, SRSC 00945, SRSC 00972 \\
\citet{2021AA...648A..13C} & SRSC 00816  &  \citet{2022AA...665A.152H} & SRSC 00742 \\
\citet{2022MNRAS.510.1083D} & SRSC 00717  &  \citet{2022MNRAS.516..540R} & SRSC 00029, SRSC 00211, SRSC 00301, SRSC 00318 \\
\citet{2023MNRAS.519.5922R} & SRSC 00920, SRSC 00944, SRSC 00966  &  \citet{2023MNRAS.523.5661W} & SRSC 00241, SRSC 00270, SRSC 00334, SRSC 00717, SRSC 00794, SRSC 00806 \\
\citet{2023MNRAS.524.5357C} & SRSC 00371, SRSC 00620  &  \citet{2023PASA...40...36D} & SRSC 00032, SRSC 00340, SRSC 00533, SRSC 00562 \\
\citet{2026ApJ..1001..143D} & SRSC 00707, SRSC 00877, SRSC 00897, SRSC 00899, SRSC 00903, SRSC 00905  &  \citet{2008ApJ...684..644H} & SRSC 00085, SRSC 00112, SRSC 00121, SRSC 00177, SRSC 00225, SRSC 00288, SRSC 00289, SRSC 00378, SRSC 00389, SRSC 00391, SRSC 00410, SRSC 00424, SRSC 00542, SRSC 00568, SRSC 00878, SRSC 00885, SRSC 00910, SRSC 00911, SRSC 00912, SRSC 00913, SRSC 00915, SRSC 00917, SRSC 00930, SRSC 00982, SRSC 00994 \\
\citet{2020AdSpR..66.1226B} & SRSC 00228, SRSC 00873, SRSC 00909, SRSC 00916, SRSC 00920, SRSC 00921, SRSC 00923, SRSC 00927, SRSC 00928, SRSC 00931, SRSC 00933, SRSC 00935, SRSC 00936, SRSC 00940, SRSC 00942, SRSC 00951, SRSC 00957, SRSC 00958, SRSC 00964, SRSC 00965, SRSC 00968, SRSC 00972, SRSC 00977, SRSC 00978, SRSC 00983  &  \citet{2021AA...654A..21T} & SRSC 00379, SRSC 00385, SRSC 00404, SRSC 00409, SRSC 00424, SRSC 00475, SRSC 00501, SRSC 00533, SRSC 00572, SRSC 00734, SRSC 00795, SRSC 00891, SRSC 00934 \\
\citet{2021MNRAS.502.5438P} & SRSC 00000, SRSC 00002, SRSC 00003, SRSC 00004, SRSC 00006, SRSC 00007, SRSC 00008, SRSC 00010, SRSC 00011, SRSC 00012, SRSC 00013, SRSC 00015, SRSC 00016, SRSC 00017, SRSC 00018, SRSC 00019, SRSC 00020, SRSC 00021, SRSC 00022, SRSC 00023, SRSC 00026, SRSC 00027, SRSC 00029, SRSC 00030, SRSC 00031, SRSC 00032, SRSC 00033, SRSC 00034, SRSC 00037, SRSC 00038, SRSC 00039, SRSC 00040, SRSC 00041, SRSC 00042, SRSC 00043, SRSC 00045, SRSC 00046, SRSC 00047, SRSC 00049, SRSC 00050, SRSC 00051, SRSC 00052, SRSC 00054, SRSC 00055, SRSC 00056, SRSC 00057, SRSC 00058, SRSC 00059, SRSC 00060, SRSC 00061, SRSC 00062, SRSC 00063, SRSC 00064, SRSC 00065, SRSC 00066, SRSC 00067, SRSC 00068, SRSC 00070, SRSC 00071, SRSC 00072, SRSC 00073, SRSC 00074, SRSC 00075, SRSC 00076, SRSC 00077, SRSC 00078, SRSC 00079, SRSC 00081, SRSC 00083, SRSC 00085, SRSC 00087, SRSC 00088, SRSC 00089, SRSC 00090, SRSC 00091, SRSC 00093, SRSC 00094, SRSC 00095, SRSC 00096, SRSC 00097, SRSC 00098, SRSC 00099, SRSC 00100, SRSC 00101, SRSC 00102, SRSC 00104, SRSC 00106, SRSC 00107, SRSC 00108, SRSC 00109, SRSC 00113, SRSC 00115, SRSC 00116, SRSC 00117, SRSC 00118, SRSC 00119, SRSC 00120, SRSC 00122, SRSC 00124, SRSC 00125, SRSC 00126, SRSC 00127, SRSC 00129, SRSC 00130, SRSC 00131, SRSC 00132, SRSC 00133, SRSC 00135, SRSC 00136, SRSC 00137, SRSC 00140, SRSC 00141, SRSC 00142, SRSC 00143, SRSC 00146, SRSC 00147, SRSC 00148, SRSC 00149, SRSC 00150, SRSC 00151, SRSC 00152, SRSC 00153, SRSC 00154, SRSC 00155, SRSC 00156, SRSC 00157, SRSC 00158, SRSC 00159, SRSC 00160, SRSC 00163, SRSC 00164, SRSC 00165, SRSC 00166, SRSC 00167, SRSC 00168, SRSC 00170, SRSC 00171, SRSC 00173, SRSC 00174, SRSC 00176, SRSC 00177, SRSC 00178, SRSC 00180, SRSC 00181, SRSC 00183, SRSC 00185, SRSC 00187, SRSC 00188, SRSC 00189, SRSC 00190, SRSC 00192, SRSC 00193, SRSC 00196, SRSC 00198, SRSC 00206, SRSC 00208, SRSC 00227, SRSC 00344, SRSC 00345, SRSC 00346, SRSC 00533  &  \citet{2022ApJ...926L..30V} & SRSC 00086, SRSC 00185, SRSC 00310, SRSC 00373, SRSC 00379, SRSC 00385, SRSC 00404, SRSC 00409, SRSC 00423, SRSC 00424, SRSC 00475, SRSC 00501, SRSC 00508, SRSC 00533, SRSC 00537, SRSC 00540, SRSC 00562, SRSC 00572, SRSC 00693, SRSC 00734, SRSC 00795, SRSC 00891, SRSC 00934, SRSC 00938 \\
\citet{2022ApJ...931...43L} & SRSC 00012, SRSC 00097, SRSC 00430, SRSC 00574, SRSC 00865, SRSC 00868, SRSC 00874, SRSC 00879, SRSC 00880, SRSC 00881, SRSC 00882, SRSC 00883, SRSC 00884, SRSC 00887, SRSC 00892, SRSC 00895, SRSC 00897, SRSC 00900, SRSC 00902, SRSC 00904, SRSC 00907, SRSC 00908, SRSC 00914, SRSC 00919, SRSC 00939, SRSC 00967, SRSC 00974, SRSC 00984, SRSC 00985, SRSC 00993, SRSC 00995  &  \citet{2023AA...670A.124C} & SRSC 00294, SRSC 00310, SRSC 00367, SRSC 00373, SRSC 00379, SRSC 00385, SRSC 00398, SRSC 00404, SRSC 00408, SRSC 00409, SRSC 00411, SRSC 00423, SRSC 00424, SRSC 00466, SRSC 00474, SRSC 00475, SRSC 00501, SRSC 00508, SRSC 00529, SRSC 00533, SRSC 00537, SRSC 00540, SRSC 00557, SRSC 00562, SRSC 00572, SRSC 00594, SRSC 00622, SRSC 00632, SRSC 00650, SRSC 00671, SRSC 00734, SRSC 00756, SRSC 00764, SRSC 00795, SRSC 00816, SRSC 00858, SRSC 00860 \\
\citet{2026arXiv260620067W} & SRSC 00006, SRSC 00014, SRSC 00027, SRSC 00045, SRSC 00058, SRSC 00068, SRSC 00078, SRSC 00114, SRSC 00133, SRSC 00142, SRSC 00146, SRSC 00176, SRSC 00187, SRSC 00243, SRSC 00248, SRSC 00284, SRSC 00420, SRSC 00432, SRSC 00453, SRSC 00477, SRSC 00644, SRSC 01181, SRSC 01186, SRSC 01189, SRSC 01235, SRSC 01260, SRSC 01266, SRSC 01407, SRSC 01419, SRSC 01420, SRSC 01438, SRSC 01548, SRSC 01557, SRSC 01612, SRSC 01774, SRSC 01820, SRSC 01836, SRSC 01884, SRSC 01900, SRSC 01916, SRSC 02042, SRSC 02043, SRSC 02044, SRSC 02045, SRSC 02046, SRSC 02054, SRSC 02061, SRSC 02068, SRSC 02069, SRSC 02077, SRSC 02083, SRSC 02091, SRSC 02092, SRSC 02093, SRSC 02094, SRSC 02095, SRSC 02100  &  SRSCv1.0 \citep[][]{srsc} & SRSC 00000 -- SRSC 00864 \\
    \hline 
\end{longtable}

\twocolumn

\end{document}